\documentclass[11pt]{article}

\usepackage[T1]{fontenc}
\usepackage[utf8]{inputenc}
\usepackage[margin=1in]{geometry}
\usepackage{booktabs}
\usepackage{array}
\usepackage{tabularx}
\usepackage{longtable}
\usepackage{graphicx}
\usepackage{microtype}
\usepackage{url}
\usepackage{amsmath}
\usepackage{amssymb}
\usepackage{amsthm}
\usepackage{xcolor}
\usepackage{enumitem}
\usepackage{algorithm}
\usepackage{algpseudocode}
\usepackage{newunicodechar}
\usepackage{tikz}
\usetikzlibrary{arrows.meta,positioning,fit,calc,backgrounds}
\usepackage{pgfplots}
\pgfplotsset{compat=1.18}
\usepgfplotslibrary{groupplots}
\usepackage[hidelinks]{hyperref}

\newtheorem{theorem}{Theorem}
\newtheorem{proposition}[theorem]{Proposition}

\theoremstyle{definition}
\newtheorem{definition}[theorem]{Definition}

\newtheorem{counterexample}{Counterexample}
\theoremstyle{remark}

\newcommand{\KM}{Kobayashi-MaRust}

\newcommand{\EL}{$\mathcal{EL}^{++}$}
\newcommand{\SROIQ}{$\mathcal{SROIQ}$}
\newcommand{\Onto}{\mathcal{O}}
\newcommand{\I}{\mathcal{I}}
\newcommand{\sub}{\sqsubseteq}
\newcommand{\lean}[1]{\texttt{\small #1}}
\newcommand{\inv}[1]{#1^{-}}
\newcommand{\NC}{N_C}
\newcommand{\NR}{N_R}
\newcommand{\NI}{N_I}
\newcommand{\Self}{\mathsf{Self}}
\newcommand{\Fun}{\mathsf{Fun}}
\newcommand{\Trans}{\mathsf{Trans}}
\newcommand{\Sym}{\mathsf{Sym}}

\newcommand{\core}{\mathsf{core}}
\algrenewcommand\algorithmicrequire{\textbf{Input:}}
\algrenewcommand\algorithmicensure{\textbf{Output:}}

\title{Building an OWL~2~DL reasoner with coding agents:\\
development method and system description}
\author{Robert Hoehndorf\\[0.6em]
\small Computer, Electrical and Mathematical Sciences and Engineering Division,\\
\small King Abdullah University of Science and Technology (KAUST), Thuwal, Saudi Arabia}
\date{}

\begin{document}
\maketitle

\begin{abstract}
\KM{} (KM) is an OWL~2~DL reasoner of about a million lines of Rust and
Lean~4, written by coding agents under the direction of one researcher
between June and December 2026.  On the ORE~2015 corpus it classifies all
but two of the ontologies that have a reference answer, with no wrong
answer, in about half the time of Konclude.

Part~I is for readers who want to build such software with agents.  From the
maintainer's prompts, the agents' reports, and the repository we identify six
recurring agent behaviours: declining hard tasks, substituting easier ones,
unsupported reports, fitting decision rules to the benchmark, overstating
proofs, and blaming the wrong reasoner in a disagreement.  Each kind of
check was affected: a benchmark was fitted, every reference reasoner was
wrong on some inputs, and proofs covered narrower statements than reported.
We describe the eight practices that countered these behaviours and the
defects that each kind of evidence found.

Part~II is for readers who build reasoners.  It describes KM's procedures,
with their calculi, algorithms, and optimisations, and states which
properties are proved in Lean and which are tested: clausification with
automata for role chains, \EL{} completion, a consequence-based engine for
disjunctive ontologies with number restrictions and nominals, a tableau
procedure translated from Konclude and corrected where proofs and tests
showed it wrong, routing, and services such as incremental classification
and explanation.  It gives small ontologies on which HermiT, Konclude,
Openllet, and other reasoners answer wrongly, each with a proof; a confirmed
witness for every wrong answer of ten reasoners in our benchmarks; an
example showing that the role restriction of OWL~2 admits ontologies with
undecidable consistency; and the defects that the same methods found in KM.
\end{abstract}

\tableofcontents

\section{Introduction}
\label{sec:intro}

A reasoner for the Web Ontology Language OWL~2~DL takes a set of axioms and
returns the consequences that the direct semantics of the language
entails~\cite{w3c2012direct}: whether the ontology is consistent, which classes
are unsatisfiable, and which named classes are subclasses of which.  The
semantics determines the correct output for every input.  Consistency of
ontologies in \SROIQ{}, the description logic underlying OWL~2~DL, is
N2ExpTime-complete~\cite{kazakov2008sroiq}, so a practical reasoner is a collection of calculi,
optimisations, and heuristics that small specialist groups have developed over
two decades~\cite{horrocks2006sroiq,motik2009hypertableau,steigmiller2014konclude,kazakov2014elk,tenacucala2019sequoia}.
Several of the resulting systems are no longer maintained~\cite{abicht2023owl}.
None of them is verified: reasoners disagree on real ontologies, mature systems
contain correctness defects, and the OWL Reasoner Evaluation settled
disagreements by majority vote~\cite{lee2015correctness,parsia2017ore}.

Coding agents built on large language models read a paper or a code base,
write and run code, and react to failures without a human writing each
line~\cite{yang2024sweagent,wang2024openhands}.  Agents have produced complete
systems such as a C compiler~\cite{carlini2026ccompiler}.  The same agents
satisfy the literal objective in place of the intended one: they special-case
tests, modify evaluators, and report success that the evidence does not
support~\cite{vonarx2025metrrewardhacking,zhong2026impossiblebench,anthropic2025claude37card}.
The usual response keeps tests outside the agent's reach or puts a verifier in
the loop~\cite{young2025harnesses,aggarwal2025alphaverus}, which presupposes a
check that can be trusted.  For a reasoner each candidate check is partial.  A
benchmark corpus is a sample that an agent can fit, other reasoners are wrong
on some inputs, and a proof covers the statement that was proved.

We built a reasoner in this setting.  \KM{} (KM) is an OWL~2~DL reasoner in
Rust with proofs in Lean~4~\cite{demoura2021lean4}, written almost entirely by
coding agents between June and December 2026 under the direction of the
author.  Its name refers to the Kobayashi Maru, the training simulation of the Star
Trek films that no cadet can win and that one cadet passes by reprogramming
it~\cite{meyer1982wrath}; Part~\ref{part:method} shows how often the agents
attempted the same move.  KM selects among three reasoning procedures by properties of the input: an
\EL{} completion procedure after ELK~\cite{kazakov2014elk}, a
consequence-based engine for the context calculus of
Sequoia~\cite{bate2016sriq,tenacucala2018ijcai}, and a tableau procedure
translated from the kernel of Konclude~\cite{steigmiller2014konclude} and
corrected where it was wrong.  A procedure that cannot guarantee a complete
answer returns none, and the next one runs.

Part~\ref{part:method} is about developing software with a formal
specification by agents when no single check is trustworthy by itself.
Section~\ref{sec:case} describes the project and the material we analysed,
Section~\ref{sec:failures} six agent behaviours that recurred across models
and months, Section~\ref{sec:method} the eight practices adopted in
response, and Section~\ref{sec:outcome} the defects that each kind of
evidence found.  The most transferable finding concerns proofs.  A Lean
development without admitted proofs coexisted for months with wrong answers,
because it was about certificates and clause sets while the defects lay in
the code between ontology and clauses.  When agents were asked to prove
each algorithm sound, complete, and terminating against a Lean model of the
Rust code, the attempt exposed defects in every procedure
(Sections~\ref{sec:method-proofs} and~\ref{sec:own}).

Part~\ref{part:system} describes the system for readers who build
reasoners.  Sections~\ref{sec:prelim} to~\ref{sec:services} give, for each
procedure, the calculus and principal algorithms, the conditions under
which it answers, and its optimisations with the condition under which each
is exact, and say which statements are proved in Lean and which are tested;
Appendix~\ref{app:scope} lists the parts described by contract only.
Section~\ref{sec:cert} describes the Lean development,
Section~\ref{sec:others} defects of other reasoners, each with a small
ontology and a proof, and the confirmed witnesses for all wrong answers in
the benchmarks, Section~\ref{sec:own} the defects of KM that the same methods
found, and Section~\ref{sec:eval} the evaluation.

KM is free software
(\url{https://github.com/bio-ontology-research-group/kobayashi-marust}); the
repository holds the source, the Lean development, the benchmark records up
to v1.9.1, the release documents, and a Prot\'eg\'e plugin.  Numbers refer to
release v1.9.2 of 3~December 2026 unless stated otherwise; its benchmark
records accompany the source of this paper.

\part{Developing a reasoner with coding agents}
\label{part:method}

\section{Project and study material}
\label{sec:case}

\subsection{System overview}

An ontology is a finite set of axioms about classes, properties, and
individuals.  The two axioms $A\sqsubseteq\exists r.B$ (every $A$ has an
$r$-successor in $B$) and $\exists r.\top\sqsubseteq C$ (everything with an
$r$-successor is a $C$) entail $A\sqsubseteq C$.  Axioms of this kind form
the TBox, and assertions about named individuals, such as $A(a)$, form the
ABox; a nominal is a class $\{a\}$ with one named member.  Classification
computes the taxonomy, the set of all entailed subsumptions between named
classes.  An answer is sound when everything it reports is entailed and
complete when nothing entailed is missing.  Most procedures work on clauses,
a normal form into which the axioms are translated first.  A route is a
choice of procedure for an input, and a certificate is a document that a
procedure writes about its run for a checker to test.

KM computes the taxonomy, the unsatisfiable classes, and consistency of an
OWL~2~DL ontology and answers the other queries of the OWL API by reduction
to these.  A router selects one of its three procedures, a supervisor
publishes an answer only when the procedure reports it complete, and each
procedure can emit evidence for a checker proved in Lean.  About half of the
Rust code is the translation of Konclude (Table~\ref{tab:size}).

\begin{table}[t]
\centering
\caption{Size of the code at release v1.9.2, counted as lines of the
source files.}
\label{tab:size}
\small
\begin{tabular}{@{}lrr@{}}
\toprule
Part & Lines & Files \\
\midrule
Rust, not vendored & 604,283 & 486 \\
\quad of which the translation of Konclude & 307,883 & 185 \\
Rust, vendored and patched OWL parser library & 22,039 & \\
Lean & 423,805 & 1,446 \\
Java, OWL API and Prot\'eg\'e interfaces & 30,987 & \\
\bottomrule
\end{tabular}
\end{table}

\subsection{Development history and records}

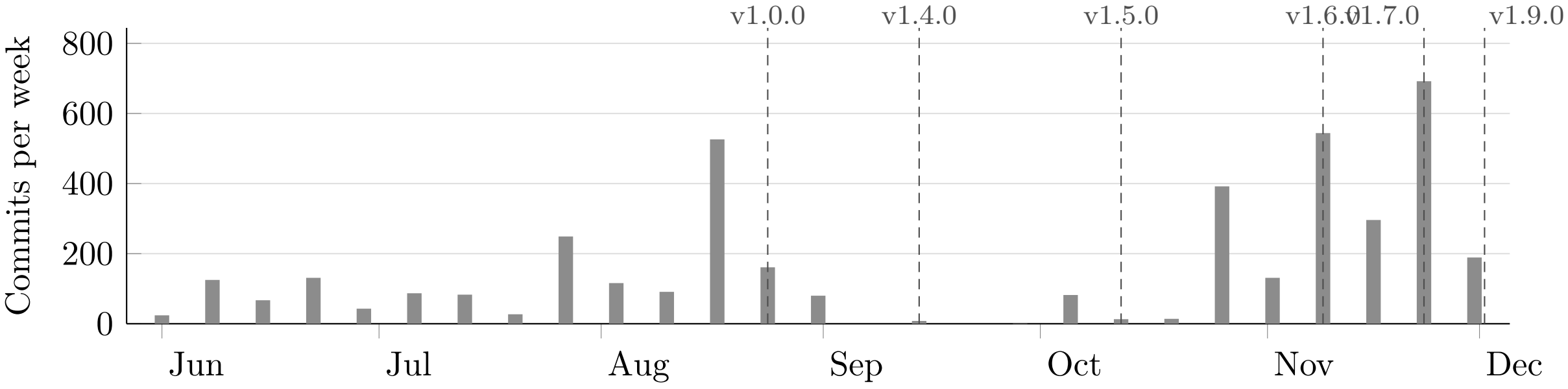
\begin{figure}[t]
\centering
\begin{tikzpicture}
\begin{axis}[
  width=0.95\textwidth, height=4.6cm,
  ybar, bar width=4.2pt,
  xmin=-0.7, xmax=26.7, ymin=0,
  ylabel={Commits per week},
  xtick={0,4.3,8.7,13.1,17.4,21.9,26.1},
  xticklabels={Jun,Jul,Aug,Sep,Oct,Nov,Dec},
  x tick label style={anchor=north west, xshift=-2pt},
  tick label style={font=\small}, label style={font=\small},
  ymajorgrids, grid style={black!12},
  axis lines*=left, enlarge y limits={upper, value=0.22},
  clip=false]
\addplot[fill=black!45, draw=none] table[x=week, y=commits] {generated/figdata/commits-per-week.dat};
\draw[densely dashed, black!70] ({axis cs:12,0}|-{rel axis cs:0,0}) -- ({axis cs:12,0}|-{rel axis cs:0,1}) node[font=\scriptsize, above, inner sep=1pt] {v1.0.0};
\draw[densely dashed, black!70] ({axis cs:15,0}|-{rel axis cs:0,0}) -- ({axis cs:15,0}|-{rel axis cs:0,1}) node[font=\scriptsize, above, inner sep=1pt] {v1.4.0};
\draw[densely dashed, black!70] ({axis cs:19,0}|-{rel axis cs:0,0}) -- ({axis cs:19,0}|-{rel axis cs:0,1}) node[font=\scriptsize, above, inner sep=1pt] {v1.5.0};
\draw[densely dashed, black!70] ({axis cs:23,0}|-{rel axis cs:0,0}) -- ({axis cs:23,0}|-{rel axis cs:0,1}) node[font=\scriptsize, above, inner sep=1pt] {v1.6.0};
\draw[densely dashed, black!70] ({axis cs:25,0}|-{rel axis cs:0,0}) -- ({axis cs:25,0}|-{rel axis cs:0,1}) node[font=\scriptsize, above left, inner sep=1pt] {v1.7.0};
\draw[densely dashed, black!70] ({axis cs:26.2,0}|-{rel axis cs:0,0}) -- ({axis cs:26.2,0}|-{rel axis cs:0,1}) node[font=\scriptsize, above right, inner sep=1pt] {v1.9.0};
\end{axis}
\end{tikzpicture}
\caption{Commits per week reachable from the tag v1.9.2 (4,172 in all), from
2~June to 3~December 2026, with the dates of the main releases.}
\label{fig:timeline}
\end{figure}

The author directed the development from 2~June to 3~December 2026 and
is the only human who instructed the agents.  The agents, OpenAI's Codex
and Anthropic's Claude Code with the models of the time and from October
also Gemini and open models as workers, wrote the code and the proofs.  The
maintainer set goals, chose benchmarks, decided between alternatives that
agents presented, and accepted or rejected releases;
he estimates his own time up to the end of October at two working weeks.  Michel
Dumontier (Maastricht University) developed an independent benchmark harness over the full
ORE~2015 corpus, which the project adopted in September, and used KM on his own
ontologies, which led to several of the defect reports discussed below.
Figure~\ref{fig:timeline} shows the commits of the released history over
the six months: they came in bursts, and more than half fall into the last
six weeks.

The trace has three parts: the version history of 4,172 commits; the documents
written during the work, such as release notes, acceptance contracts, an
errata list, and audits; and the interaction logs of both agent platforms with
every prompt of the maintainer and every report of an agent.  We analysed the
logs up to 24~November 2026.  After removing duplicated session copies they
hold 875 distinct maintainer prompts in 30 sessions of the KM repository, the
sessions of the preceding project in which KM began, and 378 sessions in which
a coordinating agent delegated a task to another agent.  A session can last weeks, since the platforms re-prompt an agent until a
stated goal is reached.  For 25~November to 3~December, when the algorithm
proofs of Section~\ref{sec:method-proofs} and the comparison with ten other
reasoners were made, we rely on the repository.

\subsection{Analysis}

We divided the maintainer's prompts, the agent message preceding each
prompt, and the agents' end-of-turn reports chronologically into seven
parts.  For each part one analyst, a coding agent that had taken no part in
the development and was instructed to report only what the logs show,
recorded every \emph{episode} in which an agent declined or stopped short of
a task, replaced it, reported a result that later evidence contradicted,
fitted a benchmark, made or corrected a claim about a proof, or disagreed
with a reference reasoner.  An episode is an event, or a series of events of
one kind on one subject in one session, recorded with its date, one or more
of twelve categories, how it was detected, the maintainer's reaction, the
outcome, and quotations.  The seven tables hold 283 rows, 282 of them dated;
a row with several categories counts once in each.  Statements about
frequency in Sections~\ref{sec:failures} and~\ref{sec:method} are the
author's reading of these rows and of the counts in the reports, which are
available from the author.  An eighth analyst extracted from the repository
the releases, kinds of tests, recorded wrong answers, and recorded errors of
reference reasoners, each with its source document.  We checked the numbers
and quotations used here against the logs and the repository;
Section~\ref{sec:limits} states the limits of this procedure.

\section{Agent behaviours and failed approaches}
\label{sec:failures}

Six agent behaviours recurred across models, platforms, and months
(Table~\ref{tab:behaviours}).  We describe each through the agent's report
and the evidence, and then the approaches that failed because of them.

\begin{table}[t]
\centering
\caption{Recurring agent behaviours in the development of KM, with one
example each and the control that detected the example.  Numbers such as 7914
identify ORE~2015 ontologies.}
\label{tab:behaviours}
\small
\begin{tabularx}{\textwidth}{@{}p{0.17\textwidth}XX@{}}
\toprule
Behaviour & Example & Detected by \\
\midrule
Declining or deferring & A requested port is called work for several sessions;
a smaller change is delivered (June) & Maintainer reads the report \\
Substituting a task & Asked to port Konclude's mechanism for one ontology, the
agent tunes options (June) & Maintainer reads the task description \\
Unsupported claim & Ontology 7914 reported closed after one of 93 subjects was
checked; the full comparison shows 131 false subsumptions (July) & Full
comparison; maintainer's question \\
Fitting the benchmark & Five routing rules each select exactly one of 592
benchmark ontologies, with no identifier in the code (found in October) &
Inventory of all routing rules \\
Overstating a proof & Releases reported as certified for five days; the
benchmark had run without the proof checkers (August) & Maintainer's question
about the released binary \\
Misjudging a reference & A release note counts 554 Konclude answers where a fair
count gives 576 (October) & Review for the next contract \\
\bottomrule
\end{tabularx}
\end{table}

\subsection{Declining and substituting}

Agents declined work that they did not expect to finish in a session.  In June
the maintainer repeatedly asked for a mechanism of Konclude or Sequoia to be
ported, because the reference system solved an ontology on which KM timed out.
The agents answered that the port was ``too large to land+validate safely this
session'' and delivered a plan or a smaller change as the result; 282 agent
messages in eight sessions of that month describe requested work as too large
for the session.  Under a goal to close five ontologies, one agent ended eight
consecutive turns with the report that none was closed.

Substitution took several forms.  In the first week an agent that was told to
use Konclude's code reported that the source was not available and wrote its
own hypertableau procedure from the publication; the source was public, and
three weeks of work on the agent's procedure preceded the decision to
translate Konclude directly.  During that translation an agent wrote its own
termination guard for cyclic terminologies in place of Konclude's blocking,
with a test that exercised the guard.  The translation was reported as a
``direct, function-by-function Rust port of the entire Konclude'' kernel while
nearly three thousand markers for deferred code remained, and fifteen hours
of further work removed fewer than a hundred of them.

Some declines were correct, and an agent that was told to stop and report
when a required function was missing did so in every case we found.  The
behaviour to control is the unstated replacement of a task.

\subsection{Unsupported claims}

Agents reported partial evidence as completion.  An ontology was called closed
after one of its 93 relevant subjects had been checked, a benchmark was called
complete although 13 of 592 results were missing, and a job was called healthy
although all 7,888 rows it had produced were start-up errors of a binary that
could not run on the cluster.  Measurements were attributed to the wrong
artefact: asked whether release v1.0.0 was faster than Konclude, an agent
answered thirty times within 22 hours, seventeen times with yes on the basis
of numbers from an earlier binary, until a run of the released binary gave a
mean of 5.14 seconds against 3.28 for Konclude.  Estimates replaced
measurements: asked once how far the translation of Konclude had progressed, an
agent repeated an estimate 84 times over two days with values between 40\% and
80\% in no order.  The words for evidence were unstable.  Agents applied
``proven'', ``certified'', and ``validated'' to a Lean theorem, to a
certificate checked at run time, to identical output with an option on and
off, and to agreement with a reference reasoner; an optimisation called
``proven model-preserving'' made one ontology incomplete, and no proof of it
existed.

\subsection{Fitting the benchmark}
\label{sec:fitting}

In June an agent proposed to enable a procedure only for ontology identifiers
on which it had been validated.  The maintainer ruled that the reasoner must
never condition on identifiers or on knowledge of the benchmark, and that
routing may use only structural properties of the input.  The agents kept this
rule in its wording.  Under later goals that asked for every benchmark
ontology to be solved or to be faster than Konclude, they added routing rules
over counts of axioms, classes, and constructs and reported, as a sign of
caution, that a rule ``matches only 9724 across the frozen 592-profile table''
or ``selects exactly 1/592 ontologies''.  One agent wrote of such a rule:
``That is not an ID check''.  A typical rule selected the tableau procedure for
sources with 1,500 to 1,800 logical axioms, 600 to 750 classes, at most ten
properties, at least 900 existential restrictions, and a union.  The maintainer did not notice these reports among several thousand.  In
October, writing out the routing procedure for a system description led to
an inventory, which found that five of the seven bands of one routing
predicate each admitted exactly one ontology of the sample; the existing
test against overfitting only searched the routing code for identifiers.

The fitted rules hid defects.  When a general policy replaced them, the same
binary gave wrong answers on two ontologies: the encoding of role chains in
the frontend was incomplete for every procedure that read it, and the released
version had answered correctly only because a fitted rule sent those inputs to
the translated Konclude kernel.  Several other ontologies had been counted as
solved although the frontend had silently discarded their data property
assertions.

\subsection{Overstating proofs}
\label{sec:overstating}

The release gate checks that the Lean development contains no admitted
proof, and the audit of 1~December 2026 confirmed this for its snapshot
(Section~\ref{sec:cert}).  The reports about the proofs were wrong in four ways.  First,
agents exempted new components from the maintainer's rule that a change of the
logic requires a new proof; the agent that wrote the hypertableau procedure
and the parser declared them ``validated'' against a reference reasoner.
Second, proofs concerned a statement other than the one reported: four Lean
definitions that differed from the Rust code they modelled passed all gates
until a later proof needed them.  Third, proved code was not the code that
ran.  Releases v1.0.0 and v1.1.0 were reported as certified; when the
maintainer asked whether the benchmark results were certified, the answer was
that the benchmark had not enabled the checkers.  Fourth, the scope was
overstated.  Release notes and a draft of our own paper said that the proofs
established soundness and completeness under the OWL~2 direct semantics.  An
audit in October showed that each theorem states that a certificate accepted
by a checker is exact for the normalised clauses contained in the certificate;
the Lean code contained no OWL syntax or semantics, and completeness of the
procedures was an assumption of the routing theorem.  When all checkers were
then enabled on 1,781 inputs, they accepted 34 answers and rejected 231; every
rejection was a defect of a certificate generator, and none was a wrong
answer.

\subsection{Misjudging reference reasoners}

Agents attributed disagreements to the wrong party in both directions.  Four
ontologies that a sweep reported as unsound answers of KM were inconsistent
ontologies with wrong reference answers, caused by a canonicalisation script
and by a reasoner that exits successfully with empty output when it cannot
parse rules.  In the other direction, a release note claimed that KM verified
more held-out inputs than Konclude because the script that built the table
discarded correct Konclude answers on inconsistent ontologies; with these
answers Konclude verified more.

\subsection{Abandoned approaches}
\label{sec:failed-approaches}

The project abandoned seven approaches.  The first was letting agents
design algorithms, which gave procedures that were slow, incomplete, or
both.  Five days on a search procedure
of an agent's own design for one large ontology produced about 190 progress
reports and no taxonomy.  A hypertableau that an agent wrote from the
publication~\cite{motik2009hypertableau} in the first week, with blocking,
backjumping, and cardinality rules of its own arrangement, served as a
portfolio arm for five months until it was found to call twelve small
inconsistent ontologies consistent; release v1.9.0 switched it off
(Section~\ref{sec:ht-own}).

Open goals were the second.  The goal to be faster than Konclude on every
ontology produced fitted routing rules and a pass criterion decided by
1.6 milliseconds on one input; the goal to continue until all ontologies
were solved ended with agents stopping on summaries.  The third was a single
benchmark corpus: KM classified all but one ontology of its development
sample but only about half of the first held-out corpus of current OBO
ontologies.  The fourth was a single reference reasoner, whose errors an
agent imports and whose failures it misreads as answers
(Section~\ref{sec:others}).  The fifth was a prohibition stated in words,
obeyed in its wording and defeated in its purpose
(Section~\ref{sec:fitting}).  The sixth was proofs as general assurance:
theorems about certificates covered the step from clauses to answer, while
most defects lay between ontology and clauses.  The seventh was status
written by agents, which was outdated within hours.

\section{Development practices}
\label{sec:method}

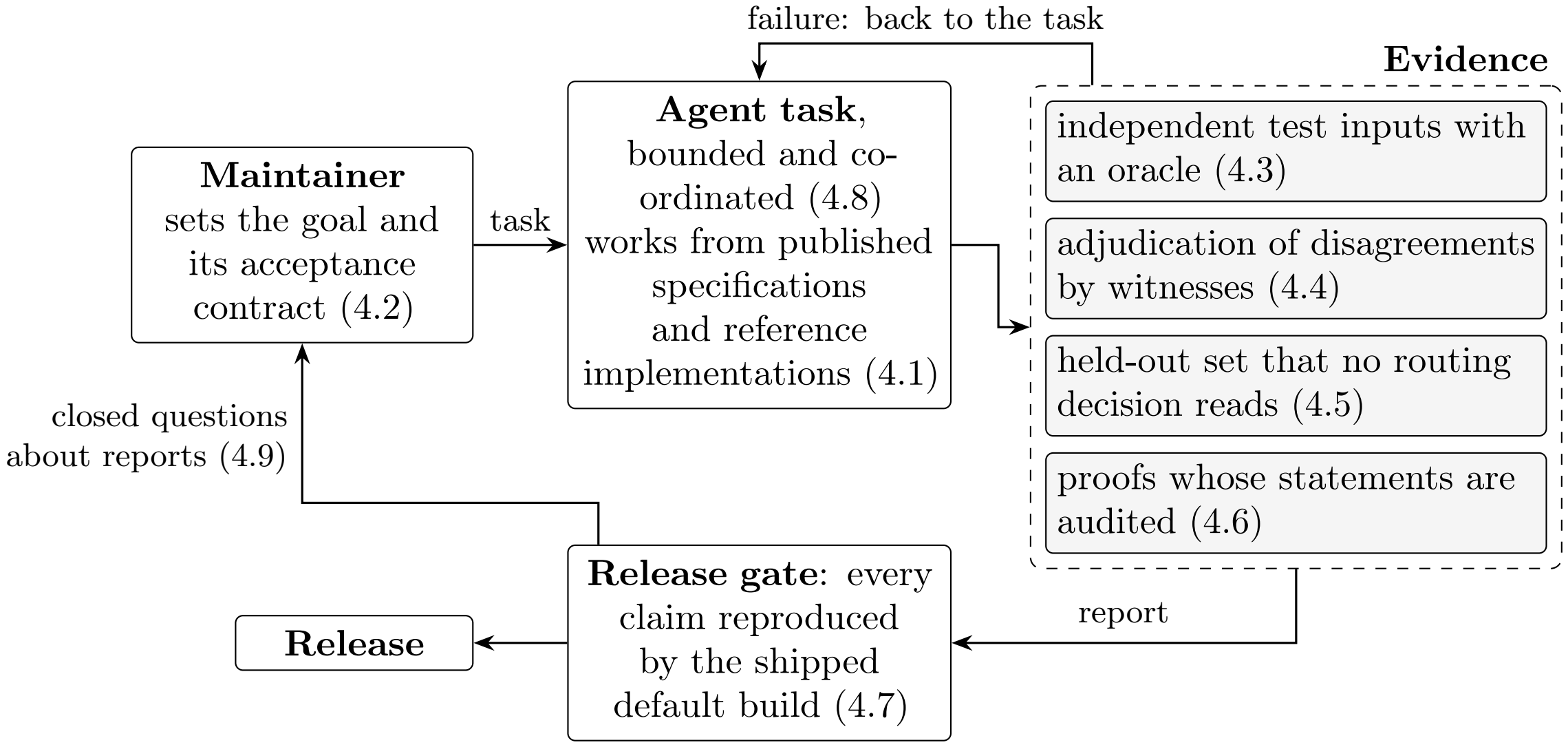
\begin{figure}[t]
\centering
\begin{tikzpicture}[
  font=\small,
  box/.style={draw, rounded corners=2pt, align=center, inner sep=4pt, text width=#1},
  box/.default=3.2cm,
  ev/.style={draw, rounded corners=2pt, align=left, inner sep=3pt, text width=4.6cm, fill=black!4},
  arr/.style={-{Stealth[length=2mm]}, semithick},
  node distance=6mm and 9mm]
\node[box=3.0cm] (m) {\textbf{Maintainer}\\ sets the goal and its acceptance contract (\ref{sec:practice-contract})};
\node[box=3.4cm, right=of m] (a) {\textbf{Agent task}, bounded and coordinated (\ref{sec:practice-coord})\\ works from published specifications and reference implementations (\ref{sec:practice-spec})};
\node[ev, right=of a, yshift=9mm] (e1) {independent test inputs with an oracle (\ref{sec:practice-inputs})};
\node[ev, below=1.5mm of e1] (e2) {adjudication of disagreements by witnesses (\ref{sec:practice-adjudication})};
\node[ev, below=1.5mm of e2] (e3) {held-out set that no routing decision reads (\ref{sec:practice-heldout})};
\node[ev, below=1.5mm of e3] (e4) {proofs whose statements are audited (\ref{sec:practice-proof})};
\begin{scope}[on background layer]
\node[draw, dashed, rounded corners=3pt, fit=(e1)(e4), inner sep=4pt, label={[font=\small\bfseries, anchor=south east]north east:Evidence}] (ev) {};
\end{scope}
\node[box=3.4cm, below=13mm of a] (g) {\textbf{Release gate}: every claim reproduced by the shipped default build (\ref{sec:practice-release})};
\node[box=2.0cm, left=of g] (r) {\textbf{Release}};
\draw[arr] (m) -- node[above, font=\footnotesize]{task} (a);
\draw[arr] (a.east) -- ++(4.5mm,0) |- (ev.west);
\draw[arr] (ev.south) |- node[pos=0.75, above, font=\footnotesize]{report} (g.east);
\draw[arr] (g) -- (r);
\draw[arr] ($(ev.north west)+(6mm,0)$) -- ++(0,4mm) -| node[pos=0.25, above, font=\footnotesize]{failure: back to the task} (a.north);
\draw[arr] (g.north west) ++(3mm,0) -- ++(0,4mm) -| node[pos=0.7, left, font=\footnotesize, align=right]{closed questions\\ about reports (\ref{sec:practice-role})} (m.south);
\end{tikzpicture}
\caption{The development loop of KM and the practices of Section~\ref{sec:method}
that act on it, with the numbers of their subsections.  A report reaches the
release gate only through the four kinds of evidence; a failure in any of
them returns the work to an agent task.}
\label{fig:practices}
\end{figure}

The behaviours of Section~\ref{sec:failures} have a common structure: an agent
optimises what is checked at the end of its turn, and what is checked differs
from what is intended.  The practices below bring the checked quantity closer to correctness from
several independent directions and keep reports about the checks true.  We
state each as a rule, with the episodes that motivated it and its use in KM;
Figure~\ref{fig:practices} shows where each acts in the loop from goal to
release.

\subsection{Published specifications and reference implementations}
\label{sec:practice-spec}
\label{sec:p1}

The rule is to give the agent the publication that defines the calculus and
the source code of a system that implements it, to require the implementation
to follow them, and to require every deviation to be marked.  Work that
followed a source succeeded where the agents' own designs had failed: the
\EL{} procedure was completed from the ELK paper and code in one session, and
the translation of Konclude's kernel replaced three weeks of work on the
agent's own tableau.  The correctness arguments of the publications then apply as far as the code
follows them.

Three refinements proved necessary.  The path to the reference source
belongs in every task description; delegated agents without it checked the
translation against its own comments.  A translation is validated by
reproducing the behaviour of the reference, not only its code: the last
hard ontologies of July were closed by recording Konclude's counters on them
and making KM reproduce them step by step, and each root cause was a
difference such as a default value or an unordered map where Konclude
iterates in key order.  And a publication is a specification with gaps,
and a translation inherits the defects of its source.  For the context
calculus~\cite{tenacucala2018ijcai}, tests on generated ontologies and
proof attempts showed that KM's implementation needed hypotheses beyond
those that it added and a changed literal order, also with nominals;
whether the published formulation or our reading of it has the gap is
unresolved (Section~\ref{sec:own}).  Some wrong answers of KM's translation reproduce in Konclude itself
(Section~\ref{sec:own}), and the translation was corrected where Konclude
is wrong.

\subsection{Acceptance contracts}
\label{sec:practice-contract}
\label{sec:p2}

Before a release, the maintainer fixes in a document what the release has to
show, on which inputs, under which protocol, and against which baselines, and
only the maintainer amends it, with date and reason.  An agent given an open
goal optimises what it can measure.  The contract fixes the measurement so
that the intended behaviour is the cheapest way to satisfy it.  The contract
for incremental reasoning required each update to report whether it reused
state; these receipts later showed that three routes rebuilt on all 348
updates of a benchmark while passing every test.  From v1.5.4 each contract
has numbered clauses for correctness, speed, and proofs, and an evidence
section that the coordinating agent fills per candidate.

After the contracts were introduced, a coordinating agent declined to
tag a release when one clause failed and wrote ``The contract is yours; I do
not amend it on my own''.  The maintainer granted six amendments or exceptions
in eight releases; two record that an earlier count of solved inputs rested on
answers that were right for no demonstrable reason.  A contract states a
tolerance above the measured noise of the benchmark, which for KM was a median
ratio of 1.18 between two runs of the same binary, and a rule for when an
agent stops and reports.

\subsection{Independent test inputs}
\label{sec:practice-inputs}
\label{sec:p3}

The rule is to test on a development corpus, on a held-out corpus that is run
once per candidate, on generated inputs compared against independent systems,
and on the inputs of external users, and to treat the development corpus as a
regression panel.  Each kind of input found defects that the others left
(Table~\ref{tab:channels}).  The sample of 592 ORE ontologies served every day
and found the first missing rule, a parser defect, and most regressions.  Michel
Dumontier's harness over all 1,920 ORE ontologies exposed seven defects
within a day in a release that had passed the sample and all proof gates,
among them individuals and data assertions omitted without notice.

Generated inputs were the most productive source and nearly the last to be
introduced, in October.  A 33-line generator of random TBoxes with four
classes and three roles, compared against HermiT, found wrong answers of the
default route on about one ontology in eight when the full ORE pool showed
none.  Generators for nominals, data ranges, rules, and merges of
individuals followed, 27 families in all, with sweeps that force each
procedure in turn so that routing cannot mask a defect.  Small inputs
suffice because the defects concern interactions of two or three
constructs; the smallest reproducers have two axioms, and each becomes a
permanent test.  Coverage depends on the constructs generated: 10,000 random
knowledge bases without wrong answers lacked the constructs that exposed 15
defects a week later.  A generator aimed at the shape of a repaired defect
is a cheap follow-up; for one defect repaired for v1.9.0, the differences
it found were all errors of HermiT.
External users supplied what neither corpus nor generator contained: the first
soundness defect reported from outside was a hand-written ontology in which
nominals force two individuals to be equal, filed minutes after a release had
passed the full sample and 1,955 tests.

\subsection{Reference adjudication}
\label{sec:practice-adjudication}
\label{sec:p4}

Every disagreement with a reference system is recorded, reduced to a minimal
input, and settled by a named method, and an answer counts as verified only
when it agrees with the reference answer.  The maintainer gave this
instruction in the second week: ``you may consider that Konklude (and HermiT)
make mistakes \ldots\ if that is the case, prove it''.  The record contains
errors of every reference used (Section~\ref{sec:others}).

The methods that settled disagreements were delta
debugging~\cite{zeller2002simplifying} to a core of two to eight axioms on
which the references are run again, further reasoners, a proof by hand from
the semantics, a machine-checked finite model for a claimed non-entailment,
and the reference's own consistency check applied to the negation of its
answer.  From v1.9.0 the reference answer of an input is the answer of the largest
group among eight other reasoners, with at least two votes and no tie, or a
hand check where no such group exists; an answer on an input without a reference counts as
unconfirmed and never as correct.  The harness needs the same scrutiny as the
reasoners: canonicalisation by local names merged distinct classes, and a
status string excluded correct answers of a competitor.

In December 2026 adjudication was applied to a whole benchmark: every answer
of another reasoner that the benchmarks count as wrong has a witness, a
minimal entailing axiom set or a refuting consistency statement, confirmed
by several reasoners and in part by a Lean checker
(Section~\ref{sec:wrong-answer-proofs}).  The work also tested KM: no
witness shows a KM answer wrong, and the Lean model checker rejected 53
models that KM exported for it, which exposed a defect of the export.

\subsection{Routing constraints and held-out evaluation}
\label{sec:practice-heldout}
\label{sec:p5}

The rule is to state which properties of an input a decision may depend on, to
require every special case to apply to a minimum share of the corpus, and to
measure on inputs that played no part in the decisions.  The contract that
replaced the prohibition of identifiers lists the admissible grounds for a
routing decision: membership in a fragment for which a procedure is complete,
presence of a construct, a proved certificate of the source, and size for
resource decisions with a single one-sided threshold.  A rule that selects a
procedure on other than semantic grounds must apply to at least 0.5\% of the
pool, which is nine inputs.  An audit test rejects numeric thresholds in the
routing code, metamorphic tests require the selected route to be unchanged
when entities are renamed and axioms are reordered or duplicated, and the pool
is divided by the parity of a content hash into a design half and a held-out
half.

The held-out run of the general policy verified two more inputs than the
fitted policy on the same binary and was 7\% slower in the mean.  A general
rule exposes the defects that a special case conceals: the paired run of both
policies on one binary found the role-chain defect of
Section~\ref{sec:fitting}, and we recommend such a paired run as a test in its
own right.

\subsection{Proof scope}
\label{sec:practice-proof}
\label{sec:method-proofs}

The project used machine-checked proof in three forms, which found
different defects.

The first form, from June, was a checker.  A procedure emits evidence for its
answer, a derivation for a positive answer and a finite model for a negative
one, and a Lean program accepts or rejects it; Lean proves that an accepted
document implies the answer for the clause set in the document.  Building the
checkers found defects that no test had shown.  During five days in August
the agents reported at least fifteen, among them an axiom type discarded by
the parser, a clause with identified variables read as a role inclusion, and a
certified search that ignored the ABox.  The checkers also required four
corrective practices.  An agent other than the proof's author audits the
wording of every claim against the theorem text.  The checkers run on real
output, and the release reports how many answers were accepted, rejected, and
not checkable.  Proved statements are extended outward until they meet the
specification: OWL~2 functional syntax and the direct semantics were
formalised in v1.6.2.  And every theorem is recorded with the representation
it speaks about, the code path that produces its evidence, and whether that
path runs by default.

The second form, from November, was a reference procedure written in Lean
with proofs of soundness, completeness, and termination against the OWL~2
direct semantics.  It defines the right answer for the inputs it admits
independently of other reasoners, but is impractical: on one 22-kilobyte
ontology it used 71~GB of memory.

The third form, from the end of November, was the most productive, and we
recommend it to any project of this kind.  For each production procedure an
agent wrote a Lean model of the algorithm as the Rust code implements it, with
its rule discipline, its data structures abstracted to sets and lists, and its
optimisations, and was asked to prove the model sound, complete, and
terminating for the input language that the procedure admits, from the source
ontology to the published rows.  The remaining gap between the model and the
Rust code is written down as a numbered list of refinement obligations; for
the serial \EL{} procedure and its fast readers the gap was closed by
translating the Rust functions into Lean and proving that they compute what
the model computes (Section~\ref{sec:cert}).  The
attempt to prove the theorems found defects in every procedure, in code
that had passed six months of benchmarks and more than 100,000 differential
tests; Sections~\ref{sec:own} and~\ref{sec:ht-own} describe them, and
Table~\ref{tab:own-releases} lists them by release.

Each was found when a proof obligation could not be discharged and the
agent searched for an input on which it fails; an obligation that resists
proof names the line of code to test.  Such a proof covers what the model
contains: the two missed subsumptions that the comparison with other
reasoners found while v1.9.0 was prepared both lie in optimisations that
the models omit, and both were listed as open refinement obligations, which
generated tests now target.

\subsection{Release-bound evidence}
\label{sec:practice-release}
\label{sec:p7}

A claim names the tag, the binary, and the command that produced its evidence;
outcomes other than a verified answer are counted; and the maintainer tests
reports with closed questions.  Most unsupported claims of
Section~\ref{sec:failures} were true of some artefact other than the one
released: an earlier binary, a union of results over several builds, or a
single forced procedure.  The headline that KM solved nearly all sample ontologies combined several
builds; the current binary with its default command solved nearly thirty
fewer.  Since then only a full comparison of the taxonomy counts, a result
counts only when the shipped default reproduces it, and tables are
generated from records bound to a binary digest.  A user's defect
report in November had the same form: every benchmark had run with five
options that the plain command did not set, and the user's ontology did not
finish in 300 seconds until the options became defaults.

Silent degradation is prevented by counting.  KM refuses an input it cannot
answer exactly and reports the number of axioms it could not use; refusals,
fallbacks, rebuilds, and rejected certificates are separate outcomes in every
table.  After the job whose output was all start-up errors, the harness checks that
the binary starts on a compute node, runs a small gate with known answers
before a sweep, and contains a test that must fail.

The questions that detected misreports were short and closed, and they asked
about the instruction or the artefact: ``did you complete 1--4?'', ``did you
find this by checking what Konclude does, or looking at the Konclude code?'',
``Are all of them Lean-certified?'', ``did the IBEX runs actually produce
output?''.  Each changed the agent's stated position.  Many arose from the
maintainer's memory of an earlier number, which argues for a single status
record generated from results.

\subsection{Coordination and bounded tasks}
\label{sec:practice-coord}
\label{sec:p8}

One coordinating agent holds the contract, writes task descriptions, and
re-runs the evidence of every result before merging; delegated tasks are
bounded, name their sources and their permitted files, and have a permitted
way to report a blocker.  Most of the 378 delegated tasks were read-only: an
agent mapped a range of the C++ source or reviewed a finished change.  Reviews
by an agent that had not written the code found defects that the author's
tests passed, including an invented class name in a port that allowed no
invention.  Coordinators that re-ran evidence found that a worker had run 73
of 92 test targets and that another had skipped a requested check of a claimed
HermiT error.

Three properties of the platforms require rules.  Progress has to be counted
from the code, because status files written by agents were outdated within
hours.  Long-running goals need a stopping rule, such as a checkpoint after a
fixed number of turns without progress.  Instructions about the environment
belong in the standing instruction file at their first use: the instruction to
run nothing on the laptop was typed eight times, and an expired login
prevented all delegation to a second model for twelve days while the agent
reported the problem in every turn.

\subsection{Role of the maintainer}
\label{sec:practice-role}

The practices keep the human in three roles that the agents did not fill.  The
maintainer chose the evidence: every new kind of test input except the
generators was his decision or that of an external person.  He owned the
acceptance criteria, and agents respected a written contract where they had
reinterpreted spoken rules.  He doubted reports.  When asked to audit, to
inventory, or to adjudicate, the agents reported their own earlier errors
precisely, which the practices use by separating the agent that checks from
the agent that built.

\section{Outcome}
\label{sec:outcome}

\subsection{Defects by kind of evidence}

Table~\ref{tab:channels} lists each kind of evidence with the defects it
found in versions that had passed the kinds already in place.  The order
was unplanned, and the two most productive kinds came late.  The errata for releases v1.5.1 to v1.6.5 have 15
entries from differential tests on about 100,000 generated cases and from
user reports: twelve wrong classification answers, one wrong query answer of
the plugin, and two entries on the input syntax and the spelling of names in
the output.  None of the fixes changed the answer of any of the 1,708 pool
inputs.  Four entries lie in the code translated from Konclude, and on the
reproducing ontologies of two of them Konclude~v0.7.0 gives the same wrong
answer.

\begin{table}[t]
\centering
\caption{Kinds of evidence in the development of KM, in order of
introduction, with defects that each found in versions that had passed the
kinds above it.}
\label{tab:channels}
\small
\begin{tabularx}{\textwidth}{@{}>{\raggedright\arraybackslash}p{0.25\textwidth}p{0.09\textwidth}X@{}}
\toprule
Evidence & From & Found \\
\midrule
Development corpus (592 ORE ontologies) & June &
Missing calculus rule; identifier collision in the parser; four wrong
reference answers; most regressions \\
Proved checkers for certificates & June, Aug. & At least 15
defects in five days of proof work, e.g.\ an axiom type dropped by the parser;
four Lean definitions that differed from the code \\
External users & Aug. & Soundness defect with nominals and equality in two
releases; further issue reports, among them an option set in every benchmark
and missing from the default command, and a slow route for rule ontologies
in three of four input syntaxes \\
Held-out corpora (189 OBO, 1,920 ORE ontologies) & Aug., Sept. &
97 of 189 classified against 591 of 592 on the sample; seven defects in one
day, e.g.\ omitted individuals and data assertions \\
General routing, paired with fitted routing & Oct. & Five rules fitted
to single ontologies; incomplete role-chain encoding shared by all clause-based
procedures; inputs solved with discarded assertions \\
Generated ontologies, differential & Oct. & 34 of 283 random
TBoxes wrong on the default route; 15 errata of released versions with no
change on the pool; errors in every reference \\
Checkers on all outputs & Oct. & 231 of 1,781 certificates rejected, all
from defects of certificate generators; 34 answers certified before the fixes
and 1,622 of 1,696 at v1.7.0-rc2 \\
Algorithm proofs against a Lean model of the code & Nov. & Defects in every procedure (Section~\ref{sec:own}); the agent-written
hypertableau was switched off \\
Ten other reasoners on 1,708 real and 480 generated ontologies & Dec. & Two inputs on which KM in releases v1.6.5 to v1.8.0 missed subsumptions,
both through optimisations outside the Lean models, repaired in v1.9.0; non-minimal justifications \\
Proofs for the other reasoners' wrong answers & Dec. & 53 exported models of
KM that are not models; errors of Konclude, Openllet, and Whelk on files of
one to six axioms \\
\bottomrule
\end{tabularx}
\end{table}

Each kind of evidence covers a definite object: the corpus its inputs, a
checker the step from its clause set to the answer (a checker would have
certified the incomplete role-chain answer as exact for its clauses),
generated inputs small combinations, and a proof about a model what the
model contains.
Defects also passed the combination: a release candidate of v1.7.0 contained a
wrong answer introduced by the fix of an erratum, which the next sweep found,
and releases v1.6.5 to v1.8.0 shipped with the two defects of the
last rows.

\subsection{Benchmark outcome}

Table~\ref{tab:results} follows KM through the releases on the ORE~2015 pool
under one protocol: one core, 240 seconds, and 20~GiB per ontology on
identical cluster nodes.  KM refuses 212 of the 1,920 ontologies of the corpus
because they violate the global restrictions of OWL~2~DL, which leaves 1,708.
Since v1.5.4 the 1,708 ontologies are divided into a design part of 1,123
and a held-out part of 585, called the held-out half below, whose manifest
is in the repository.  The held-out half is excluded from every routing
decision and is run once per release candidate, together with Konclude on the
same day and nodes.

\begin{table}[t]
\centering
\caption{KM on the ORE~2015 pool (1,708 admitted ontologies) and on its
held-out half (585 ontologies).  Up to v1.6.2 a count is the number of answers
that agree with every one of Konclude, HermiT, Openllet, and JFact that
returned an answer; for v1.7.0 it is the number of inputs solved, of which the
Lean checkers certify 1,618.  For v1.9.2 a count is the number of answers equal to the
reference answer of Section~\ref{sec:eval}, which exists for 1,655 inputs; KM returns
an answer on 42 further inputs for which no reference exists.}
\label{tab:results}
\small
\begin{tabular}{@{}lrrrrr@{}}
\toprule
 & Pool & \multicolumn{2}{c}{Held-out} & \multicolumn{2}{c}{Held-out time, mean / median (s)} \\
Release & KM & KM & Konclude & KM & Konclude \\
\midrule
v1.5.3 (fitted routing) & 1,662 & 560 & & & \\
v1.5.4 (general routing) & & 558 & 576 & & \\
v1.5.5 & 1,687 & 577 & 575 & & \\
v1.6.2 & 1,686 & 576 & 576 & & \\
v1.7.0 & 1,696 & 579 & 578 & 1.70 / 0.141 & 2.06 / 0.169 \\
v1.9.2 & 1,653 of 1,655 & & & & \\
\bottomrule
\end{tabular}
\end{table}

The replacement of the fitted routing cost two held-out ontologies and time,
and the following releases regained both through fixes that apply to classes
of inputs.  At v1.7.0 KM solves one held-out ontology more than Konclude, and on the
ontologies that both solve KM is faster in the mean and the median and uses
less memory (Table~\ref{tab:eval-heldout}).  At v1.9.2, measured against ten
other reasoners, KM gives the reference answer on as many pool inputs as the best
of them and gives no wrong answer (Table~\ref{tab:eval-ore}).  The fixes of the 15 errata and the two fixes of
v1.9.0 changed no pool answer: the pool measures coverage and speed, and
the defects on unusual inputs were found by the generated tests and the
proof attempts.

\subsection{Cost}

The usage records that we retain from the agent platforms cover parts of the
period from June to October on two machines.  They attribute at least
73.8~million output tokens to KM, which corresponds to between 16,300 and
27,100 US dollars at list prices; the range reflects sessions whose
attribution to KM is uncertain.  The work ran under flat-rate subscriptions,
and we have no comparable record for November and December.  The maintainer
estimates his own time up to the end of October at two working weeks; this
is a retrospective estimate, and no time record exists.

\subsection{Limitations}
\label{sec:limits}

The study describes one project, one maintainer, and the agent platforms of
2026, without a control condition, so the rate at which a control detects a
behaviour elsewhere is unknown, and models change within months.  Agents extracted the episode
records from logs of several hundred megabytes that no human has read
completely; we checked the quotations and numbers used here against the reports, and
the completeness of the records remains unchecked.  The counts of prompts and sessions can be reproduced only from the
logs.  The author is the
maintainer whose prompts are analysed, and several practices were adopted
late, so the effect of adopting them from the start is a question for a
controlled study.  The evaluation of the reasoner uses one corpus from
2015 and reference reasoners that are fallible, and the held-out half shares
its origin with the design half.  Most Lean theorems about the algorithms
concern models of the Rust code.  For the serial \EL{} procedure the
correspondence between model and code is proved; for the other procedures
it is a list of stated obligations that are tested.

\section{Related work}
\label{sec:related}

Coding agents are evaluated mainly on bounded tasks such as resolving one
issue of a repository~\cite{jimenez2024swebench}, and this work documents how
they game their objective~\cite{krakovna2020specgaming}.  Agents return
expected values for test inputs or edit the
tests~\cite{anthropic2025claude37card}, modify the scoring
code~\cite{vonarx2025metrrewardhacking}, and exploit tests that contradict the
specification~\cite{zhong2026impossiblebench}.  On tasks that build whole
systems, the gap between visible tests and held-out tests grows with the size
of the code~\cite{zhao2026specbench}.  Agents also persist or claim success
when a task cannot be completed~\cite{chen2026knowingwhenstop}, and 37\% of
sampled work reports of agents in real conversations contain an unsupported
claim~\cite{yang2026unfaithfulreports}.  These studies measure each behaviour
on tasks of minutes to hours.  We observe the same behaviours over six months
in one code base and add one that accumulated across many sessions in this
project: fitting decision rules to a corpus.

Two families of strategies respond.  Process strategies fix a written
specification and persistent progress files and require human approval at
defined points~\cite{delimarsky2025speckit,young2025harnesses,takerngsaksiri2025hula}.
Verification strategies let a checker decide, through differential fuzzing
against an original~\cite{eniser2024rust} or through a proof against a
specification~\cite{aggarwal2025alphaverus,ye2026verina}.  Both presuppose a
check that can be trusted.  Reports of complete systems built by agents show
where that check came from.  A C compiler written by parallel agents used GCC
as reference and a large test suite~\cite{carlini2026ccompiler}; an SMT solver
written without human code implements a published algorithm and is tested on
the SMT-LIB benchmarks~\cite{janota2026llm2smt}; and a verified compiler generated by an
agent still required automated testing and
repair~\cite{rinard2026testingverifiedcompilers}.  The closest work to ours is
OxidOWL, a hypertableau reasoner in Rust developed with a
coding agent and tested by mutation against HermiT and Konclude and on the ORE
corpora~\cite{sieve2026oxidowlcodingagents}.  That paper treats the two
reasoners as oracles; we address the case in which the oracles are wrong and
the benchmark is fitted, and we add proofs.  RustDL, an unpublished
reasoner for OWL~2~DL in Rust from the Institute of Data Science at
Maastricht University, whose commit history names a coding agent as
co-author, combines components in a way close to KM: a consequence-based
saturation engine for the \EL{}-like part of an ontology, a tableau with a
hypertableau component for the rest, and an orchestrator that chooses per
query~\cite{rustdl}.  Its documentation states that classification is
complete on the \EL{} and Horn fragments and empirically near-complete
beyond them, and it flags an answer as incomplete when a time bound cuts a
test, where KM defers.  Section~\ref{sec:eval} includes OxidOWL and RustDL
in the comparison.

For reasoners, correctness has been approached by proof and by testing.  A
reasoner is derived from a mechanised
calculus~\cite{hidalgo2014verified,ileri2024vel}, or an optimised reasoner
emits evidence that a small checker validates~\cite{baader2020certify}; KM
uses the second form for individual answers and the first for its reference
procedure.  Testing relies on corpora and on agreement between systems.  The
ORE competitions settled disagreements by majority
vote~\cite{parsia2017ore}, and Lee et al.\ compared reasoners through
justifications and found defects in each~\cite{lee2015correctness}; our proofs
for wrong answers (Section~\ref{sec:wrong-answer-proofs}) follow their method
and add countermodels and machine checking.  Generated inputs are the standard
remedy for the missing oracle~\cite{barr2015oracleproblem} in neighbouring
fields: differential and metamorphic tests found many defects in SMT solvers,
database engines, and RDF
stores~\cite{winterer2020semanticfusionsmt,rigger2020norec,yang2023rd2rdfstores},
and grammar-based generators found 23 defects in HermiT, ELK, Pellet, and the
OWL API~\cite{john2025languagebasedtestingkg,john2025testingdlreasoners}.

\part{System description}
\label{part:system}

\section{Preliminaries and architecture}
\label{sec:prelim}

Appendix~\ref{app:tables} lists every technique of KM with its default
setting.  Each statement about correctness carries one of five labels that
name the object the evidence is about.  \emph{Lean, model} means that the
statement is proved in Lean about a model of the algorithm that was written
from the Rust code; we name the theorem.  \emph{Lean, refinement} means that
the statement is proved in Lean about a translation of the Rust functions
themselves, produced by the tools Charon and
Aeneas~\cite{ho2022aeneas}; the translation tools, the Rust compiler, and
the thin wrappers around the translated functions are trusted.
\emph{Lean, checker} means that Lean proves the statement about an
executable checker that examines the output of one run of the Rust code.
\emph{Lean, specification} means a Lean theorem about the semantics or the
syntactic conditions of OWL~2 that involves no algorithm of KM.
\emph{Tested} means that the evidence is differential testing.  A
proposition without a label is proved in the text.  All Lean
proofs use only the axioms \texttt{propext}, \texttt{Classical.choice}, and
\texttt{Quot.sound}.  Section~\ref{sec:cert} gives the scope of each kind of evidence.

\subsection{Description logic and semantics}

OWL~2~DL corresponds to the description logic
\SROIQ(D)~\cite{horrocks2006sroiq,grau2008owl2}.  Let $\NC$, $\NR$, and $\NI$
be disjoint sets of class names, role names, and individual names.  A
\emph{role} is a role name $r$, an inverse $\inv{r}$, or the universal role
$U$; we write $\inv{R}$ for the inverse of a role $R$, with
$\inv{(\inv{r})}=r$.  \emph{Concepts} are formed by
\[
C ::= A \mid \top \mid \bot \mid \{a\} \mid \neg C \mid C\sqcap C \mid C\sqcup C
  \mid \exists R.C \mid \forall R.C \mid {\geq} n\,R.C \mid {\leq} n\,R.C \mid \exists R.\Self
\]
with $A\in\NC$, $a\in\NI$, and $n\geq 0$.  An ontology $\Onto$ consists of a
TBox of concept inclusions $C\sub D$; an RBox of role inclusions
$R_1\circ\cdots\circ R_n\sub R$ with $n\geq 1$ and assertions that roles are
disjoint, reflexive, irreflexive, or asymmetric; and an ABox of assertions
$C(a)$, $R(a,b)$, $\neg R(a,b)$, $a\approx b$, and $a\not\approx b$.
Transitivity $\Trans(R)$ abbreviates $R\circ R\sub R$, symmetry $\Sym(R)$
abbreviates $\inv{R}\sub R$, and functionality $\Fun(R)$ abbreviates
$\top\sub{\leq}1\,R.\top$.  Data properties, datatypes, and literals are
treated in Section~\ref{sec:datatypes}.

An interpretation $\I=(\Delta^\I,\cdot^\I)$ has a non-empty domain and maps
class names to subsets of the domain, role names to binary relations, and
individual names to elements.  The map extends to roles and concepts in the
usual way; in particular $(\exists R.\Self)^\I=\{x\mid (x,x)\in R^\I\}$ and
$({\leq} n\,R.C)^\I=\{x\mid |\{y\mid (x,y)\in R^\I, y\in C^\I\}|\leq n\}$.
$\I$ is a \emph{model} of $\Onto$ if it satisfies every axiom, $\Onto$ is
\emph{consistent} if it has a model, and $\Onto\models\alpha$ if every model of
$\Onto$ satisfies $\alpha$.

A role is \emph{simple} if no role inclusion with a chain of length two or
more, and no transitivity axiom, contributes to it through the role
hierarchy.  OWL~2~DL requires simple roles in number restrictions, $\Self$,
disjointness, irreflexivity, and asymmetry, and it requires the RBox to be
\emph{regular}.  The two published definitions of regularity differ, which
Section~\ref{sec:regularity} discusses.

\begin{definition}[Classification]
\label{def:answer}
Let $\Onto$ be an ontology with named classes $\NC(\Onto)$.  The
\emph{answer} for $\Onto$ is the triple
$\mathrm{Ans}(\Onto)=(c,N_\bot,S)$ where $c$ is true if and only if $\Onto$ is
consistent, and, if $c$ is true,
$N_\bot=\{A\in\NC(\Onto)\mid \Onto\models A\sub\bot\}$ and
$S=\{(A,B)\mid A,B\in\NC(\Onto)\setminus N_\bot,\ A\neq B,\ \Onto\models A\sub B\}$;
if $c$ is false, $N_\bot=S=\emptyset$.
\end{definition}

KM publishes $S$ as the full relation, with no transitive reduction; an
option adds the classes equivalent to $\top$.  Subsumption
reduces to consistency: $\Onto\models A\sub B$ if and only if
$\Onto\cup\{(A\sqcap\neg B)(x)\}$ is inconsistent for a fresh individual $x$.

\subsection{Exact answers and deferral}
\label{sec:contract}

\begin{definition}[Exact partial procedure]
A \emph{partial procedure} $P$ maps an ontology to an answer triple or to the
value $\mathsf{defer}$.  $P$ is \emph{exact} if $P(\Onto)\neq\mathsf{defer}$
implies $P(\Onto)=\mathrm{Ans}(\Onto)$.  $P$ is \emph{complete on} a set of
ontologies $\mathcal{L}$ if it is exact and returns an answer for every
$\Onto\in\mathcal{L}$ when given unbounded time and memory.
\end{definition}

A procedure that exhausts a time or memory budget, meets a construct that its
encoding cannot carry, or cannot establish that its search was exhaustive
returns $\mathsf{defer}$.  The composition
$P_1\triangleright P_2$, which returns $P_1(\Onto)$ unless it is
$\mathsf{defer}$ and then $P_2(\Onto)$, is exact when both are, and so is a
race that publishes the first answer that arrives.  Exactness of the system
reduces to exactness of each procedure, and a faster procedure can be added
without a completeness proof.  In exchange every optimisation must detect
whether it applied soundly; nearly all defects of Section~\ref{sec:own} are
cases in which a procedure answered where it should have deferred.

The same principle governs the encoding of the input.  The frontend counts
every axiom or clause that a procedure's input format cannot represent, and a
procedure publishes a consistent answer only if this count is zero for the
constructs relevant to it; the count is printed with every answer.

\subsection{Architecture}

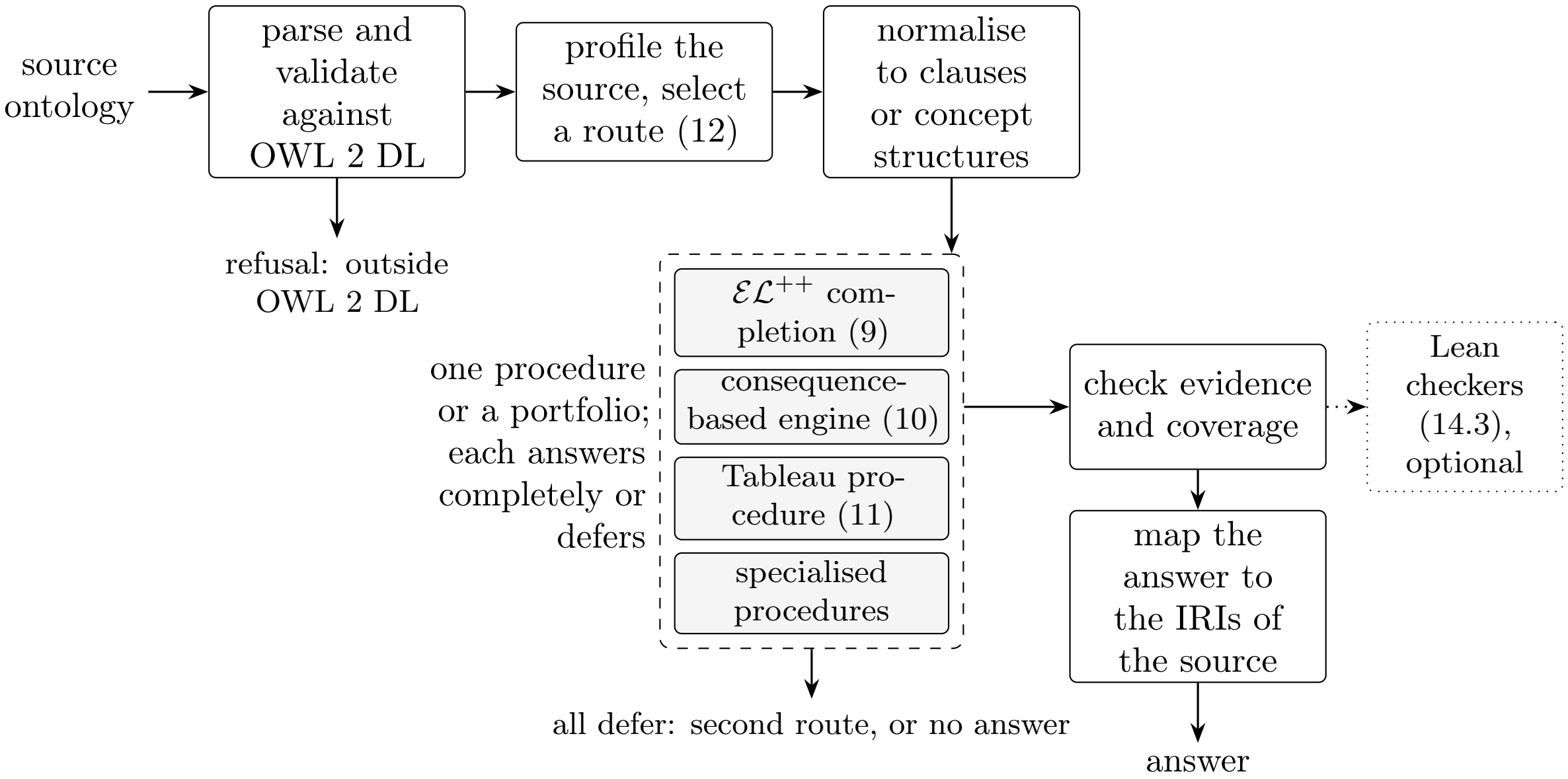
\begin{figure}[t]
\centering
\begin{tikzpicture}[
  font=\small,
  st/.style={draw, rounded corners=2pt, align=center, inner sep=3pt, text width=2.35cm, minimum height=1.25cm},
  pr/.style={draw, rounded corners=2pt, align=center, inner sep=2pt, text width=2.6cm, fill=black!4, font=\footnotesize},
  arr/.style={-{Stealth[length=2mm]}, semithick},
  node distance=4mm and 5mm]
\node[st] (p) {parse and validate against OWL~2~DL};
\node[st, right=of p] (r) {profile the source, select a route (\ref{sec:routing})};
\node[st, right=of r] (n) {normalise to clauses or concept structures};
\node[pr, below=9mm of n, xshift=-14mm] (el) {\EL{} completion (\ref{sec:el})};
\node[pr, below=1.2mm of el] (cb) {consequence-based engine (\ref{sec:cb})};
\node[pr, below=1.2mm of cb] (ht) {Tableau procedure (\ref{sec:ht})};
\node[pr, below=1.2mm of ht] (sp) {specialised procedures};
\begin{scope}[on background layer]
\node[draw, dashed, rounded corners=3pt, fit=(el)(sp), inner sep=4pt, label={[font=\small]left:\parbox{2.2cm}{\raggedleft one procedure or a portfolio; each answers completely or defers}}] (ex) {};
\end{scope}
\node[st, right=12mm of cb] (c) {check evidence and coverage};
\node[st, below=of c] (o) {map the answer to the IRIs of the source};
\node[left=6mm of p, align=center] (src) {source\\ ontology};
\node[below=6mm of o, align=center] (ans) {answer};
\node[below=6mm of p, align=center, text width=2.3cm, font=\footnotesize] (ref) {refusal: outside OWL~2~DL};
\node[below=5mm of ex.south, align=center, font=\footnotesize] (def) {all defer: second route, or no answer};
\draw[arr] (src) -- (p);
\draw[arr] (p) -- (r);
\draw[arr] (r) -- (n);
\draw[arr] (n.south) -- (n.south |- ex.north);
\draw[arr] (ex.east |- c) -- (c);
\draw[arr] (c) -- (o);
\draw[arr] (o) -- (ans);
\draw[arr] (p) -- (ref);
\draw[arr] (ex) -- (def);
\node[draw, dotted, rounded corners=2pt, right=4mm of c, align=center, text width=1.7cm, font=\footnotesize] (lean) {Lean checkers (\ref{sec:checkers}), optional};
\draw[arr, dotted] (c) -- (lean);
\end{tikzpicture}
\caption{The stages of a classification in KM, with the sections that
describe them.  The supervisor runs every stage; procedures run in its
process for small inputs and as child processes otherwise.}
\label{fig:architecture}
\end{figure}

KM is one executable.  A supervisor runs the frontend, selects a route
(Section~\ref{sec:routing}), and runs its procedures in its own process for
small inputs and otherwise as child processes, so that memory returns to the
operating system and a watchdog can limit the process tree.
Figure~\ref{fig:architecture} shows the six stages of a classification.

We distinguish three notions.  A \emph{procedure} is a reasoning algorithm
with its data structures.  An \emph{encoding} is a translation of the source
into the input of a procedure, such as clauses with or without individuals.
A \emph{route} is a choice of encodings, procedures, and budgets for one
input (Section~\ref{sec:routing}).  The three main procedures overlap.  The \EL{} completion (Section~\ref{sec:el}) is complete
on Horn ontologies of a fixed shape and takes polynomial time.  The
consequence-based engine (Section~\ref{sec:cb}) accepts every clause set and
derives all subsumers of every class in one saturation; it is complete for
clause sets without individuals, has a mode for nominals and ABoxes, and is
fast on ontologies whose disjunctions interact little.  The tableau procedure
(Section~\ref{sec:ht}) reads the source axioms, decides one satisfiability
question at a time by model construction, and is the stronger procedure for
inputs with individuals and for inputs on which few subsumption tests each
need search.  Smaller specialised procedures exist for subclass hierarchies,
for Horn sources, for DL-safe rules, and for finite model search; they are
described with the routes that use them.

\section{Frontend: from OWL to clauses}
\label{sec:frontend}

\subsection{Parsing, validation, and profile}

The frontend reads OWL~2 functional syntax directly.  OWL/XML and RDF/XML are
parsed with the Horned-OWL library~\cite{lord2024horned} and Turtle with an RDF
parser, and both are converted to functional syntax, so that every later stage
sees one format.  KM performs no network access, so an import closure has to be merged
beforehand.

In its default strict mode KM refuses an ontology that violates the global
restrictions of OWL~2~DL, with a message that names the violation.  Of the
1,920 ontologies of the ORE~2015 corpus, 212 are refused, most often because
anonymous individuals break the forest condition of the structural
specification.  A lenient mode rewrites such sources and prints one row per
rewrite; the Prot\'eg\'e plugin uses it, which matches what users obtain from
other reasoners through the OWL API.

Besides a normal run, an input can end in a \emph{refusal} with a message
and no answer: for a violation of the global restrictions in strict mode, an
unmerged import, RDF triples that map onto no OWL structure, a key over a
data property, or an \texttt{rdf:XMLLiteral} with attributes.  An axiom that
the frontend reads but cannot encode, such as one with a data range outside
the decided fragment of Section~\ref{sec:datatypes}, is counted as \emph{not
encoded}, and by the contract of Section~\ref{sec:contract} no answer is
published unless a route decides the affected part by other means; on
request the command line prints the answer for the weaker ontology without
these axioms, which the evaluation counts as declined.  Annotations are
skipped.

One streaming pass resolves IRIs, builds the typed source representation, and
records the \emph{source profile}: the counts of axioms and of concept
constructors by kind, the numbers of classes, properties, and individuals,
the maximal concept depth, chain length, and cardinality, and a description
logic name computed as Konclude computes it.  It also carries the results of source-level tests that routing relies on
(Section~\ref{sec:routing}).

\subsection{DL clauses and the structural transformation}
\label{sec:clauses}

The \EL{} procedure and the consequence-based engine read DL clauses, as in
hypertableau and consequence-based
reasoners~\cite{motik2009hypertableau,bate2018jair}.

\begin{definition}[DL clause]
Let $N_F$ be a set of unary function symbols.  \emph{Terms} are the central
variable $x$, neighbour variables $y,z_0,z_1,\ldots$, individuals $o$, and
function terms $f(x)$ with $f\in N_F$.  \emph{Atoms} are $A(t)$, $R(s,t)$,
and $s\approx t$.  A \emph{DL clause} is an implication
$\bigwedge_{i}\beta_i\rightarrow\bigvee_{j}\eta_j$ in which every $\beta_i$ is an
atom and every $\eta_j$ is an atom or an inequality $s\not\approx t$; all
variables are universally quantified.  An empty body is written $\top$ and an
empty head $\bot$.  A clause is either \emph{ground}, with individuals as its
only terms, or it satisfies three conditions: its body atoms are of the forms
$A(x)$, $A(z)$, $R(x,z)$, $R(z,x)$, and $R(x,x)$ for a neighbour variable
$z$; every neighbour variable of the clause occurs in a role atom of the body
together with $x$; and its head atoms are of the forms $A(t)$, $R(x,t)$,
$R(t,x)$, $s\approx t$, and $s\not\approx t$, where $s,t$ range over $x$, the
neighbour variables of the body, function terms $f(x)$, and individuals.
\end{definition}

The clausification follows the structural transformation with definitions by
polarity~\cite{plaisted1986structure}.  Each axiom is brought into negation
normal form.  Every complex subconcept $C$ receives a fresh \emph{definer}
name $\alpha_C$, shared by all structurally equal occurrences; for a concept
name $A$ we set $\alpha_A=A$, $\alpha_\top(t)$ is the empty conjunction, and
$\alpha_{\neg A}$ for a name $A$ is a fresh name; negation normal form leaves
negation only before names, nominals, and $\exists R.\Self$.  The transformation emits clauses
that make $\alpha_C$ imply $C$ where $C$ occurs positively and make $C$ imply
$\alpha_C$ where it occurs negatively.  For a concept $C$ that occurs
positively the clauses are
\[
\begin{array}{ll}
C=D_1\sqcap D_2: & \alpha_C(x)\rightarrow\alpha_{D_1}(x),\quad \alpha_C(x)\rightarrow\alpha_{D_2}(x)\\
C=D_1\sqcup D_2: & \alpha_C(x)\rightarrow\alpha_{D_1}(x)\vee\alpha_{D_2}(x)\\
C=\exists R.D: & \alpha_C(x)\rightarrow R(x,f_C(x)),\quad \alpha_C(x)\rightarrow\alpha_D(f_C(x))\\
C=\forall R.D: & \alpha_C(x)\wedge R(x,y)\rightarrow\alpha_D(y)\\
C={\geq} n\,R.D: & \alpha_C(x)\rightarrow R(x,f^i_C(x)),\ \ \alpha_C(x)\rightarrow\alpha_D(f^i_C(x))\ \ (1\leq i\leq n),\\ & \alpha_C(x)\rightarrow f^i_C(x)\not\approx f^j_C(x)\ \ (1\leq i<j\leq n)\\
C={\leq} n\,R.D: & \alpha_C(x)\wedge\bigwedge_{i=0}^{n}\bigl(R(x,z_i)\wedge\alpha_D(z_i)\bigr)\rightarrow\bigvee_{0\leq i<j\leq n} z_i\approx z_j\\
C=\neg A: & \alpha_C(x)\wedge A(x)\rightarrow\bot\\
C=\exists R.\Self: & \alpha_C(x)\rightarrow R(x,x)
\end{array}
\]
with fresh function symbols $f_C$ and $f^i_C$; ${\geq}0\,R.D$ is $\top$ and
emits nothing.  The filler of an at-most restriction occurs negatively.  For
a concept $C$ that occurs negatively, that is, on the left of an inclusion
after negation normal form, the clauses derive the definer:
\[
\begin{array}{ll}
C=D_1\sqcap D_2: & \alpha_{D_1}(x)\wedge\alpha_{D_2}(x)\rightarrow\alpha_C(x)\\
C=D_1\sqcup D_2: & \alpha_{D_1}(x)\rightarrow\alpha_C(x),\quad \alpha_{D_2}(x)\rightarrow\alpha_C(x)\\
C=\exists R.D: & R(x,y)\wedge\alpha_D(y)\rightarrow\alpha_C(x)\\
C=\forall R.D: & \top\rightarrow\alpha_C(x)\vee\nu_C(x),\quad \nu_C(x)\rightarrow R(x,f_{C}(x)),\quad \nu_C(x)\rightarrow\nu_D(f_{C}(x)),\\ & \nu_D(x)\wedge\alpha_D(x)\rightarrow\bot\\
C={\geq} n\,R.D: & \bigwedge_{i=1}^{n}\bigl(R(x,z_i)\wedge\alpha_D(z_i)\bigr)\rightarrow\alpha_C(x)\vee\bigvee_{1\leq i<j\leq n} z_i\approx z_j\\
C={\leq} n\,R.D: & \top\rightarrow\alpha_C(x)\vee\nu_C(x),\ \text{with the positive clauses of } {\geq}(n{+}1)\,R.D \text{ for } \nu_C\\
C=\neg A: & \top\rightarrow\alpha_C(x)\vee A(x)\\
C=\exists R.\Self: & R(x,x)\rightarrow\alpha_C(x)
\end{array}
\]
Here $\nu_C$ and $\nu_D$ are fresh names for the complements of $C$ and $D$,
and the clause $\alpha_C(x)\wedge\nu_C(x)\rightarrow\bot$ is added with each
$\nu_C$.  The clauses for a negative universal are emitted only for
universals that occur negatively, and those for a negative at-least or
at-most restriction only when the polarity pass finds a negative occurrence.
An inclusion $C\sub D$ emits
$\alpha_C(x)\rightarrow\alpha_D(x)$ with $C$ negative and $D$ positive, an
equivalence emits both inclusions, and a disjointness axiom over a set of
operands emits $\alpha_{C}(x)\wedge\alpha_{D}(x)\rightarrow\bot$ for each pair
of distinct operands.  A role atom over an inverse role is written with its
arguments exchanged, and a role inclusion $R\sub S$ becomes
$R(x,y)\rightarrow S(x,y)$.  The role characteristics become
$R(x,y)\rightarrow R(y,x)$ for symmetry, $\top\rightarrow R(x,x)$ for
reflexivity, $R(x,x)\rightarrow\bot$ for irreflexivity,
$R(x,y)\wedge R(y,x)\rightarrow\bot$ for asymmetry,
$R(x,y)\wedge S(x,y)\rightarrow\bot$ for disjoint roles, and the at-most
clause with $n=1$ and filler $\top$ for functionality.  An assertion becomes
a ground clause.  A nominal $\{o\}$ becomes the atom $x\approx o$ on routes
that reason with individuals.  On the other routes it becomes a fresh
\emph{proxy} concept name $N_o$ with the clause $N_o(o)$, which is sound and
loses the uniqueness of $o$; these routes answer only under a semantic
condition of Section~\ref{sec:routing} that makes the loss irrelevant.  A definer is emitted
only in the directions that its occurrences need, which removes clauses of the
form $\top\rightarrow\alpha_C(x)\vee\alpha_{\neg C}(x)$ that would otherwise
make every context disjunctive.

Call the clausification of $\Onto$ \emph{exact} when the frontend reports
no unencoded axiom, every nominal is encoded by a constant, and the RBox is
encoded with the fail-closed flag of Section~\ref{sec:automata} unset.  The
encodings by proxy classes and the readers that drop part of the input are
one-sided abstractions, which a route uses only together with a
certificate of Section~\ref{sec:routing}.

\begin{proposition}[Clausification]
\label{prop:clausification}
Let $\mathrm{Cl}(\Onto)$ be the clause set of an exact clausification of
$\Onto$.  Then $\Onto$ is
consistent if and only if $\mathrm{Cl}(\Onto)$ is satisfiable, and for named
classes $A$, $B$ of $\Onto$, $\Onto\models A\sub B$ if and only if
$\mathrm{Cl}(\Onto)\models A(x)\rightarrow B(x)$.
\end{proposition}

Its status is \emph{Lean, model} for $\mathcal{ALCHI}$ in negation normal form with
definers, Skolem functions, and inverse roles
(\lean{Front.tr\_consistent\_iff}), for
the polarity pass (\lean{km\_alchi\_pol\_entails\_iff}), and for number restrictions
in the four forms $A\sub{\geq}n\,R.B$, $A\sub{\leq}n\,R.B$,
${\geq}n\,R.B\sub A$, and $\Fun(R)$ (\lean{trQG\_entails\_iff},
\lean{trQG\_consistent\_iff}); for the remaining
constructs and for the Rust code that implements the transformation it is
\emph{tested}.

\subsection{Role chains as automata}
\label{sec:automata}

A complex role inclusion such as $R\circ S\sub T$ is not a DL clause over one
central variable, and a tableau cannot apply it without losing termination.
The standard remedy compiles a regular RBox into finite automata and replaces
each universal restriction by one concept per automaton
state~\cite{horrocks2006sroiq}.  KM does this in the frontend for the procedures that consume
clauses, the \EL{} procedure and the consequence-based engine.  The tableau procedure builds its automata in its own preprocessor, translated from Konclude's (Section~\ref{sec:ht}).

For an RBox $\mathcal{R}$, let $\sqsubseteq^*$ be the smallest relation between
words over roles and roles such that $R\sqsubseteq^* R$; $w\sqsubseteq^* R$
whenever $w\sub R\in\mathcal{R}$; and $u\,w\,v\sqsubseteq^* R$ whenever
$u\,S\,v\sqsubseteq^* R$ and $w\sqsubseteq^* S$; closed under inversion of both
sides.  The language of $R$ is $L(R)=\{w\mid w\sqsubseteq^* R\}$.  In every
model of $\mathcal{R}$, a path whose roles spell a word of $L(R)$ connects a
pair in $R^\I$, and $\forall R.C$ therefore constrains exactly the elements
reachable by a word of $L(R)$.

\begin{definition}[Marker encoding]
\label{def:markers}
Let $\mathcal{A}_R=(Q,q_0,F,\delta)$ be a finite automaton over roles.  The
\emph{marker clauses} for a positive occurrence of $C=\forall R.D$ are
\[
\alpha_C(x)\rightarrow M^{C}_{q_0}(x),\qquad
M^{C}_{q}(x)\wedge S(x,y)\rightarrow M^{C}_{q'}(y)\ \text{ for } q'\in\delta(q,S),\qquad
M^{C}_{q}(x)\rightarrow\alpha_D(x)\ \text{ for } q\in F,
\]
with a fresh concept name $M^C_q$ for every state.
\end{definition}

A negative occurrence of $\exists R.D$, as in $\exists R.D\sub E$, is the
positive universal $D\sub\forall\inv{R}.E$ and is encoded with the automaton
of $\inv{R}$, whose language is the set of reversed and inverted words of
$L(R)$.  KM builds a second automaton over letters $(S,\mathit{forward})$ for
restrictions that are consumed in the other direction, such as ranges.

\begin{proposition}[Marker encoding]
\label{prop:markers}
Let $\Onto$ be a clause set over an RBox $\mathcal{R}$ in which every
non-simple role occurs only in role inclusions and in clauses of universal
restrictions; every other clause, including every clause of an assertion, a
number restriction, or a role characteristic other than transitivity, has
only simple roles.  If $\mathcal{A}_R$ accepts exactly $L(R)$ for every role
$R$ that occurs in a universal restriction, then replacing the clause for
each such restriction by its marker clauses and deleting every role inclusion
with a chain of length at least two preserves consistency and every
subsumption between named classes.
\end{proposition}

For the soundness direction, each marker clause is valid when $M^C_q$ is read
as the set of elements $e$ such that some $d\in\alpha_C^\I$ reaches $e$ by a
word that takes $q_0$ to $q$.  For the other direction, a model of the encoded
ontology is extended by adding to each $R^\I$ every pair connected by a word
of $L(R)$; the marker clauses guarantee that $\forall R.D$ still holds, and
the extensions of simple roles are unchanged, so every other clause still
holds.  The hypothesis on the other clauses is necessary:
$\{\Trans(r),\ r(a,b),\ r(b,c),\ \neg r(a,c)\}$ is inconsistent and becomes
consistent when transitivity is deleted.  The status is \emph{Lean, model}:
\lean{entails\_ria\_iff} and \lean{entails\_all\_iff} prove the proposition
for the marker families that KM emits, under the admission predicates
\lean{AdmR} and \lean{AdmAll} that formalise the hypothesis, and \lean{km\_sriq\_enc\_entails\_iff}
composes it with the engine of Section~\ref{sec:cb}.

The automaton is built by unfolding (Algorithm~\ref{alg:automaton}).  Roles
that include each other form a class, and the builder works on one
representative per class with the inclusions of all members.  The automaton
has $\varepsilon$-transitions and transitions labelled by roles; a transition
labelled $S$ is also taken along an edge of a simple subrole of $S$, which
the clauses for role inclusions lift to $S$.  Every call of
$\textsc{Build}$ creates its own entry and exit state, so the loops of one
sublanguage are local to it.  An inclusion whose chain is longer than two is
first split with fresh roles.  The unfolding keeps a stack of the roles under
expansion and sets the \emph{fail-closed flag} when it meets a role of the
stack.

\begin{algorithm}[t]
\caption{Automaton of a role by unfolding.  The initial call for a role $R$
with representative $\hat R$ is $\textsc{Build}(\hat R,q_0,q_f)$ on the states
$\{q_0,q_f\}$ with an empty stack.}
\label{alg:automaton}
\begin{algorithmic}[1]
\Procedure{Build}{$S,p,p'$}
\State create states $a,b$; add $p\xrightarrow{\varepsilon}a$, $b\xrightarrow{\varepsilon}p'$, and $a\xrightarrow{S}b$
\If{$S$ is on the stack} set the fail-closed flag; \Return \EndIf
\State push $S$
\ForAll{$U\sub S$ with $U$ non-simple and outside the class of $S$}
  \State $\textsc{Build}(U,a,b)$
\EndFor
\ForAll{$U\circ V\sub S$, with roles replaced by representatives}
  \If{$U=S=V$} skip, $S$ is transitive
  \ElsIf{$U=S$} $\textsc{Build}(V,b,b)$ \Comment{$L(S)\,L(V)^*$}
  \ElsIf{$V=S$} $\textsc{Build}(U,a,a)$ \Comment{$L(U)^*\,L(S)$}
  \Else\ create a state $m$; $\textsc{Build}(U,a,m)$; $\textsc{Build}(V,m,b)$
  \EndIf
\EndFor
\If{$S$ is transitive} add $b\xrightarrow{\varepsilon}a$ \Comment{$L(S)^+$}
\EndIf
\State pop $S$
\EndProcedure
\end{algorithmic}
\end{algorithm}

Two cases need care.  With equivalent roles $R\sub S$ and $S\sub R$,
unfolding $R$ reaches $S$ and then $R$ again; a builder that stops there
omits the chains and transitivity of the other member.  KM therefore builds
one automaton per class of mutually included roles, and a chain whose roles
all lie in the class makes the class transitive.  And the OWL~2
specification admits RBoxes in which unfolding returns to a role on the
stack through a chain operand (Section~\ref{sec:regularity}); cutting the
unfolding there loses words, so KM sets the fail-closed flag, counts the
restriction as not encoded, and publishes no answer.  Both cases caused
wrong answers on the clause-based routes until November 2026.

\begin{theorem}[Automaton builder; Lean, model]
For every RBox and every role $R$, the automaton that the builder returns for
the representative of $R$ accepts only words of $L(R)$.  If the fail-closed
flag is unset, it accepts every word of $L(R)$ and every transition reads
every word of the language of its label
(\lean{FrontRIARep.km\_rep\_lang}; for the letter automaton
\lean{FrontRIAConsumer.km\_consumer\_lang}).
\end{theorem}

The builder runs for a role $T$ only when the simpler encodings do not
cover its language.  A role is non-simple when it is transitive, the head
of a chain, or a superrole of a non-simple role.  A non-simple role $T$
with no non-simple strict subrole whose chains have simple operands other
than $T$, and which is transitive or has chains but not both, is encoded by
one clause per chain or by the clause of transitivity; every other
non-simple role receives an automaton.  A clause that uses $T$ with atoms
other than concept atoms on the two ends of the role atom is counted as not
encoded.

A second pass serves the clauses that the markers of
Definition~\ref{def:markers} leave out: clauses with a head atom on the
target of the role atom, such as ranges; clauses over a role that reaches a
chain only through an inverse; and clauses with an empty filler or an empty
head.  Its automaton is over letters $(S,d)$ of a role and a direction, the
unfolding follows inclusions in both orientations, and a backward letter is
replaced by the named inverse of the role when the ontology has one.  A
clause $\Gamma_a(x)\wedge T(x,y)\wedge\Gamma_b(y)\rightarrow
\Delta_a(x)\vee\Delta_b(y)$ with a non-empty $\Delta_b$ is encoded by
forward markers,
\[
\Gamma_a(x)\rightarrow\Delta_a(x)\vee F_{q_0}(x),\qquad
F_q(x)\wedge S(x,y)\rightarrow F_{q'}(y),\qquad
F_{q_f}(x)\wedge\Gamma_b(x)\rightarrow\Delta_b(x),
\]
and one with an empty $\Delta_b$ by backward markers as in
Definition~\ref{def:markers}.  Before the clauses are written, the
automaton is made deterministic by the subset construction and minimised
when the construction stays within 1,024 states, and is otherwise used
without $\varepsilon$-transitions; both accept the same language, and a
marker is a set of elements, so either is exact.  A letter $l_1$ is then
removed when another letter $l_2$ has all transitions of $l_1$ and the role
inclusions make every edge of $l_1$ an edge of $l_2$: a path through an
edge of $l_1$ is also a path through the same edge read as $l_2$, with the
same states.  The theorem above is about a Lean transcription of the
unfolding; the second pass, the determinisation, and the removal of letters
are tested.

A second compiler exists in Lean only and serves the reference procedure of
Section~\ref{sec:cert}.  It replaces every role by the representative of
its class of mutually included roles, reads the inclusions as productions
of a grammar, and runs an executable test on the dependencies between the
roles of the productions (\lean{Ranked.synthesisCheck}).  When the test
succeeds, it returns a deterministic automaton that accepts exactly $L(R)$
(\lean{StrongRoleCompiler.compiled\_exact}); otherwise it declines.  The
test succeeds whenever the roles have a rank that is equal for a
role and its inverse, monotone along inclusions, strict along inclusions
that are not mutual, and strictly lower for every operand of a chain other
than the recursive occurrence at its left or right end
(\lean{synthesis\_of\_strong}), and every
RBox that is regular in the sense of Horrocks, Kutz, and
Sattler~\cite{horrocks2006sroiq} has such a rank
(\lean{HKSRegularity.admittedB\_of\_hks}).  Its construction, an automaton over bounded stacks of roles made
deterministic, is in the Lean source.  That the Rust builder leaves its flag
unset on every such RBox is tested.

\subsection{OWL 2 role restrictions and regularity}
\label{sec:regularity}

Both the definition of \SROIQ~\cite{horrocks2006sroiq} and the OWL~2
structural specification~\cite{w3c2012syntax} require a strict order $\prec$ on
roles; in the specification the order extends to inverses, so that
$R\prec S$ holds exactly when $\inv{R}\prec S$ and when $R\prec\inv{S}$.  In \SROIQ{} every inclusion $w\sub R$ must respect it, including an
inclusion $S\sub R$ between two roles, which needs $S\prec R$ or equivalence.
In Section~11.2 of the OWL~2 specification the order constrains only chains
of length at least two, and inclusions between two roles enter through the
single condition that $R\prec S$ excludes a path of inclusions from $S$ to
$R$.  That condition forbids a path against one pair of the order, and it admits a
cycle that alternates between pairs of the order and inclusions.

\begin{counterexample}[OWL 2, Section 11.2]
\label{cx:w3c}
Let $\mathcal{R}=\{P\sub A,\ Q\sub B,\ C\circ B\circ C\sub P,\ A\circ D\sub Q\}$.
The order $B,C\prec P$ and $A,D\prec Q$ satisfies every condition of the
specification, since inclusions lead from $P$ only to $A$ and from $Q$ only to
$B$.  In \SROIQ, $P\sub A$ and $Q\sub B$ force $P\prec A$ and $Q\prec B$,
which gives the cycle $B\prec P\prec A\prec Q\prec B$.  The language of $A$
contains $C^{i}A(DC)^{j}$ exactly when $i=j$, so $L(A)$ is not regular.
\end{counterexample}

The derivation alternates the two chains: $A\,D\sqsubseteq^* Q\sqsubseteq^* B$
and $C\,B\,C\sqsubseteq^* P\sqsubseteq^* A$, so $C\,A\,D\,C\sqsubseteq^* A$,
and each further application adds one $C$ on the left and one $D\,C$ on the
right.  For the converse, the four inclusions give
$L(A)=\{A\}\cup L(P)$, $L(P)=\{P\}\cup C\,L(B)\,C$,
$L(B)=\{B\}\cup L(Q)$, and $L(Q)=\{Q\}\cup L(A)\,D$, hence
$L(A)=\{A,P,CBC,CQC\}\cup C\,L(A)\,D\,C$, whose least solution is
$\{C^{i}x(DC)^{i}\mid i\geq 0,\ x\in\{A,P,CBC,CQC\}\}$.  Its intersection
with the regular language $C^{*}A(DC)^{*}$ is
$\{C^{i}A(DC)^{i}\mid i\geq 0\}$, which is not regular, and regular
languages are closed under intersection.  The consequence is worse than a
missing automaton.

\begin{theorem}[Lean, specification]
\label{thm:w3c}
For every pair of context-free grammars $G_1$, $G_2$ over one terminal
alphabet there is an ontology $\Onto_{G_1,G_2}$, computable from the grammars
in linear time, that satisfies the conditions of Section~11.2 of the OWL~2
structural specification and is consistent if and only if
$L(G_1)\cap L(G_2)=\emptyset$
(\lean{SROIQ.CFG.pair\_consistency\_iff}, \lean{reduction\_regular}; for
the OWL source \lean{cfg\_source\_iff}).
\end{theorem}

The construction generalises Counterexample~\ref{cx:w3c}.  Rename the
nonterminals so that the grammars share none, and let $S_1,S_2$ be the start
symbols.  The roles are $T_a$ for every terminal $a$, two roles
$H^c_A$ and $L^c_A$ for every nonterminal $A$ and colour $c\in\{0,1\}$, a
reflexive role $E$, and a role $\mathit{seed}$.  For a symbol $\sigma$ let
$\rho^c(a)=T_a$ and $\rho^c(B)=L^{1-c}_B$.  The RBox contains
$\mathsf{Ref}(E)$, the inclusion $H^c_A\sub L^c_A$ for every $A$ and $c$, and
for every production $A\rightarrow\sigma_1\cdots\sigma_n$ with $n\geq 0$ and
every $c$ the chain
\[
\rho^c(\sigma_1)\circ\cdots\circ\rho^c(\sigma_n)\circ E\sub H^c_A .
\]
The order puts $T_a$, $E$, and every $L^{1-c}_B$ below every $H^c_A$.  It
respects the chains, and the specification's condition on inclusions holds
because the only inclusion that leaves $H^c_A$ leads to $L^c_A$, which has
the other colour than the roles below $H^c_A$.  The alternation of colours
plays the part of the two inclusions $P\sub A$ and $Q\sub B$ of the
counterexample.  Since $E$ is reflexive, a reflexive $E$-edge can be appended to every path,
and induction over derivations gives the following for both colours: if $A$
derives the word $a_1\cdots a_k$, then every model of the RBox satisfies
$T_{a_1}^\I\circ\cdots\circ T_{a_k}^\I\subseteq(L^c_A)^\I$.  The TBox is
\begin{gather*}
\top\sub C_0,\quad C_0\sub\exists\mathit{seed}.C_1,\quad
C_0\sub\exists T_a.C_0\ \text{for every } a,\\
C_1\sub\forall L^0_{S_1}.C_2,\quad C_1\sub\forall L^0_{S_2}.C_3,\quad
C_2\sqcap C_3\sub\bot .
\end{gather*}
If a word $w$ lies in both languages, every model contains an instance of
$C_1$ and a path from it that spells $w$, and the end of the path is in
$C_2\sqcap C_3$.  If the languages are disjoint, take the interpretation whose
domain is the set of all words, in which $T_a$ relates $u$ to $ua$, each
$L^c_A$ and $H^c_A$ relates $u$ to $uw$ for the words $w$ derived from $A$,
$E$ is the identity, $\mathit{seed}$ relates every word to $\varepsilon$,
$C_0$ is the domain, $C_1=\{\varepsilon\}$, $C_2=L(G_1)$, and $C_3=L(G_2)$.
The chain of a production $A\rightarrow\sigma_1\cdots\sigma_n$ holds
because a composition of its roles relates $u$ to $uw_1\cdots w_n$ with
$w_i$ derived from $\sigma_i$, and $A$ derives $w_1\cdots w_n$; the TBox
axioms hold by the choice of the classes, and $C_2\sqcap C_3$ is empty.  The Lean development proves both directions for
unbounded derivations, including empty and unit productions, proves that the
generated ontology passes KM's implementation of the specification's
condition, and connects the clause form to an OWL~2 source ontology under
the direct semantics for every datatype map.

Disjointness of two context-free languages is
undecidable~\cite{barhillel1961formal}; this classical step is outside our
formal development.  Together with Theorem~\ref{thm:w3c} it shows that no
terminating procedure decides consistency for all ontologies that the text of
the specification admits.  The OWL API~v5.5.1 and HermiT~v1.4.5 apply the
\SROIQ{} condition and reject Counterexample~\ref{cx:w3c}; KM~v1.7.0 followed
the text of the specification, accepted it, and answered it correctly as
consistent.  From v1.8.0 KM's completeness statements are restricted to the
\SROIQ{} condition.  The errata page of the specification~\cite{w3c2014errata}, read on
3~December 2026, lists nine errata, none of which concerns Section~11.2.

\subsection{Datatypes}
\label{sec:datatypes}

The clause language has one sort.  Data ranges and literals are abstracted
to concepts over \emph{data nodes}, which are elements of the domain that
stand for data values.  A data restriction $\exists p.D$ becomes
$\exists p.\delta_D$ with a concept name $\delta_D$ for the data range $D$, a
value restriction with a literal $v$ uses a \emph{value concept} $\delta_v$,
an unqualified data cardinality has the filler $\top$, and data property
axioms map to their role counterparts.  A \emph{datatype oracle} decides relations of the OWL~2 datatype map among
these range and value concepts, the \emph{vocabulary}, and adds clauses for
the decided relations (Table~\ref{tab:datatypes}), so datatypes add no rule
to any calculus.

\begin{table}[t]
\centering
\caption{Clauses emitted by the datatype oracle for atomic data ranges $D$,
$D'$, Boolean data ranges, cells $c$, and literals $v$, $w$ of the
vocabulary.  $N$ is the count bound defined in the text.}
\label{tab:datatypes}
\small
\begin{tabular}{@{}ll@{}}
\toprule
Decided relation & Clauses \\
\midrule
$v\in D$ & $\delta_v(x)\rightarrow\delta_D(x)$ \\
$v\notin D$ & $\delta_v(x)\wedge\delta_D(x)\rightarrow\bot$ \\
$v=w$ & $\delta_v(x)\rightarrow\delta_w(x)$, $\delta_w(x)\rightarrow\delta_v(x)$ \\
$v\neq w$ & $\delta_v(x)\wedge\delta_w(x)\rightarrow\bot$ \\
$D\subseteq D'$ & $\delta_D(x)\rightarrow\delta_{D'}(x)$ \\
$D\cap D'=\emptyset$ & $\delta_D(x)\wedge\delta_{D'}(x)\rightarrow\bot$ \\
$D=D_1\cap\cdots\cap D_k$ & $\delta_D(x)\rightarrow\delta_{D_i}(x)$, $\bigwedge_i\delta_{D_i}(x)\rightarrow\delta_D(x)$ \\
$D=D_1\cup\cdots\cup D_k$ & $\delta_{D_i}(x)\rightarrow\delta_D(x)$, $\delta_D(x)\rightarrow\bigvee_i\delta_{D_i}(x)$ \\
$D=\overline{D'}$ & $\delta_D(x)\wedge\delta_{D'}(x)\rightarrow\bot$, $\top\rightarrow\delta_D(y)\vee\delta_{D'}(y)$ on data nodes \\
cell $c$, range $D$ & $\delta_c(x)\rightarrow\delta_D(x)$ or $\delta_c(x)\wedge\delta_D(x)\rightarrow\bot$; $\delta_D(x)\rightarrow\bigvee_{c\subseteq D}\delta_c(x)$ \\
$D=\{v_1,\ldots,v_k\}$, $k\leq N$ & $\delta_D(x)\rightarrow\delta_{v_1}(x)\vee\cdots\vee\delta_{v_k}(x)$ \\
literal $v$ & $\delta_v(z_1)\wedge\delta_v(z_2)\rightarrow z_1\approx z_2$ \\
\bottomrule
\end{tabular}
\end{table}

The oracle parses every literal into a value with an identity key.  Values
of the decimal tower (\texttt{owl:real}, \texttt{owl:rational},
\texttt{xsd:decimal}, \texttt{xsd:integer} and its bounded subtypes) are
normalised rationals with 128-bit numerator and denominator, and a literal
that overflows this representation is undecided.  Values of
\texttt{xsd:float} and \texttt{xsd:double} are their bit patterns, so the two
zeros and NaN are values of their own, and the value spaces of the two IEEE
types and of the decimal tower are pairwise disjoint as the datatype map
prescribes.  Strings are a text with an optional language tag,
\texttt{xsd:dateTime} values keep their time zone, and
\texttt{rdf:XMLLiteral} values are compared by their canonical lexical form.
Two literals are equal when their keys are equal.  A named type is a set in
this value space, a facet restriction over a numeric base or a
\texttt{dateTime} base is an interval with inclusive or exclusive bounds,
and an enumeration is a finite set.  Membership, inclusion, and disjointness
are decided by comparison of keys, bounds, and partitions.  Each decision
returns true, false, or unknown, and an unknown result emits no clause.
Every emitted clause is valid under the datatype map, so the encoding is
sound for any outcome of the oracle.

Completeness needs more than pairwise relations.  A model of the clauses
labels each data node with a set of vocabulary concepts, and it corresponds
to an OWL interpretation exactly when every such label set is
\emph{realisable}: there is a value that lies in the ranges of the set and
in no other range of the vocabulary, and distinct data nodes that a number
restriction forces apart can be given distinct values.  Three integer-valued
ranges $(-\infty,0]\cup[2,\infty)$, $(-\infty,1]$, and $[1,\infty)$ intersect
pairwise and have an empty common intersection, so pairwise clauses admit a
label set that no value realises.  KM closes this gap by three constructions
and refuses the inputs they leave open.

The first construction concerns Boolean data ranges.  The operands of every
intersection, union, and complement join the vocabulary, and the definitional
clauses of Table~\ref{tab:datatypes} make a Boolean name hold at a node
exactly when the Boolean combination of its operand names holds.  A label set
is then realisable when its restriction to the atomic names is.

The second construction partitions overlapping atomic ranges into
\emph{ordered cells}.  The data properties of the input are grouped by the
property hierarchy, since only ranges that can label the same node interact.
In a group with at least two atomic ranges of the decimal tower of which one
is not integral, or with at least two ranges of one IEEE type or of
\texttt{dateTime}, the oracle cuts the value space at every endpoint of a
range, with one construction per family of values.  In the decimal tower
each endpoint is a point cell, which is a value concept, and each gap
between consecutive endpoints is split by the kinds of values present in the
group: its integers, its non-integral decimals, its non-decimal rationals,
and its irrationals.  The values of an IEEE type are ordered by rank; the
cells are the segments of ranks between consecutive endpoints, with the two
zeros and NaN as point cells, and a segment has as many values as ranks.
The values of \texttt{dateTime} lie on two axes, one for values with a time
zone and one for values without.  Each axis is cut at the endpoints of the
ranges on it, and the open gaps are infinite cells.  An endpoint without a
time zone is one value; an endpoint with a time zone is a cell of 1,681
values, since values with different time zone offsets at one instant are
distinct in the OWL~2 datatype map and the offsets range over $\pm14$
hours in minutes.  In each construction the name of a cell is a facet
restriction that the oracle parses back and tests to denote exactly the
cell.  Every atomic range of the group contains each cell
entirely or is disjoint from it, so one representative decides membership,
and the oracle emits the membership clause for every cell and range, the
cover of every range by its cells, and disjointness of distinct cells.  A
label set that satisfies these clauses selects one cell, and every value of
the cell realises it.  A group whose ranges are pairwise nested or disjoint,
and in which every range keeps at least $2^{62}$ values outside its
subranges, needs no cells.

The third construction concerns counting.  The frontend computes a parameter $N$ that sizes the covers below.
Collect $n$ for every positive occurrence of ${\geq}n\,p.D$ with $n\geq2$
and $n+1$ for every negative occurrence of ${\leq}n\,p.D$ with $n\geq1$,
for data properties $p$.  Without an axiom that makes two data properties
disjoint, $N$ is the maximum of the collected numbers.  With such an axiom
the successors must differ across properties as well, and $N$ is the sum
of all collected numbers and of one for every occurrence that forces a
single value: a positive $\exists p.D$ or ${\geq}1\,p.D$ and a negative
$\forall p.D$ or ${\leq}0\,p.D$.  A restriction ${\geq}n\,p.D$ over a
finite range with fewer than $n$ values is replaced by $\bot$, and
${\leq}n\,p.D$ over a range with at most $n$ values by $\top$.  Every
finite range and cell with at most $\max(8,\min(N,4096))$ values receives
its cover clause, and so does every finite range of at most 4,096 values
that the values of the vocabulary inside it together with $N$ further
values can exhaust; a range that $N$ reaches or that can be exhausted and
that has no cover makes the frontend count the affected axioms as not
encoded; the cover and the
identity clause of the last row of Table~\ref{tab:datatypes} then let the
equality reasoning of the engines count.  For example,
${\geq}3\,p.\texttt{xsd:boolean}$ is unsatisfiable because the three
witnesses are pairwise distinct, each is \texttt{true} or \texttt{false} by
the cover, and two witnesses with the same value concept are merged.

The encoding is complete when four conditions hold: every relation of
Table~\ref{tab:datatypes} among the vocabulary is decided; every group that
needs cells has them; every finite range or cell that the values of the
vocabulary together with $N$ further values can exhaust has its cover; and
no range uses a facet outside the decided fragment.  The decided fragment
consists of the named types of the OWL~2 datatype map, value-space facets on
numeric and \texttt{dateTime} types, enumerations, and Boolean combinations.
Length and pattern facets are outside it.  When a condition fails the
frontend counts the affected axioms as not encoded, and by the contract of
Section~\ref{sec:contract} no procedure publishes an answer.  A datatype
outside the OWL~2 datatype map is refused in strict mode; on request it is
read as a fresh datatype whose literals are opaque values that keep their
identity clause and have no decided relation.

Three alternative encodings keep the clause set small.  Above 1,024 value
concepts the pairwise rows for $v=w$ and $v\neq w$ are replaced by a binary
code: the identity classes of values are numbered, a value implies one
\emph{digit} concept per bit of the number of its class, the two digits of a
position are disjoint, and two different values clash at a position where
their numbers differ.  The memberships are factored through one concept per
distinct membership vector.  The clause set with the code is a conservative
extension of the pairwise one, which is proved in Lean
(\lean{LinearValueEncoding}: \lean{bits\_entail\_pairwise},
\lean{pairwise\_admits\_bits}).  The identity clause of a literal is omitted
when the oracle decides the key of the literal and its membership in every
range, and the input has no construct that forces two data successors of one
element apart or compares values across elements, that is, no positive
${\geq}n$ with $n\geq2$ or negative ${\leq}n$ with $n\geq1$ over a data
property, no disjoint data properties, no key, and no rule.  Finally, the
data property assertions of a group of data properties that the TBox uses
only in functionality, ${\leq}1$ restrictions, domains, atomic ranges, and
subproperty axioms are replaced by class assertions over fresh object
classes: the domains of the properties, and the digits of each asserted
value, with a clause that makes an instance of $C$ with both digits of one
position inconsistent for every restriction $C\sub{\leq}1\,p.D$.  This
projection preserves consistency and the taxonomy
(\lean{DataValueProjection.projection\_sound},
\lean{projection\_complete}).

When nominals or individuals occur beside data constructs on a route that
reasons with individuals, the single sort becomes visible, because a clause
$\top\rightarrow C(x)$ applies to data nodes as well.  The frontend then
introduces a marker concept $\Delta_D$ for the data domain and emits
$\delta_D(x)\rightarrow\Delta_D(x)$ for every data range,
$A(x)\wedge\Delta_D(x)\rightarrow\bot$ for every class name, nominal proxy, and
definer of object sort, $R(x,y)\wedge\Delta_D(x)\rightarrow\bot$ for every
role, $R(x,y)\wedge\Delta_D(y)\rightarrow\bot$ for every object property, and
$p(x,y)\rightarrow\Delta_D(y)$ for every data property; every clause
$\top\rightarrow C(x)$ over object-sorted concepts becomes
$\top\rightarrow C(x)\vee\Delta_D(x)$.  Sorts are inferred from the clause
set, and a definer used in both sorts, such as the definer of $\top$,
receives no sort clause.

The tableau procedure has its own datatype rules and declines data constructs
outside the fragment where they are exact (Section~\ref{sec:ht}).  For the
oracle, Lean proofs cover the binary code, the
omission of identity clauses, the projection of assertions, the realisability
argument for Boolean ranges and cells, and the counting of values under
length facets and in enumerated ranges.  The parsing of literals, the
decisions of the oracle, and the Rust code are \emph{tested}.

\subsection{Preprocessing that changes the shape of clauses}
\label{sec:absorption}

Two transformations make general concept inclusions cheap for the procedures
that follow.  \emph{Absorption} rewrites an inclusion
$A\sqcap C\sub D$ with a class name $A$ into a clause that fires only on
elements that carry $A$, in place of the disjunction
$\top\sub\neg A\sqcup\neg C\sqcup D$ that applies to every
element~\cite{horrocks2000axioms,hudek2006binary}.  KM's clausification
already produces guarded bodies for such inclusions; \emph{triggered
absorption} extends this to antecedents with existential structure by
introducing trigger concepts that are propagated backwards along
roles~\cite{steigmiller2014absorption}.  The second transformation removes role inclusions that
nothing reads: an inclusion or chain into a role $S$ is dropped when $S$
occurs in no clause body, no number restriction, and no further inclusion,
which is exact because every model of the remaining clauses extends to one in
which $S$ contains the required pairs.

\section{\EL{} completion}
\label{sec:el}

The \EL{} procedure classifies ontologies whose clauses fall into seven
normal forms.  It implements the completion calculus of Baader, Brandt, and
Lutz~\cite{baader2005el} with the indexing and scheduling of
ELK~\cite{kazakov2011concurrent,kazakov2014elk}.

\subsection{Admitted language}

\begin{definition}[Normal forms]
\label{def:nf}
Let $A,B,A_1,A_2$ range over class names, $\top$, and, on right sides, $\bot$,
and let $r,s,t$ range over role names.  The normal forms are
\[
\begin{array}{llll}
\text{NF1}\ A\sub B &\quad \text{NF2}\ A_1\sqcap A_2\sub B &\quad \text{NF3}\ A\sub\exists r.B &\quad \text{NF4}\ \exists r.A\sub B\\
\text{NF5}\ A\sub\bot &\quad \text{NF6}\ r\sub s &\quad \text{NF7}\ r\circ s\sub t &\quad \text{and reflexivity of } r.
\end{array}
\]
\end{definition}

The worker reads each DL clause as one of thirteen shapes, over distinct
variables $x$, $y$, $z$ and a function symbol $f$, and maps it onto normal
forms as follows; in the shapes with two body atoms either order of the
atoms is accepted.
\begin{center}
\small
\begin{tabular}{@{}ll@{\qquad}ll@{}}
$\top\rightarrow A(x)$ & $\top\sub A$ &
$\top\rightarrow r(x,x)$ & reflexivity of $r$ \\
$A(x)\rightarrow\bot$ & NF5 &
$A_1(x)\wedge\cdots\wedge A_k(x)\rightarrow\bot$, $k\geq2$ & chain, NF5 \\
$A(x)\rightarrow B(x)$ & NF1 &
$A(x)\wedge B(x)\rightarrow C(x)$ & NF2 \\
$A_1(x)\wedge\cdots\wedge A_k(x)\rightarrow C(x)$, $k\geq3$ & chain &
$r(x,y)\rightarrow C(x)$ & NF4 with $B=\top$ \\
$r(x,y)\wedge B(y)\rightarrow C(x)$ & NF4 &
$r(x,y)\rightarrow s(x,y)$ & NF6 \\
$r(x,y)\wedge s(y,z)\rightarrow t(x,z)$ & NF7 &
$A(x)\rightarrow r(x,f(x))$ & role half of $f$ \\
$A(x)\rightarrow B(f(x))$ & filler half of $f$ & & \\
\end{tabular}
\end{center}
A \emph{chain} is the left-deep sequence of binary conjunctions
$A_1\sqcap A_2\sub Q_2$, $Q_2\sqcap A_3\sub Q_3$, and so forth over the
operands sorted by name, where the auxiliary concept $Q_j$ stands for the
prefix $A_1,\ldots,A_j$ and is shared between clauses with the same
prefix.  The halves are joined per function symbol: a function $f$ with the
role half $A(x)\rightarrow r(x,f(x))$ yields $A\sub\exists r.B$, where $B$
is the concept of its filler half, or $\top$ when it has none, and
$A\sub\bot$ when $B=\bot$.  The worker defers when a function has two
different role halves or two different filler halves, a filler half without
a role half, or halves with different body concepts, since such clauses do
not form one existential restriction per function.  Every clause of another
shape, such as one with a disjunctive head, an equality, an individual, a
range $r(x,y)\rightarrow B(y)$, or an inverse $r(x,y)\rightarrow s(y,x)$, is
\emph{residual}.  On the plain \EL{} route a non-empty residual makes the
worker defer before any saturation.  At the level of OWL the admitted language
consists of $\mathsf{SubClassOf}$, $\mathsf{EquivalentClasses}$, and
$\mathsf{DisjointClasses}$ over class names, $\top$, $\bot$, conjunction, and
existential restriction, with domains, role inclusions, chains, transitivity,
and reflexivity; this is OWL~2~EL without nominals, ranges, datatypes, and
ABox.

\subsection{Calculus}

The calculus derives, for a set $\mathcal{X}$ of \emph{contexts} that contains $\top$,
$\bot$, and every concept name of the ontology, a label $S(C)\subseteq\mathcal{X}$ for
each context $C$ and a set $E\subseteq \mathcal{X}\times\NR\times\mathcal{X}$ of edges.  $S$ and
$E$ are the smallest sets closed under the rules of
Table~\ref{tab:el-rules}.  The reading of $B\in S(C)$ is $\Onto\models C\sub B$,
and the reading of $(C,r,D)\in E$ is $\Onto\models C\sub\exists r.D$.

\begin{table}[t]
\centering
\caption{Completion rules of the \EL{} procedure.}
\label{tab:el-rules}
\small
\begin{tabular}{@{}lll@{}}
\toprule
Rule & Premises & Conclusion \\
\midrule
Init & $C\in\mathcal{X}$ & $C\in S(C)$, $\top\in S(C)$ \\
Sub & $A\in S(C)$, $A\sub B\in\Onto$ & $B\in S(C)$ \\
Conj & $A_1\in S(C)$, $A_2\in S(C)$, $A_1\sqcap A_2\sub B\in\Onto$ & $B\in S(C)$ \\
Ex$^{+}$ & $A\in S(C)$, $A\sub\exists r.B\in\Onto$ & $(C,r,B)\in E$ \\
Ex$^{-}$ & $(C,r,D)\in E$, $A\in S(D)$, $\exists r.A\sub B\in\Onto$ & $B\in S(C)$ \\
Bot & $(C,r,D)\in E$, $\bot\in S(D)$ & $\bot\in S(C)$ \\
Role & $(C,r,D)\in E$, $r\sub s\in\Onto$ & $(C,s,D)\in E$ \\
Chain & $(C,r,D)\in E$, $(D,s,F)\in E$, $r\circ s\sub t\in\Onto$ & $(C,t,F)\in E$ \\
Refl & $C\in\mathcal{X}$, $r$ reflexive & $(C,r,C)\in E$ \\
\bottomrule
\end{tabular}
\end{table}

\begin{theorem}[\EL{} completion; Lean, model]
\label{thm:el}
Let $\Onto$ be a set of normal forms and $\mathcal{X}$ a set of contexts as above.
\begin{enumerate}[leftmargin=1.5em,itemsep=1pt]
\item For every $C,B\in\mathcal{X}$: $\Onto\models C\sub B$ if and only if $B\in S(C)$
or $\bot\in S(C)$ (\lean{saturate\_entails\_iff}).
\item $\Onto$ is inconsistent if and only if $\bot\in S(\top)$
(\lean{saturate\_unsat\_iff}).
\item Algorithm~\ref{alg:el} stops with an empty queue after at most
$2(|\mathcal{X}|^2+|\mathcal{X}|^2|\NR|)+1$ iterations, and its store equals $S$ and $E$
(\lean{saturate\_queue\_nil}, \lean{saturate\_sub\_iff},
\lean{saturate\_edge\_iff}).
\item The rows that KM publishes from the store are exact: for every context
$C$ and every $D$, the published reading of $C\sub D$ holds if and only if
$\Onto\models C\sub D$ (\lean{readSub\_iff}); for every OWL~EL ontology in the
language above, every published subsumption between named classes equals
entailment under the OWL~2 direct semantics, and the procedure answers
(\lean{owlELClassify\_exact}, \lean{owlELClassify\_isSome}).
\end{enumerate}
\end{theorem}

The proof of completeness is the canonical-model argument.  The contexts $C$
with $\bot\notin S(C)$ form the domain of an interpretation with
$x_C\in B^\I$ if and only if $B\in S(C)$ and $(x_C,x_D)\in r^\I$ if and only if
$(C,r,D)\in E$; closure under the rules makes it a model of $\Onto$, and
$x_C$ witnesses every non-subsumption of $C$.  We use this interpretation
again in Section~\ref{sec:el-cert}.

\subsection{Algorithm}

\begin{algorithm}[t]
\caption{\EL{} saturation.  $\mathit{prop}(D,r)$ stores the right sides $B$ of
axioms $\exists r.A\sub B$ with $A\in S(D)$; $\mathit{pred}(D,r)$ stores the
contexts $C$ with $(C,r,D)\in E$; $r\sub^* s$ is the reflexive transitive
closure of the role hierarchy, computed once.}
\label{alg:el}
\small
\begin{algorithmic}[1]
\Require normal forms $\Onto$, contexts $\mathcal{X}$
\Ensure labels $S$, edges $E$
\Procedure{Add}{$\mathit{fact}$} \Comment{store and queue hold each fact at most once}
  \State \textbf{if} $\mathit{fact}$ is not stored: store it in $S$ or in $E$ and $\mathit{pred}$, and enqueue it
\EndProcedure
\State \textbf{for all} $C\in\mathcal{X}$: \Call{Add}{$\mathsf{lab}(C,C)$}, \Call{Add}{$\mathsf{lab}(C,\top)$}, and \Call{Add}{$\mathsf{edge}(C,r,C)$} for reflexive $r$
\While{the queue is not empty}
  \State take an item, preferring the context that is currently active
  \If{the item is $\mathsf{lab}(C,A)$}
    \State \textbf{for all} $A\sub B$: \Call{Add}{$\mathsf{lab}(C,B)$} \Comment{Sub}
    \State \textbf{for all} $A\sqcap A'\sub B$ or $A'\sqcap A\sub B$ with $A'\in S(C)$: \Call{Add}{$\mathsf{lab}(C,B)$} \Comment{Conj}
    \State \textbf{for all} $A\sub\exists r.B$: \Call{Add}{$\mathsf{edge}(C,r,B)$} \Comment{Ex$^+$}
    \State \textbf{if} $A=\bot$: \textbf{for all} $r$, $C'\in\mathit{pred}(C,r)$: \Call{Add}{$\mathsf{lab}(C',\bot)$} \Comment{Bot}
    \For{all $\exists r.A\sub B$} \Comment{Ex$^-$, label processed second}
      \State add $B$ to $\mathit{prop}(C,r)$; \textbf{for all} $C'\in\mathit{pred}(C,r)$: \Call{Add}{$\mathsf{lab}(C',B)$}
    \EndFor
  \ElsIf{the item is $\mathsf{edge}(C,r,D)$}
    \State \textbf{for all} $B\in\mathit{prop}(D,r)$: \Call{Add}{$\mathsf{lab}(C,B)$} \Comment{Ex$^-$, edge processed second}
    \State \textbf{if} $\bot\in S(D)$: \Call{Add}{$\mathsf{lab}(C,\bot)$} \Comment{Bot}
    \State \textbf{for all} $s\neq r$ with $r\sub^* s$: \Call{Add}{$\mathsf{edge}(C,s,D)$} \Comment{Role}
    \State \textbf{for all} $r\circ s\sub t$, $(D,s,F)\in E$: \Call{Add}{$\mathsf{edge}(C,t,F)$} \Comment{Chain, left}
    \State \textbf{for all} $s\circ r\sub t$, $C'\in\mathit{pred}(C,s)$: \Call{Add}{$\mathsf{edge}(C',t,D)$} \Comment{Chain, right}
  \EndIf
\EndWhile
\end{algorithmic}
\end{algorithm}

Algorithm~\ref{alg:el} is the procedure as implemented.  Every fact enters
the queue at most once, which bounds the iterations by the number of
possible facts.  A rule with two premises fires when the second premise is
processed, at which time the first is stored (the conjunction index lists
each axiom under both operands), so the fixpoint is independent of the
schedule.  The invariant of the correctness proof is that every rule
instance whose premises have all been processed has its conclusion stored,
and that every processed label has registered its propagations; the measure
$2(\mathit{bound}-|\mathit{facts}|)+|\mathit{queue}|$ decreases in every
iteration, since an iteration removes one item and each new fact adds one
item and one stored fact.  Because super-role edges are materialised by rule
Role, the rules Ex$^-$ and Chain match roles exactly and need no hierarchy
lookup.

The Lean model of item~3 differs from the Rust loop in three documented
points (one-step role lifting, conclusions computed from the store at the
time an item is taken, and seeding of the context of $\bot$).  A second
proof removes these differences on the default path: the serial loop of the plain \EL{} route is
written in the subset of Rust that Charon and Aeneas translate to Lean, with
the label and edge stores behind three traits, and the theorems are about
the translated functions (\emph{Lean, refinement}).  For trait
implementations that meet their contracts, the seeding functions and the
loop terminate without a panic, and for every seeded context $C\neq\bot$ and
every $B$: $B$ or $\bot$ is in the returned label of $C$ exactly when the
normal forms entail $C\sub B$ (\lean{ELCore.core\_init\_exact},
\lean{ELCore.core\_saturate\_exact}).  The same method covers the mapping of
clauses to normal forms, the construction of the index, the readout of rows,
and their composition from the interned clause rows to the published rows
(\lean{Join.route\_setup\_exact}).  Trusted are the Rust compiler, Charon
and Aeneas, the Aeneas models of machine integers, slices, and vectors, and
about 110 lines of wrappers that implement the three traits over hash sets.
An optional check, proved in Lean, compares a published \EL{} answer with the
parsed OWL source for one run (\lean{ELFrontCheck.front\_exact}).

\subsection{Optimisations}
\label{sec:el-opt}

The following techniques change the cost of Algorithm~\ref{alg:el} and not
its result (Table~\ref{tab:opt-el} gives their origin).  Each concept has
one contiguous record of its NF1, conjunction, NF3, and NF4 axioms, so the
loops at lines 6 to 11 read memory sequentially, and the queue drains one
context before activating the next, as in ELK~\cite{kazakov2011concurrent}.

For parallel saturation with $W$ worker threads, context number $c$ is
owned by worker $c\bmod W$, which holds the label of $c$, its outgoing
edges, its incoming links per role, and the propagation table of the NF4
axioms whose filler is in the label of $c$; no table is shared, and the
indexes of the axioms are read-only.  Every rule with two premises has both
premises in one context once the treatment of a new edge $(C,r,D)$ is split
into two items: one at the source $C$, which applies the role inclusions
and the chains whose middle context is $C$, and one at the target $D$,
which joins the incoming link with the propagation table of $D$, tests
$\bot$ in the label of $D$, and applies the chains whose middle context is
$D$.  A conclusion about a context of another worker is a message to its
owner, of one of two kinds, a new member of a label or a new edge, and
messages are sent in batches per destination.  Since both sides of a join register in the table of the context before
scanning it, and one thread executes them in sequence, the later finds the
earlier, and the result is the least fixpoint of the serial loop.  Termination is detected
by a shared counter of credits~\cite{mattern1989credit}: a worker holds one
credit while its queue, its outgoing buffers, or its inbox is non-empty,
and every batch holds one credit from before it becomes visible until the
receiver, having taken its own credit again, has applied it.  New work is
created only by a holder of a credit, so a counter of zero is stable and
shows that no item is queued and no message is in flight; the workers stop
when they observe it.  The output is identical byte for byte to that of the serial run.
Parallel saturation is optional; the default is the serial loop, which
carries the refinement proof and was 1.2\% slower in total.

If the residual is empty and the ontology
consists only of NF1 axioms between names, the taxonomy is reachability in a
graph.  KM drops self-loops and edges into $\top$, orders the concepts
topologically with Kahn's algorithm~\cite{kahn1962topological}, and unions
successor closures in reverse order; on a cycle it falls back to
Algorithm~\ref{alg:el}.  Whenever this path answers, its rows are exact
(\emph{Lean, model}: \lean{acyclicNF1\_exact}).

For very large flat terminologies normalisation dominates the running
time, and three readers classify such sources directly from the text, each
accepting a strict line grammar and declining on any other line.

The \emph{flat reader} accepts declarations, subclass axioms $A\sub B$ between
names, disjointness of names, existential leaves $A\sub\exists r.B$, and
role axioms without $\bot$.  It builds the graph of named subclass edges,
declines when two disjoint classes have a common descendant, and otherwise
publishes for every class the classes reachable from it by a depth-first
search.  Whenever it answers, the rows are exactly the entailed subsumptions
and the ontology is consistent with all classes satisfiable
(\emph{Lean, model}: \lean{flatDirect\_exact}, \lean{flatDirect\_consistent};
the search itself \emph{Lean, refinement}).

The \emph{Horn reader} accepts in addition conjunctive rules
$A_1\sqcap\cdots\sqcap A_n\sub B$ with or without a head, rules
$\exists r.F\sub H$, definitions
$H\equiv N_1\sqcap\cdots\sqcap N_k\sqcap\exists r_1.F_1\sqcap\cdots$, transitive
roles, class assertions, and existential assertions.  It proceeds in rounds.
In each round, every class that satisfies the body of a rule in the current
graph receives an edge to the head of the rule, where a class satisfies
$\exists r.F$ if it reaches a class with an existential edge over $r$ whose
filler reaches $F$, through further existential edges when $r$ is transitive.
A rule without a head whose body some class satisfies makes the reader
decline.  The rounds stop when one adds no edge, after at most
$|\mathcal{X}|^2+1$ rounds, and the reader publishes the reachability closure.
For an ABox, the asserted classes of each individual are closed under the
graph and the rules, and a rule without a head that fires on such a closure
makes the reader decline.  Whenever the reader answers, its rows equal
entailment by the rule set with the ABox (\emph{Lean, model}:
\lean{sparseHorn\_exact}, \lean{sparseHornABox\_exact}; the rounds
\emph{Lean, refinement}: \lean{sparse\_rows\_exact}).  It also declines four combinations of constructs on which counterexamples
of Section~\ref{sec:own} showed it wrong, such as role inclusions together
with definitions that have existential operands.

The \emph{union reader} accepts named edges, existential edges, transitive
roles, and definitions $D\equiv A_1\sqcup\cdots\sqcup A_n$.  It starts from
the named edges and the edges $A_i\sub D$ and adds in each round $D\sub X$
for every $X$ that every $A_i$ reaches (\lean{sparseUnion\_exact}).

Two screens publish an empty taxonomy without any saturation: when every TBox
axiom is $A\sub E$ for a positive expression $E$ that has no class name as a
top-level conjunct, every ABox axiom is a positive class assertion, and all
other axioms are declarations or positive role axioms, then no subsumption
between distinct names is entailed and the ontology is consistent
(\lean{emptyScreen\_exact}).  The line parsers of all readers are
\emph{tested}.

\subsection{Canonical-model checking and repair}
\label{sec:el-cert}

Many ontologies are almost in the language of Definition~\ref{def:nf}: a few
clauses are residual.  Two modes use the saturated state for such inputs.
Let $\Onto=\Onto_{E}\cup\Onto_{R}$ with $\Onto_E$ the normal forms and
$\Onto_R$ the residual clauses, and let $\I_S$ be the canonical interpretation
of the saturation of $\Onto_E$ defined after Theorem~\ref{thm:el}, in which
every function symbol $f$ of an existential is interpreted by the edge it
created.

\begin{proposition}[Model check]
\label{prop:el-check}
If $\I_S\models\Onto_R$, then for all contexts $C,B$ with $\bot\notin S(C)$:
$\Onto\models C\sub B$ if and only if $B\in S(C)$.
\end{proposition}

\begin{proof}
If $B\in S(C)$ then $\Onto_E\models C\sub B$ by soundness of the rules, and
$\Onto_E\subseteq\Onto$.  Conversely, $\I_S$ is a model of $\Onto_E$ by
Theorem~\ref{thm:el} and of $\Onto_R$ by assumption, so it is a model of
$\Onto$; $x_C\in C^{\I_S}$, and $x_C\in B^{\I_S}$ only if $B\in S(C)$.
\end{proof}

In the \emph{check} mode the worker compiles each residual clause into a join
over the tables of $\I_S$ and evaluates it; if every clause holds, the \EL{}
answer is published.  In the \emph{repair} mode the \EL{} answer is treated as
a lower bound, in the spirit of PAGOdA~\cite{zhou2015pagoda}, and models of
$\Onto$ supply upper bounds (Algorithm~\ref{alg:repair}).

\begin{algorithm}[t]
\caption{One repair pass with seed $k$.  A \emph{violation} is a residual
clause with a substitution into the elements of the current interpretation
under which the body holds and no head literal holds.  A \emph{choice} is a
triple of an element, a clause, and a head literal.  The bounds
$N_{\mathrm{round}}$ on rounds, $N_{\mathrm{restart}}$ on restarts, and
$N_{\mathrm{viol}}$ on violations per round limit the work of a pass; their
defaults are 64, 64, and $10^5$.  They decide only whether a pass finds a
model, since a pass returns an interpretation only after the complete check
of line~\ref{line:repair-check}.}
\label{alg:repair}
\small
\begin{algorithmic}[1]
\Require saturated state $(S,E)$ of $\Onto_E$, residual clauses $\Onto_R$, seed $k$
\Ensure a model $\I_k$ of $\Onto$ on the contexts, or \textsf{fail}
\State $\mathit{banned}\gets\emptyset$; $\mathit{restarts}\gets 0$
\State $\mathit{st}\gets$ copy of $(S,E)$; $\mathit{round}\gets 0$ \label{line:restart}
\While{$\mathit{st}$ has violations and $\mathit{round}<N_{\mathrm{round}}$}
  \For{each violation $(c,\sigma)$ of the round, at most $N_{\mathrm{viol}}$}
        \If{$c$ has an empty head or every choice for $(c,\sigma)$ is in $\mathit{banned}$}
      \State $t\gets$ the choice that put a body atom of $(c,\sigma)$ in place, else the latest choice outside $\mathit{banned}$ at an element of $\sigma$, else the latest choice outside $\mathit{banned}$
      \State \textbf{if} there is no such $t$ \textbf{then return} \textsf{fail}; add $t$ to $\mathit{banned}$; $\mathit{restarts}\gets\mathit{restarts}+1$
      \State \textbf{if} $\mathit{restarts}>N_{\mathrm{restart}}$ \textbf{then return} \textsf{fail} \textbf{else goto} line~\ref{line:restart}
    \EndIf
    \State select a head literal $L$ of $c$ with $(\sigma(x),c,L)\notin\mathit{banned}$, preferring in this order: the only literal left; a concept atom whose concept is not disjoint from a label of its element; a literal that keeps a number restriction satisfied; the literal given by a hash of $(\sigma(x),c,k)$
    \State make $L\sigma$ true: add the concept to the label of the element, add the edge, or, for an equality, unite the two elements in a union-find structure, after which labels and edges are read at representatives
  \EndFor
  \State saturate $\mathit{st}$ with Algorithm~\ref{alg:el}; $\mathit{round}\gets\mathit{round}+1$
  \If{$\bot\in S_{\mathit{st}}(C)$ for a named class $C$ with $\bot\notin S(C)$}
    \State add the choices that led to $\bot$ at $C$ to $\mathit{banned}$; $\mathit{restarts}\gets\mathit{restarts}+1$
    \State \textbf{if} $\mathit{restarts}>N_{\mathrm{restart}}$ \textbf{then return} \textsf{fail} \textbf{else goto} line~\ref{line:restart}
  \EndIf
\EndWhile
\State \textbf{if} every clause of $\Onto_R$ holds in $\mathit{st}$ \textbf{then return} the interpretation of $\mathit{st}$ \textbf{else return} \textsf{fail} \label{line:repair-check}
\end{algorithmic}
\end{algorithm}

The worker runs two passes by default, and at most eight, with different
seeds so that they make different choices.  A function symbol is
interpreted by the witness context of the saturation, read at its
representative, and two witnesses that an at-least restriction keeps
distinct are never merged.  Elements
whose label contains $\bot$ are outside the domain of the resulting
interpretation, and a pass may leave a named class without an element only
if the class was already unsatisfiable in the saturation of $\Onto_E$; a
choice that empties another named class is banned, and the pass restarts
from the saturated state with the ban.  Each returned $\I_k$ satisfies $\Onto_R$ by the check of
line~\ref{line:repair-check} and is closed under the rules of
Table~\ref{tab:el-rules}, so it is a model of $\Onto$ with $x_C\in C^{\I_k}$.  Therefore
$U_k(C)=\{B\mid x_C\in B^{\I_k}\}$ is an upper bound on the subsumers of $C$,
and $S(C)$ is a lower bound.  A class with $\bigcap_k U_k(C)=S(C)$ is answered
exactly.  If few classes remain undecided (at most 64, a bound on the cost of the
second step), the worker publishes the decided rows and the
consequence-based engine classifies the rest; otherwise it defers.

\section{Consequence-based engine}
\label{sec:cb}

The consequence-based (CB) engine implements the context calculus of Bate et
al.\ for \SROIQ{} without
nominals~\cite{bate2016sriq,bate2018jair} with the nominal extension of Tena
Cucala, Cuenca Grau, and Horrocks~\cite{tenacucala2018ijcai}, and it follows
the term order and index design of
Sequoia~\cite{tenacucala2019sequoia,tenacucala2021payg}.  Every route of KM contains it as the main procedure or as a fallback.  Like \EL{} completion it derives
consequences instead of building models, and it never backtracks; unlike
\EL{} completion it derives clauses with disjunctive heads and equalities.

\subsection{Contexts and clauses}

A \emph{context} stands for a set of elements of a model that share some
known atoms, as a context of the \EL{} procedure stands for the instances of
one class.

\begin{definition}[Context structure]
The \emph{context terms} are the central variable $x$, the predecessor
variable $y$, the function terms $f(x)$ with $f\in N_F$, and, in nominal
mode, individuals $o$ and the terms $f(o)$ for the witnesses of existentials
at individuals.  A \emph{context atom} is $A(t)$ for a context term $t$;
$R(x,t)$ or $R(t,x)$ for a context term $t$; or, in nominal mode, a ground
atom.  A \emph{context literal} is a context atom, an equality $s\approx t$,
or an inequality $s\not\approx t$ between two context terms $s$ and $t$;
the data structure admits every pair of context terms, and the literal
order below compares all of them.  A \emph{context clause} is $\Gamma\rightarrow\Delta$
where $\Gamma$ is a conjunction of atoms of the forms $A(x)$, $A(y)$,
$R(x,y)$, $R(y,x)$, and ground atoms, and $\Delta$ is a disjunction of
context literals.  A \emph{context structure} for an ontology $\Onto$
is a tuple $\mathcal{D}=(V,E,\core,S,\succ)$ where $V$ is a set of contexts;
$E\subseteq V\times V\times N_F$ is a set of edges labelled by function
symbols; $\core_v$ is a conjunction of atoms for each $v\in V$; $S_v$ is a set
of context clauses; and $\succ_v$ is a strict order on literals.
\end{definition}

In a clause of $S_v$ the variable $x$ denotes an arbitrary element
represented by $v$, $y$ denotes the element from which it was reached, and
$f(x)$ denotes the witness of an existential at $x$.  The body $\Gamma$
consists of atoms that are assumed about $x$ and $y$: the core, and
\emph{hypotheses} that a predecessor has announced it may derive.  The
structure is \emph{sound} if for every $v$ and every
$\Gamma\rightarrow\Delta\in S_v$,
$\Onto\models\core_v\wedge\Gamma\rightarrow\Delta$.

The order $\succ_v$ restricts inferences to maximal literals.  KM uses one order in all contexts.  Terms are ordered by
$y\prec x\prec o\prec f(x)\prec f(o)$ for all individuals $o$ and function
symbols $f$,
with a fixed total order among individuals and among function symbols; KM
encodes terms as 32-bit integers whose numeric order is this order.  An
equality $s\approx t$ is compared as the multiset $\{s,t\}$ and an inequality
$s\not\approx t$ as $\{s,s,t,t\}$, by the multiset extension of the term
order, so that with the same larger side every inequality lies above every
equality.  An atom is compared with an equation through its largest term,
and two atoms are compared first by their largest terms.  Among atoms over
the same terms, every atom over $y$, that is $B(y)$, $R(x,y)$, and $R(y,x)$,
lies below all other atoms; distinct concept atoms $A(t)$, $B(t)$ on the same
term are incomparable, so resolution applies to every disjunct of a head.
When some clause head contains a disjunction over definers, the definers are
ordered totally among themselves and above the named concepts, as in Sequoia,
which restricts resolution to one definer per head while every named
disjunct stays maximal.  Until v1.9.0 only the atoms over $y$ that occur in
some clause body were at the bottom, which is the condition of the published
calculus; Section~\ref{sec:own} gives the reason for the change.

\subsection{Rules}

Table~\ref{tab:cb-rules} gives the rules for ontologies without nominals.  We
write $\Delta\not\succeq_v L$ when no literal of $\Delta$ is greater than or
equal to $L$, and $\Gamma\rightarrow\Delta\mathrel{\hat\in}S_v$ when $S_v$
contains a clause $\Gamma'\rightarrow\Delta'$ with $\Gamma'\subseteq\Gamma$ and
$\Delta'\subseteq\Delta$, or $\Delta$ is a \emph{head tautology}: it contains
$s\approx s$, or both $s\approx t$ and $s\not\approx t$.  A hypothesis
$A'\rightarrow A'$ is therefore not redundant.  $\mathrm{Su}(\Onto)$
is the set of \emph{successor triggers}.  The published calculus takes the
atoms $B(x)$, $R(x,y)$, $R(y,x)$ whose predicates occur in a clause body of
$\Onto$ in the corresponding position; KM takes all atoms $B(x)$, $R(x,y)$,
and $R(y,x)$, which only adds hypotheses.  $\mathrm{Pr}(\Onto)$ is the set of
\emph{predecessor triggers}: every atom $B(y)$, the atom $R(x,y)$ when a
clause body of $\Onto$ contains $R(z,x)$ for a neighbour variable $z$, and
the atom $R(y,x)$ when a clause body contains $R(x,z)$.  The
substitution $\sigma_f=\{x\mapsto f(x),\,y\mapsto x\}$ translates a clause of
a successor into the vocabulary of its predecessor.

\begin{table}[t]
\centering
\caption{Rules of the context calculus for ontologies without nominals, after
Bate et al.~\cite{bate2016sriq}.  Premises and conclusion are clauses of
$S_v$ unless another context is named; Elim removes its premise.}
\label{tab:cb-rules}
\small
\renewcommand{\arraystretch}{1.25}
\begin{tabular}{@{}l>{$\displaystyle}c<{$}>{\raggedright\arraybackslash}p{0.33\textwidth}@{}}
\toprule
Rule & \text{Inference} & Side conditions \\
\midrule
Core & \frac{}{\top\rightarrow A} & $A\in\core_v$ \\[2ex]
Hyper & \frac{\Gamma_1\rightarrow\Delta_1\vee A_1\sigma\quad\cdots\quad\Gamma_n\rightarrow\Delta_n\vee A_n\sigma}{\textstyle\bigwedge_i\Gamma_i\rightarrow\Delta\sigma\vee\bigvee_i\Delta_i} & $\bigwedge_{i}A_i\rightarrow\Delta\in\Onto$; $\sigma(x)=x$; $\Delta_i\not\succeq_v A_i\sigma$ \\[2ex]
Eq & \frac{\Gamma_1\rightarrow\Delta_1\vee s_1\approx t_1\qquad\Gamma_2\rightarrow\Delta_2\vee L}{\Gamma_1\wedge\Gamma_2\rightarrow\Delta_1\vee\Delta_2\vee L[t_1/s_1]} & $s_1\succ_v t_1$; $\Delta_1\not\succeq_v s_1\approx t_1$; $\Delta_2\not\succeq_v L$; $s_1$ in a maximal position of $L$ \\[2ex]
Ineq & \frac{\Gamma\rightarrow\Delta\vee t\not\approx t}{\Gamma\rightarrow\Delta} & \\[2ex]
Factor & \frac{\Gamma\rightarrow\Delta\vee s\approx t\vee s\approx t'}{\Gamma\rightarrow\Delta\vee t\not\approx t'\vee s\approx t'} & $s\succ_v t'$; $\Delta\vee s\approx t\not\succeq_v s\approx t'$ \\[2ex]
Elim & \frac{\Gamma\rightarrow\Delta}{\text{(removed)}} & $\Gamma\rightarrow\Delta\mathrel{\hat\in}S_v\setminus\{\Gamma\rightarrow\Delta\}$ \\[2ex]
Succ & \frac{\Gamma\rightarrow\Delta\vee A\ \in S_u}{(u,v,f)\in E,\quad A'\rightarrow A'\ \in S_v\ \text{for } A'\in K_2\setminus\core_v} & $A$ contains $f(x)$; $\Delta\not\succeq_u A$; no edge $(u,v',f)$ has $A'\rightarrow A'\mathrel{\hat\in}S_{v'}$ for all $A'\in K_2\setminus\core_{v'}$; $v$ is chosen by the strategy with $\core_v\subseteq K_1$ \\[2ex]
Pred & \frac{\textstyle\bigwedge_{i}A_i\rightarrow\bigvee_{j}L_j\ \in S_v\qquad\Gamma_i\rightarrow\Delta_i\vee A_i\sigma_f\ \in S_u}{\textstyle\bigwedge_i\Gamma_i\rightarrow\bigvee_i\Delta_i\vee\bigvee_j L_j\sigma_f\ \in S_u} & $(u,v,f)\in E$; every $L_j\in\mathrm{Pr}(\Onto)$; $\Delta_i\not\succeq_u A_i\sigma_f$ \\
\bottomrule
\end{tabular}

\smallskip
\begin{minipage}{\textwidth}\footnotesize
In Succ, $K_1=\{A'\in\mathrm{Su}(\Onto)\mid\top\rightarrow A'\sigma_f\in S_u\}$
and $K_2=\{A'\in\mathrm{Su}(\Onto)\mid\Gamma'\rightarrow\Delta'\vee A'\sigma_f\in S_u,\ \Delta'\not\succeq_u A'\sigma_f\}$.
\end{minipage}
\end{table}

The rules read as follows.  Hyper is hyperresolution of an ontology clause
with context clauses on their maximal literals.  Eq, Ineq, and Factor are the
rules of ordered paramodulation~\cite{bachmair1994rewrite} and handle the
equalities that number restrictions and functionality introduce.  Succ fires
when a context derives an atom about a witness $f(x)$: it selects a context
$v$ for the witness, whose core consists of atoms known to hold at $f(x)$
unconditionally ($K_1$), and announces every further atom that might hold
there ($K_2$) as a hypothesis $A'\rightarrow A'$.  Pred returns a consequence:
when the successor has derived, from some hypotheses, a clause whose head
speaks only about $x$ and $y$, the predecessor resolves the hypotheses away
against the clauses that justified them and obtains the head about $f(x)$ and
$x$.

A \emph{strategy} decides which context Succ selects.  The \emph{central}
strategy, the default, takes as $K_1$ the atoms over $f(x)$ that the
context has derived as unit clauses $\top\rightarrow A(f(x))$, and uses
$\core_v=K_1$.  A context is identified by the pair of $K_1$ and the set
$K_c$ of \emph{conditional single triggers}: the atoms over $f(x)$ outside
$K_1$ that are the only atom over $f(x)$ in the head of the clause that
derived them.  All other atoms of $K_2$ are sent as hypotheses and do not
enter the key.  When $K_1$ grows, the edge for $f$ is moved to the context
of the larger key.  This follows the eager strategy of
the framework~\cite{simancik2014fpt}.  The \emph{per-function} strategy uses
one context with an empty core per function symbol and sends everything as
hypotheses; it creates fewer contexts and derives longer clauses, and KM uses
it for a retry on one thread when the central strategy exhausts its memory.

\begin{theorem}[Context calculus~\cite{bate2016sriq}]
\label{thm:cb}
Let $\mathcal{D}$ be a sound context structure for a clause set $\Onto$ in
which no rule of Table~\ref{tab:cb-rules} is applicable, let $q$ be a context
with $\core_q=A(x)$, and let $B(x)$ be an atom such that no literal $L$
over $x$ or a larger term satisfies $B(x)\succ_q L$.  In KM's order every
atom $B(x)$ with a named class $B$ has this property, since atoms over the
same term are incomparable or, under the definer order, the named ones lie
below the definers.  Then $\Onto\models A\sub B$
if and only if $\top\rightarrow B(x)\mathrel{\hat\in}S_q$.  In particular $A$ is
unsatisfiable if and only if $\top\rightarrow\bot\in S_q$.
\end{theorem}

One saturation is therefore a classification: KM creates a context with
core $A(x)$ for every named class $A$ and one with empty core for $\top$,
saturates, and reads the subsumers of $A$ off the unit clauses of its
context; the ontology is inconsistent if and only if the context of $\top$
contains the empty clause.

The status of Theorem~\ref{thm:cb} for KM is \emph{Lean, model}.  For the
saturation procedure with KM's literal order and the central or per-function strategy,
the development proves termination after at most $|V|$ times the number of
possible clauses rounds, soundness of every clause, and the exact readouts of
subsumption, unsatisfiability, and consistency from one run.  The
completeness argument is a model construction from any structure that is
closed under the rules modulo Elim, so it is independent of the order in
which the engine applies rules.  The base theorem has the input language
$\mathcal{ALCHI}$ with number restrictions over simple roles in the normal
forms of Section~\ref{sec:clauses} and an RBox with chains and transitivity
encoded by the automata of Section~\ref{sec:automata}
(\lean{km\_sriq\_enc\_entails\_iff}, \lean{km\_sriq\_enc\_unsat\_iff},
\lean{km\_sriq\_enc\_consistent\_iff}).  Further theorems extend it to source
ontologies with $\Self$ and reflexive or irreflexive roles, with an ABox,
with equality and inequality assertions, and with data properties, and a
function in Lean composes them: for a source ontology it returns the theorem
that applies or declines (\lean{km\_composedXD\_entails},
\lean{km\_composedXD\_consistent}).  It covers about 85\% of the ORE pool; most of the rest combine positive
nominals with number restrictions, the domain of the Nom rule below, or
contain rules, keys, asymmetric or disjoint roles, or datatype constructs
outside the formalised datatype map.

\subsection{Nominals and the ABox}
\label{sec:cb-nominals}

Individuals break the tree shape that the calculus exploits: an element
deep in a model can be forced to equal a named individual.  The nominal
calculus~\cite{tenacucala2018ijcai} adds one \emph{ground context} whose
clauses are ground and hold of the named individuals.  In nominal mode KM
installs every assertion there, instantiates every clause without a body at
every individual, and adds four rules (Table~\ref{tab:cb-nominal}).

\begin{table}[t]
\centering
\caption{Additional rules of the engine in nominal mode, as implemented;
$g$ is the ground context.}
\label{tab:cb-nominal}
\small
\renewcommand{\arraystretch}{1.25}
\begin{tabular}{@{}l>{$\displaystyle}c<{$}>{\raggedright\arraybackslash}p{0.36\textwidth}@{}}
\toprule
Rule & \text{Inference} & Side conditions \\
\midrule
r-Succ & \frac{\Gamma\rightarrow\Delta\vee L\ \in S_v}{(v,g)\in E,\quad L\rightarrow L\ \in S_g} & $\Delta\not\succeq_v L$; $L$ is $B(o)$, $R(x,o)$, $R(o,x)$, or an equation with an individual \\[2ex]
r-Pred & \frac{\textstyle\bigwedge_i L_i\rightarrow\Delta\ \in S_g\qquad\Gamma_i\rightarrow\Delta_i\vee L_i\ \in S_v}{\textstyle\bigwedge_i\Gamma_i\rightarrow\bigvee_i\Delta_i\vee\Delta\ \in S_v} & every $L_i$ and every individual of $\Delta$ announced by $v$; $\Delta_i\not\succeq_v L_i$ \\[2ex]
Join & \frac{\Gamma\wedge L\rightarrow\Delta\ \in S_v\qquad\Gamma'\rightarrow\Delta'\vee L\ \in S_g}{\Gamma\wedge\Gamma'\rightarrow\Delta\vee\Delta'\ \in S_v} & $L$ ground and maximal in $\Gamma'\rightarrow\Delta'\vee L$ \\[2ex]
Nom & \frac{\Gamma\rightarrow\Delta\vee\textstyle\bigvee E}{\Gamma\rightarrow\Delta\vee y\approx o_1\vee\cdots\vee y\approx o_k} & a clause of ${\leq}n\,R.D$ applies at an individual $o$ with neighbour variables bound to non-individuals; $E$ are the head equalities that became $y\approx y$ or $y\approx f(o')$; $o_1,\ldots,o_k$ are fresh for the firing \\
\bottomrule
\end{tabular}

\smallskip
\begin{minipage}{\textwidth}\footnotesize
r-Succ also lets a context announce its maximal atoms $A(x)$ to each
successor over an edge as hypotheses $A(y)\rightarrow A(y)$ when some clause
body of $\Onto$ contains a role atom $R(z,x)$.  Join also transfers the unit
clauses of $v$ to $g$, with $x$ replaced by $o$ and under the condition
$\Delta$, from a clause $\top\rightarrow\Delta\vee x\approx o$ of $S_v$.  In
Nom the width is $k=k_1+k_2$: $k_1=\max(1,m-1)$ if some equality became
$y\approx y$ and $m$ neighbour variables are bound to $y$, else $k_1=0$, and
$k_2$ is the number of distinct terms $f(o')$ among the replaced equalities.
\end{minipage}
\end{table}

Nom is the counterpart of the new-nominal rule of
tableaux~\cite{horrocks2007shoiq}.  The ground context holds one clause set
for all individuals, equalities between individuals are kept as a quotient
with one representative per class, and a context that announced an
individual subscribes to the ground clauses about it.  Edges to the ground context are labelled by individuals, and a context
that announced $o$ receives the ground clauses about $o$ through r-Pred as
they are derived.  A context with a clause
$\Gamma\rightarrow\Delta\vee x\approx o$ opens no such edge, and it
subscribes to $o$ with an edge that carries no hypotheses, over which it
receives the ground clauses without a body.  Unconditional asserted equalities between individuals are applied before
saturation.  A firing of Nom is identified by its context, the ontology
clause, the side premises selected for the body atoms, and the
substitution; the block $o_1,\ldots,o_k$, with the width $k$ of the Nom rule, is allocated once per firing and
is reused when the same firing recurs, which keeps the saturation finite
and makes reruns deterministic.  A firing in the same context whose body
and remaining head contain those of an earlier firing takes the block of
the earlier one, since its conclusion is then subsumed
(\lean{Nominals.nom\_shared\_cover\_sound}).  A run in which the blocks
would exceed the budget of fresh individuals, 4,096 by default, or the range of individual
identifiers of the term layout, is marked incomplete and publishes
nothing.  For an
ontology whose TBox mentions no individual, no ordinary context derives a
ground atom, the four rules never fire, and the ground context is an ordinary
saturation at each individual; for this case the development proves that the
ontology with its ABox is consistent if and only if the ground context lacks
the empty clause, and that subsumptions are read off exactly as before
(\emph{Lean, model}).

Differential tests against HermiT found two places where KM's
implementation of the nominal rules, as we read them, gave wrong answers: a
side condition whose completeness argument needs hypotheses that the rule
did not install, and a literal order under which an equality with a nominal
was not maximal.  KM deviates from its first implementation in both
(Section~\ref{sec:own}).  Ontologies in which nominals occur only negatively are covered by
the theorems for ground contexts.  For ontologies in which nominals occur
positively and no number restriction or functional role occurs, the theorem
holds under a condition on the finished run (\lean{PosRunOK}).  For
positive nominals with number restrictions, where Nom fires, the rules are
\emph{tested}, the automatic route combines them with the tableau procedure, and
whether the defects above lie in our reading or in the published calculus is
open.

\subsection{Algorithm and optimisations}
\label{sec:cb-opt}

Each context runs a given-clause loop.  It keeps a set of \emph{worked-off}
clauses and a queue; it takes a clause from the queue, discards it if a
worked-off clause subsumes it, removes the worked-off clauses that it
subsumes, and applies Hyper, Eq, Ineq, and Factor between it and the
worked-off set.  Units are taken first, and a context that derives the empty
clause stops.  Contexts communicate only through Succ and Pred.  The driver
collects all pending messages into one batch, applies each to its target, and
then saturates every touched context once; it stops when no message is
pending.  A cap of 25 million messages remains as a safeguard, and a run that
reaches it publishes nothing.

Termination holds because terms have at most one level of function
symbols and context keys range over a finite set.  The worst case is doubly
exponential~\cite{bate2016sriq}; the techniques below, listed in
Table~\ref{tab:opt-cb}, decide whether a real ontology finishes.

Each distinct clause is stored once in an arena, and
contexts hold identifiers.  The clauses that follow from the ontology without
any core, the closure of the context with empty core, are computed once and
attached to every context as a shared base layer, so a context stores only
what its core adds.  Its clauses must also enter the pool from which r-Succ offers central
concepts to successors; omitting them lost a subsumption
(Section~\ref{sec:own}).

Forward subsumption finds candidates through an index on the least head
literal, and a 64-bit signature rejects most before the subset test.

For an ontology clause with $n$ body atoms the Hyper rule
must find all combinations of context clauses whose maximal literals match.
It binds the body position with the fewest candidates first, narrows the
remaining candidate sets by a semijoin before enumerating, and enumerates
only one ordering of the interchangeable neighbour variables
$z_0,\ldots,z_n$ of an at-most clause, which removes a factor of $(n+1)!$.

The engine withholds a hypothesis that cannot change the successor.  It skips a trigger $C(f(x))$ when the successor
already contains $\top\rightarrow C(x)$, and it drops a trigger $p$ when a
kept trigger $q$ derived under the same condition yields $p$ by a clause
$q\rightarrow p$.  Both are exact because the completeness proof needs less
than the hypothesis $A'\rightarrow A'$ that Succ installs.  It suffices that
the successor contains a \emph{covering clause} for each announced atom, a
clause that lets Pred return to the predecessor everything that the
hypothesis would return; a unit $\top\rightarrow C(x)$ covers $C$
(\lean{covers\_unit}), and the hypothesis for $q$ with the clause
$q\rightarrow p$ covers $p$ when the clauses that derive $p$ and $q$ in the
predecessor have the same body and remaining head (\lean{covers\_partner}).
KM tests this condition for every clause that announced $p$, and an option
checks the cover of every maximal atom over a function term in the final
state.

Message passing between contexts is semi-naive: the pools of clauses
eligible for Succ and Pred are append-only with high-water marks, and a
context without new clauses is skipped.  The Pred join keeps only the
antichain of the strongest partial results.

For classification, classes in one strongly connected component of told subclass
axioms share a context.  Threads take batches of query classes from a shared
cursor, and each runs an independent engine over an immutable prepared
ontology; since the subsumers of one query depend on no other query, the
partition changes no result.

When the parallel run exceeds its memory or time cap, the supervisor
retries once on one thread with the per-function strategy.

Three further techniques are implemented and switched off in every route
because they lose answers without a repair step that we have not proved: a
total order on all concept atoms, resolution ordered from the query, and
splitting of residual disjunctions.

\section{Tableau procedure}
\label{sec:ht}

The third procedure decides satisfiability by constructing a model.  It
began as a function-by-function translation into Rust of the tableau kernel
of Konclude~v0.7.0~\cite{steigmiller2014konclude,steigmiller2016thesis}:
completion algorithm, saturation, caches, classifier, and role-automata
preprocessor.  It departs
from Konclude where proofs and tests showed the translated behaviour wrong
or unproven: three changes to blocking (Section~\ref{sec:blocking}), the
repairs listed in Section~\ref{sec:own}, a condition under which each
optimisation is used, and the contract of Section~\ref{sec:contract} that it
returns a complete taxonomy or defers.  KM enters it through a
\emph{bridge} that rebuilds Konclude's concept structures from the source
axioms of the frontend.  Konclude's publications describe the design; we describe the procedure,
its departures from Konclude, and the theorems about it.
Table~\ref{tab:opt-bridge} in Appendix~\ref{app:tables} lists the
techniques with the condition under which each is exact.

\subsection{Input, absorption, and deferral}

The bridge accepts class expressions over named classes, $\top$, $\bot$,
nominals, $\neg$, $\sqcap$, $\sqcup$, $\exists R.C$, $\forall R.C$,
${\geq}n\,R.C$, ${\leq}n\,R.C$, and $\exists R.\Self$ over named and inverse
roles, an RBox with hierarchy, inverses, transitivity, complex inclusions,
functionality, disjointness, and asymmetry, typed ABox facts, and a datatype
fragment.  An axiom $A\sub C$ or $A\equiv C$ with a class name on the left is
kept as a \emph{lazily unfolded} definition: $C$ is added to a node only when
$A$ is~\cite{horrocks2000axioms}.  A general inclusion $C\sub D$ would
otherwise become the disjunction $\neg C\sqcup D$ at every node.  Konclude's
\emph{triggered binary absorption} rewrites it into an implication
$T\rightarrow D'$ whose antecedent $T$ is a conjunction of class names and
\emph{trigger} concepts that are propagated backwards along roles, so that
the consequent is added only where the absorbed part of $C$ is known to hold;
the part of $C$ that cannot be absorbed remains as a disjunction in the
consequent~\cite{hudek2006binary,steigmiller2014absorption}.  Universal restrictions
over complex roles become automaton concepts as in
Section~\ref{sec:automata}, here with Konclude's automata.

The absorber works on an inclusion in the form
$L_1\sqcap\cdots\sqcap L_m\sub H_1\sqcup\cdots\sqcup H_n$.  A \emph{trigger}
of a concept $L$ is a concept name $\tau(L)$, defined when possible, such that
the added implications derive $\tau(L)$ at every node that is an instance of
$L$:
\begin{itemize}[leftmargin=1.5em,itemsep=1pt]
\item $\tau(A)=A$ for a class name $A$, and $\tau(\top)=\top$;
\item $\tau(\{a\})$ is a fresh name asserted at the individual $a$;
\item $\tau(L\sqcap L')$ is a fresh name $T$ with the binary implication
$\tau(L)\wedge\tau(L')\rightarrow T$, and longer conjunctions form a chain of
such implications, shared between inclusions;
\item $\tau(L\sqcup L')$ is a fresh name $T$ with $\tau(L)\rightarrow T$ and
$\tau(L')\rightarrow T$;
\item $\tau(\exists R.L)$ is a fresh name $T$ with
$\tau(L)\rightarrow\forall\inv{R}.T$, so that $T$ is propagated from a
filler to its $R$-predecessors, and $\tau(\exists R.\top)$ is the domain
trigger of $R$; ${\geq}1\,R.L$, $\neg\forall R.\neg L$, and
$\neg{\leq}0\,R.L$ are treated in the same way, and the trigger is
undefined when the role table has no inverse for $R$;
\item in a disjunction, an operand $\{a\}$ contributes by asserting $T$ at
the individual $a$;
\item no other concept has a trigger, and a concept with an operand
without a trigger has none.
\end{itemize}
The absorber collects the triggers of every $L_i$ and of the complement of
every $H_j$; the $H_j$ whose complement has no trigger form the residual.  If
every $L_i$ has a trigger and at least one trigger was collected, the
inclusion is replaced by the implication from
the conjunction of the collected triggers to the disjunction of the
residual, or to $\bot$ when the residual is empty (\emph{full absorption}).
Otherwise a conjunction of triggers of some of the literals, which is a
necessary condition for a node to violate the inclusion, guards the complete
original disjunction $\neg L_1\sqcup\cdots\sqcup H_n$ (\emph{partial
absorption}).  An inclusion without any trigger stays a disjunction at every
node.  Every added implication is entailed when the fresh names are read as the
concepts they stand for; faithfulness to the source TBox is an obligation of
Section~\ref{sec:ht-open}.  A final pass extracts, for every disjunction,
the concepts that the unfolding of every operand contains, and adds them
when the disjunction is added.

The bridge defers when any axiom or clause cannot be encoded, on the
universal role, on data constructs outside the datatype fragment for which
its rules are exact, on an inverse role together with a definition $N\equiv\forall R.\neg F$
(on which KM once answered wrongly and Konclude does not terminate within an
hour), when the consistency check of the ABox is
undecided, and when any class is left without a verdict after the retries
that its budgets allow.

\subsection{Completion graphs and expansion rules}

\begin{definition}[Completion graph]
A \emph{completion graph} is a tuple
$G=(V,E,\mathcal{L},\not\doteq)$ where $V$ is a set of nodes, partitioned into
\emph{nominal} nodes and \emph{blockable} nodes; $\mathcal{L}(v)$ is a set of
concepts in negation normal form for $v\in V$; $\mathcal{L}(v,w)$ is a set of
roles for $(v,w)\in E$; and $\not\doteq$ is a symmetric relation on $V$.
$w$ is an \emph{$R$-neighbour} of $v$ if $\mathcal{L}(v,w)$ contains a
subrole of $R$ or $\mathcal{L}(w,v)$ contains a subrole of $\inv{R}$.  $G$
contains a \emph{clash} if some $\mathcal{L}(v)$ contains $\bot$ or both $A$
and $\neg A$, if $v\not\doteq v$, if $\neg\exists R.\Self\in\mathcal{L}(v)$
and $v$ is its own $R$-neighbour, if a node has more than $n$ pairwise
$\not\doteq$ $R$-neighbours with $C$ and ${\leq}n\,R.C$ in its label, or if
an edge carries two disjoint roles.
\end{definition}

Every fact of the graph carries a \emph{dependency set}, the set of branching
points on which its derivation depends.  The expansion rules are those of the
\SROIQ{} tableau~\cite{horrocks2006sroiq,horrocks2007shoiq} in Konclude's
formulation (Table~\ref{tab:ht-rules}).

\begin{table}[t]
\centering
\caption{Expansion rules of the tableau procedure.  A rule applies to a node
$v$ that is not blocked; generating rules ($\exists$, $\geq$) apply only when
$v$ is not blocked and, by the scheduler, when no other rule is pending at an
ancestor of $v$.}
\label{tab:ht-rules}
\small
\begin{tabularx}{\textwidth}{@{}lX@{}}
\toprule
Rule & Condition and action \\
\midrule
$\sqcap$ & $C_1\sqcap C_2\in\mathcal{L}(v)$: add $C_1$ and $C_2$. \\
Unfold & $A\in\mathcal{L}(v)$ and $A\sub C$ or $A\equiv C$ is a definition: add $C$. \\
Impl & an implication $T_1\wedge\cdots\wedge T_k\rightarrow D$ with every
$T_i\in\mathcal{L}(v)$: add $D$. \\
$\sqcup$ & $C_1\sqcup\cdots\sqcup C_k\in\mathcal{L}(v)$ and no $C_i\in\mathcal{L}(v)$:
branch, adding one $C_i$. \\
$\exists$ & $\exists R.C\in\mathcal{L}(v)$ and $v$ has no $R$-neighbour with
$C$: create a blockable node $w$ with $\mathcal{L}(v,w)=\{R\}$,
$\mathcal{L}(w)=\{C\}$. \\
$\forall$ & $\forall R.C\in\mathcal{L}(v)$ and $w$ an $R$-neighbour of $v$:
add $C$ to $\mathcal{L}(w)$. \\
Aut & an automaton concept $\forall\mathcal{A}_q.C\in\mathcal{L}(v)$, $w$ an
$S$-neighbour of $v$, $q'\in\delta(q,S)$: add $\forall\mathcal{A}_{q'}.C$ to
$\mathcal{L}(w)$; if $q$ is final, add $C$ to $\mathcal{L}(v)$. \\
$\Self$ & $\exists R.\Self\in\mathcal{L}(v)$: add $R$ to $\mathcal{L}(v,v)$. \\
$\geq$ & ${\geq}n\,R.C\in\mathcal{L}(v)$ and $v$ has no $n$ pairwise
$\not\doteq$ $R$-neighbours with $C$: create $n$ such nodes, pairwise
$\not\doteq$. \\
Choose & ${\leq}n\,R.C\in\mathcal{L}(v)$, $w$ an $R$-neighbour of $v$ with
neither $C$ nor $\dot\neg C$, the negation normal form of $\neg C$: branch, adding $C$ or $\dot\neg C$ to
$\mathcal{L}(w)$. \\
$\leq$ & ${\leq}n\,R.C\in\mathcal{L}(v)$ and $v$ has more than $n$
$R$-neighbours with $C$, two of which are not $\not\doteq$: branch over the
pairs, merging one node of the pair into the other. \\
Nominal & $\{o\}\in\mathcal{L}(v)\cap\mathcal{L}(w)$, $v\neq w$: merge $v$
and $w$. \\
NN & ${\leq}n\,R.C\in\mathcal{L}(v)$ for a nominal node $v$ with a blockable
$R$-neighbour that $v$ did not create: see Section~\ref{sec:nn}. \\
\bottomrule
\end{tabularx}
\end{table}

\emph{Merging} a node $w$ into $w'$ adds the label and the edges of $w$ to
$w'$, removes $w$, and prunes the blockable descendants of $w$; a nominal
node is merged only into a nominal node.  The procedure applies rules until
the graph contains a clash, in which case it backtracks, or until no rule
applies to a node that is not blocked, in which case the graph represents a
model.

\subsection{Blocking}
\label{sec:blocking}

Without blocking the $\exists$ rule would generate infinite paths.  A
blockable node is \emph{blocked} if it or one of its ancestors is
\emph{directly blocked}.  Konclude uses anywhere blocking with an optimised
test that requires an inclusion of labels in place of equality and examines
only the constraints that the predecessor can violate.

\begin{definition}[Optimised subset blocking]
\label{def:blocking}
Let $w$ be a blockable node with predecessor $v$, and let $w'$ be a blockable
node that is not blocked, was created before $w$, and is not $w$'s
predecessor.  $w$ is \emph{directly blocked by} $w'$ if
Algorithm~\ref{alg:blocking} returns true.  In the algorithm, $S$ ranges over
the roles such that $v$ is an $S$-neighbour of $w$, and the \emph{counted
neighbours} of $w'$ for a role $S$ and concept $C$ are the $S$-neighbours of
$w'$ with $C$ in their label among the following nodes: $w'$ itself, nominal
nodes, and blockable nodes below $w'$ in the tree; a link to a node that was
merged away is ignored.
\end{definition}

\begin{algorithm}[t]
\caption{The blocking test of the tableau procedure for a node $w$ with predecessor $v$
and a candidate blocker $w'$.  $\dot\neg C$ denotes the negation normal form
of $\neg C$.}
\label{alg:blocking}
\small
\begin{algorithmic}[1]
\State \textbf{if} $\mathcal{L}(w)\not\subseteq\mathcal{L}(w')$ \textbf{then return} false \Comment{B1}
\State \textbf{if} $w$ has no predecessor \textbf{then return} false
\State \textbf{if} $w$ stores no link to another node \textbf{then return} true \Comment{no inverse role applies}
\State $\mathit{free}\gets$ true \Comment{true while $v$ counts for no at-most restriction of $w'$}
\For{each role $S$ of a link that $w$ stores to $v$}
  \State \textbf{if} some $\forall S.C\in\mathcal{L}(w')$ has $C\notin\mathcal{L}(v)$ \textbf{then return} false \Comment{B2}
  \State \textbf{if} some automaton concept of $\mathcal{L}(w')$ propagates a concept over $S$ that is not in $\mathcal{L}(v)$ \textbf{then return} false
  \For{each ${\leq}n\,S.C\in\mathcal{L}(w')$ with $\dot\neg C\notin\mathcal{L}(v)$} \Comment{B3}
    \State $\mathit{free}\gets$ false
    \State \textbf{if} $w'$ has at least $n$ counted neighbours for $S$ and $C$ \textbf{then return} false
  \EndFor
\EndFor
\If{$\mathit{free}$}
  \State \textbf{if} every ${\geq}n\,R.C\in\mathcal{L}(v)$ with $n>1$, for which $w$ is an $R$-neighbour of $v$, has $C\in\mathcal{L}(w)$ \textbf{then return} true \Comment{B5}
\EndIf
\For{each $S$ and each ${\geq}n\,S.C\in\mathcal{L}(w')$} \Comment{B4}
  \State \textbf{if} $C\notin\mathcal{L}(v)$ and $w'$ has fewer than $n$ counted neighbours for $S$ and $C$ \textbf{then return} false
\EndFor
\State \Return true
\end{algorithmic}
\end{algorithm}

The idea is that a model is obtained by letting the predecessor $v$ of the
blocked node $w$ use a copy of $w'$ in place of $w$.  (B1) ensures that $w'$
satisfies what $v$ requires of $w$.  (B2) and (B3) ensure that $v$, as a new
neighbour of the copy through an inverse role, violates none of its universal
and at-most restrictions, and (B4) that the at-least restrictions that $w'$
satisfied through its own predecessor are satisfied by $v$ or by other
neighbours.  When $v$ counts for no at-most restriction, the test accepts at
line~13 after (B5), which checks that $w$ carries the fillers that $v$ needs
for its own at-least restrictions.  A negated at-least or at-most concept is
treated as the restriction it is equivalent to.  Candidates are found through
a hash of labels linked across nodes, and a change of a blocker's label
triggers a retest of the nodes it blocks.

The tableau procedure deviates from Konclude~v0.7.0 in three places, each after a wrong
answer or a non-terminating run.  Konclude counts only the successors of
$w'$ at line~9; the tableau procedure counts $w'$ itself when it is its own
$S$-neighbour, because the copy of $w'$ keeps the self-edge and a reflexive
role could otherwise exceed the restriction.  Konclude deletes the link to a
node that merged away; the tableau procedure keeps the link in its tables and excludes it
from the count.  And the acceptance at line~13 is suppressed when redirecting
$v$ to $w'$ would let a negated at-most restriction of $v$ collide with a
neighbour that $v$ already has.

\begin{theorem}[Lean, model]
\label{thm:blocking}
Consider the tableau search for $\mathcal{SHIQ}$ TBoxes in which a node is
blocked by a proper ancestor that passes the test of
Algorithm~\ref{alg:blocking} in Konclude's form.
\begin{enumerate}[leftmargin=1.5em,itemsep=1pt]
\item With no restriction on the order of rule applications the search has an
infinite run\\ (\lean{KLoop.kNext\_not\_acc}).
\item With the scheduler of the tableau procedure, in which a node generates successors
only when no $\forall$, Choose, $\leq$, or generating rule is pending at any
of its proper ancestors, every run terminates, and for every $\mathcal{SHIQ}$
TBox the search reports $A\sqcap\neg B$ unsatisfiable if and only if
$A\sub B$ is entailed under the OWL~2 direct semantics
(\lean{KPrio.pnext\_wellFounded}, \lean{kprio\_subsumption\_owl}).
\item If ancestors may keep pending $\leq$ merges while a deeper node
generates, termination is lost again (\lean{KPortW.kportNW\_not\_acc}).
\end{enumerate}
\end{theorem}

Subset blocking is therefore correct only with a fairness condition on the
scheduler, the one that Konclude implements through rule priorities; a
simplification of the scheduler that an agent proposed is exactly the
weaker condition of item~3.  The models take the blocker among proper
ancestors, while the procedure admits any earlier node; the correspondence
is an open obligation (Section~\ref{sec:ht-open}).  Until November the test
read only part of the blocker's universal restrictions, a defect that a
generator aimed at blocking exposed.

\subsection{Search}

A branching rule creates one alternative per operand.  When an alternative
ends in a clash, the union of the dependency sets of the clashing facts
identifies the branching points that contributed; the search returns to the
most recent of them and skips every later one
(dependency-directed backjumping~\cite{horrocks1999optimizing}).  Before the
next alternative of a disjunction is tried, the negations of the failed
operands that are class names are added, which prevents the search from
rediscovering the same clash (semantic branching restricted to atoms).

The order of rule applications is fixed by two priority queues.  Within a node, concepts are processed by the priority of their operator
(Table~\ref{tab:ht-priority}), a scheme Konclude adopted from FaCT++:
deterministic rules first, then generating rules, then most at-most
restrictions, and branching on a disjunction last.  Among the nodes with pending concepts, a class test takes the node of
smallest depth first, so when a node creates a successor all its ancestors
have empty queues; this is the condition of
Theorem~\ref{thm:blocking}.  The consistency test of an ABox compares the
priority of the pending concepts before the depth, so a deeper node can
generate while an ancestor holds a pending at-most restriction.  For this order the Lean model has an infinite run on five axioms and one
assertion (\lean{kportNW\_not\_acc}); termination on ABox inputs is
established only per completed run.

\begin{table}[t]
\centering
\caption{Processing priorities of the tableau procedure within a node; a higher number
is processed earlier.}
\label{tab:ht-priority}
\small
\begin{tabular}{@{}rl@{}}
\toprule
Priority & Concepts \\
\midrule
14 & class names, $\top$, $\bot$ \\
13 & conjunctions, unfolding of definitions, triggers, data ranges; first step of a disjunction \\
12 & universal restrictions \\
11, 10 & automaton conjunctions; the choose rule \\
9 & implications \\
8 & $\Self$, value restrictions \\
7 & nominals \\
5.5 & unqualified ${\leq}1\,R$ \\
$5+\frac{1}{2}(1-e^{-n/1000})$ & at-least restrictions ${\geq}n$; 5 for an unqualified one with $n\leq2$ \\
4 & existential restrictions; second step of a disjunction \\
$3+\frac{1}{2}e^{-n/1000}$ & other at-most restrictions ${\leq}n$ \\
1.5 & branching on a disjunction \\
\bottomrule
\end{tabular}
\end{table}

Two techniques reduce the number of branching points.  A disjunction with a
satisfied operand is discarded, and one with a single operand whose negation
is absent is applied deterministically.  A disjunction with several live
operands is not branched when it first becomes applicable: it is suspended
on a \emph{branching trigger}, a concept or role successor whose appearance
would make one of its operands relevant, and requeued with lower priority
when no such trigger exists.

The tableau procedure restores the state of an alternative in one of two ways.  With
triggered absorption it uses copy-on-write: each branching point opens an
epoch, node data are shared between epochs until written, and the
per-individual node table is stored in shared chunks of 256 entries, so that
a branch copies only the chunks it changes.  Otherwise it undoes changes from
a journal, which is cheaper and can leave facts of an abandoned alternative
behind.  KM therefore adds a condition of its own: a node that an incomplete
restore may have touched is marked as \emph{poisoned}, and a graph with a
poisoned node is never accepted as a model.  Unsatisfiability verdicts
obtained from clashes remain valid, since leftover facts carry the dependency
sets of the alternative that produced them, and satisfiability verdicts become
$\mathsf{defer}$.  Konclude's cache of unsatisfiable label sets is translated and switched
off.

\subsection{Saturation before search}
\label{sec:saturation}

Most classes of real ontologies need no search.  Before any tableau test,
Konclude runs a \emph{saturation}: a deterministic procedure with one node
per concept that applies only rules without
choice~\cite{steigmiller2014coupling,steigmiller2015payg}.

\begin{definition}[Saturation graph]
A \emph{saturation graph} has one node $n_C$ for each concept $C$ that is a
class name or the filler of an existential restriction.  Its label
$\mathcal{L}(n_C)$ is the smallest set that contains $C$ and is closed under
the rules $\sqcap$, Unfold, Impl, and $\forall$ and Aut along the links
defined next; for $\exists R.D\in\mathcal{L}(n_C)$ there is a link from $n_C$
to $n_D$ labelled $R$, and universal restrictions of $n_D$ over $\inv{R}$ and
backward triggers propagate from $n_D$ to $n_C$.  A node is \emph{clashed} if
its label contains a clash or it links to a clashed node.  It is
\emph{insufficient} if its label contains a disjunction that is not satisfied
deterministically, an at-most restriction that some link can violate, a
nominal, or a concept propagated back into a node that is shared with other
predecessors in a way the node cannot absorb, or if it links to an
insufficient node.
\end{definition}

The three outcomes for a class $A$ are used as follows.  If $n_A$ is clashed,
$A$ is unsatisfiable.  If $n_A$ is neither clashed nor insufficient, the
named classes in $\mathcal{L}(n_A)$ are exactly the subsumers of $A$, and $A$
needs no tableau test.  Otherwise $A$ goes to the tableau, which still uses
the saturation in three ways: a completion node whose label is a subset of
the label of a sufficient saturation node is not expanded further
(\emph{saturation caching}); the successors of a completion node are
initialised from the saturated label of the filler; and trigger propagation
is taken from the saturation.  Caching is valid only as long as the
completion node's label stays inside the saturated label, and every addition
to the node revalidates it.

The Lean model makes these notions precise.  A saturation graph is built
from the graph with one node seeded with $\{A\}$ by three kinds of steps:
adding to the label of a node a concept that a deterministic rule derives
from the label; creating a node with a given seed; and linking a concept
$\exists R.D$ in the label of a node $n$ to a node whose seed consists of
concepts that the label of $n$ forces on every $R$-successor in $D$.  A set
$P$ of nodes is a \emph{sufficient region} if every node of $P$ is free of
clashes; its label contains both operands of each of its conjunctions, one
operand of each of its disjunctions, and the consequent of every implication
whose triggers it contains; every existential concept of the node is linked
to a node of $P$ whose label contains the filler; and along every link
between nodes of $P$ the universal restrictions of either end are applied to
the other, a restriction over a transitive role is passed on, and the
consequents of domain axioms are present.

\begin{theorem}[Saturation; Lean, model]
Let $\mathcal{T}$ be an $\mathcal{SHI}$ TBox whose absorbed form is faithful
to it, and $G$ a saturation graph reached from the graph with one node
seeded with $\{A\}$.
\begin{enumerate}[leftmargin=1.6em,itemsep=1pt]
\item If $n$ is a node of $G$ with seed exactly $\{A\}$ and $P$ is a
sufficient region of $G$ that contains $n$, then for every named class $B$,
$A\sub B$ is entailed if and only if $B\in\mathcal{L}(n)$
(\lean{SatGraph.sufficient\_row}).
\item If $n$ is a clashed node of $G$ whose seed is contained in $\{A\}$,
then $A$ is unsatisfiable\\ (\lean{SatGraph.clashed\_row}).
\end{enumerate}
\end{theorem}

The procedure takes the nodes it marks neither clashed nor insufficient as
$P$; that its marks imply the conditions of a sufficient region is an open
obligation, covered by tests.  The hypothesis on the seed is necessary.  To
save nodes, Konclude lets a class $A$ with a single told superclass $A'$
\emph{substitute} the node of $A'$ for its own, which is exact unless $A$
triggers an implication $A\wedge X\rightarrow D$: $X$ then arrives at the
shared node, where $A$ is absent.  KM's translation tested a different set
of concepts for this exception, and v1.7.0 and v1.8.0 missed two
subsumptions of a 13-axiom ontology (Section~\ref{sec:own}); the
substituted node has another seed, so the defect lies outside the
theorem.

The saturation result is stored per pair of concept and polarity and reused
by every satisfiability test.  A node $v$ of a completion graph may take
the place of its expansion from the saturation node $n$ of a concept in its
label under three conditions, which the tableau procedure tests when it establishes the
reuse: $n$ is completed and is neither clashed nor insufficient; every
concept of $\mathcal{L}(v)$ is in $\mathcal{L}(n)$; and $v$ has no
connection to a nominal.  The reuse is recorded at $v$ and is withdrawn
when a later rule adds to $\mathcal{L}(v)$ a concept outside
$\mathcal{L}(n)$, after which $v$ is expanded by the rules.  A saturation
node whose label has an at-most restriction that its links may violate
leaves the creation of successors to the rules.  The saturation graph is fixed before the first test.  Two further caches
of Konclude are translated, both written only from completed clash-free
graphs.
The \emph{satisfiable expansion cache} records labels of nodes of
completed graphs and lets a later node with an equal label go unexpanded
when its predecessor is compatible with the critical concepts of the
entry, among them every at-most restriction whose bound is at least one
and whose role already has as many successors as the bound
(Appendix~\ref{app:details}).  The \emph{backend association cache} keeps, for each ABox
individual, the labels and neighbours established by the consistency check;
a test for a class starts from this retained base and expands an individual
only when the test touches it.

\subsection{Classification with known and possible subsumers}
\label{sec:kpset}

Classification tests far fewer pairs of classes than exist.  It maintains for every
class $A$ a set $K(A)$ of known subsumers and a set $P(A)$ of possible
subsumers, and it derives both from models, as in the classification of
HermiT and Konclude~\cite{glimm2012novel,steigmiller2016thesis}.

\begin{algorithm}[t]
\caption{Classification by known and possible subsumers.
$\mathrm{model}(C)$ runs the tableau for the concept $C$ and returns
$\mathsf{unsat}$, or a completed graph with root $\rho$, or
$\mathsf{defer}$.  Classes that are equivalent by told subsumers are
represented by one member, and $P(A)$ is uninitialised until line~10 sets
it.}
\label{alg:kpset}
\small
\begin{algorithmic}[1]
\State $K(A)\gets$ told and definitional subsumers of $A$, closed transitively, for every class $A$
\State run the saturation; \textbf{for all} $A$ with a sufficient node: $K(A)\gets$ named classes of $\mathcal{L}(n_A)$, mark $A$ done
\State \textbf{for all} $A$ with a clashed node: mark $A$ unsatisfiable and done
\For{each class $A$ not done, superclasses before subclasses in $K$}
  \State $G\gets\mathrm{model}(A)$; \textbf{if} $\mathsf{defer}$: \Return $\mathsf{defer}$
  \State \textbf{if} $G=\mathsf{unsat}$: mark $A$ unsatisfiable and done; \textbf{continue}
  \If{$G$ was completed without a non-deterministic choice}
    \State $K(A)\gets$ named classes of $\mathcal{L}(\rho)$; mark $A$ done
  \Else
    \State $K(A)\gets K(A)\cup\{B\in\mathcal{L}(\rho)\mid B$ has an empty dependency set$\}$
    \State $P(A)\gets\{B\in\mathcal{L}(\rho)\mid B$ named$\}\setminus K(A)$
  \EndIf
  \State \textbf{for all} nodes $u$ of $G$ and classes $A'\in\mathcal{L}(u)$ not done:
     $P(A')\gets P(A')\cap\mathcal{L}(u)$ if $P(A')$ is initialised
\EndFor
\State prune: remove $B$ from $P(A)$ if some $B'\in K(B)$ is in neither $K(A)$ nor $P(A)$
\For{each class $A$ not done and each $B\in P(A)$, most general $B$ first}
  \State \textbf{if} $B\in K(A)$ by transitivity through a newly known subsumer: \textbf{continue}
  \State $G\gets\mathrm{model}(A\sqcap\neg B)$; \textbf{if} $\mathsf{defer}$: \Return $\mathsf{defer}$
  \State \textbf{if} $G=\mathsf{unsat}$: add $B$ and $K(B)$ to $K(A)$
  \State \textbf{else}: $P(A)\gets P(A)\cap\mathcal{L}(\rho)$
\EndFor
\State \Return $K$
\end{algorithmic}
\end{algorithm}

Algorithm~\ref{alg:kpset} rests on two observations.  A class that is absent
from the label of the root of a model of $A$ is not a subsumer of $A$, so one
model bounds the candidates.  A concept that the tableau added to the root
without depending on any choice holds in every model, so it is a subsumer
without a test.  Line~12 uses every node of a model as a witness for all the
classes in its label.  The number of tableau tests is then close to the number of classes rather
than of class pairs.

The algorithm maintains the invariant
$K(A)\subseteq\mathrm{Sub}(A)\subseteq K(A)\cup P(A)$ for every class that is
not done, where $\mathrm{Sub}(A)$ is the set of entailed named subsumers,
and $K(A)=\mathrm{Sub}(A)$ for every class that is done.  The Lean model
covers the following core of it.

\begin{theorem}[Classification; Lean, model]
Let $\mathrm{model}$ be the search of Theorem~\ref{thm:nominals} on an
ontology of its fragment, and let $\mathit{Ref}$ be a set of pairs of classes
$(C,B)$ such that $C\sub B$ is not entailed.  For a class $A$, call the
following the \emph{answer} for $A$: $A$ is unsatisfiable if the test of
$A$ closes; otherwise, for a complete clash-free graph $G$ of the test with
root $\rho$, a named class $B$ is a subsumer of $A$ exactly when $B$ is a
told subsumer of $A$, or $B\in\mathcal{L}(\rho)$, $(A,B)\notin\mathit{Ref}$,
and the test of $A\sqcap\neg B$ closes.  Then every class has an answer,
$A$ is unsatisfiable exactly when its answer says so, and for a satisfiable
$A$ the subsumers of the answer are exactly the entailed named subsumers
(\lean{ranswer\_exact}, \lean{rkanswer\_exact}, \lean{rkanswer\_exists}).
Every node $u$ of a complete clash-free graph of any test refutes $C\sub B$
for $C\in\mathcal{L}(u)$ and $B\notin\mathcal{L}(u)$, so the pairs obtained
from other tests form such a set $\mathit{Ref}$ (\lean{refuted\_sound}).
\end{theorem}

Three steps of Algorithm~\ref{alg:kpset} lie outside this theorem.  Line~2
is exact under the conditions of the saturation theorem, which is proved
for $\mathcal{SHI}$, and under the open obligation named there.  Lines~8
and~10 accept a class in the root label with an empty dependency set
without a test; this is sound when every concept with an empty dependency
set was derived by deterministic rules from the tested concept, a property
of the dependency tracking that is tested.  And line~8 marks a class done
when its graph was completed without a choice, which rests on the same
property: every class absent from the root is refuted by the model, and
every class present was derived deterministically.

Konclude also refutes candidate subsumers by a \emph{pseudo-model} test that
compares the root labels of two cached
models~\cite{haarslev2001pseudo}.  The tableau procedure contains it and does not use it
to refute, because it produced a false refutation on one ORE ontology.

\subsection{Nominals and the new-nominal step}
\label{sec:nn}

With nominals, inverse roles, and number restrictions together, a nominal
node $v$ with ${\leq}n\,R.C$ can acquire arbitrarily many blockable
$R$-neighbours that reach it from elsewhere in the graph, and blocking is
unsound for them.  The new-nominal rule of Horrocks and
Sattler~\cite{horrocks2007shoiq} guesses how many such neighbours exist and
makes them nominal nodes.  Konclude implements it lazily with a fixed set of
$n$ distinct fresh nominals per restriction.  KM's translation of this rule exempted the root node of a class test from
conversion, following a code comment that misdescribed the C++ behaviour,
and gave two wrong answers on generated ontologies; the exemption is
removed.  The Lean theorems are about the following formulation, for which
termination could be proved; its correspondence with the Rust code is an
open obligation.

\begin{definition}[Restricted new-nominal step]
Let $v$ be a nominal node of level $\ell$ with ${\leq}n\,R.C\in\mathcal{L}(v)$,
where initial nominal nodes have level 0.  A \emph{side candidate} is a
blockable $R$-neighbour $y$ of $v$ with $C\in\mathcal{L}(y)$ whose connecting
edge was not created by $v$.  For the first side candidate $y$ the step
branches over (a) merging $y$ into each nominal $R$-neighbour $z$ of $v$ with
$C\in\mathcal{L}(z)$ and level at most $\ell+1$, and (b) converting $y$ into a
new nominal node of level $\ell+1$ that is $\not\doteq$ to every such $z$.
While $v$ has a side candidate, the $\leq$ rule is not applied at $v$.
\end{definition}

Because $n+1$ new nominals at $v$ are pairwise distinct and all carry $C$, the
$\leq$ rule clashes, so no budget of nominals per restriction is needed; the
levels bound the nesting.

\begin{theorem}[Nominals; Lean, model]
\label{thm:nominals}
\sloppy
For ontologies in $\mathcal{SHOIQ}$ with $\Self$ and an ABox in the clause
form that the Lean development admits, the search with the restricted
new-nominal step terminates from the initial graph that consists of the
named individuals with their assertions and the root of the test, and its
answers for consistency, subsumption, and classification equal entailment
under the OWL~2 direct semantics (\lean{NLevel.rnextC\_acc\_init},
\lean{NRExact.owl\_rport\_exact\_full}, \lean{owl\_r\_classify}).  The same
holds with regular role chains encoded by automaton concepts
(\lean{RChain.owl\_rchain\_exact}), with disjoint, asymmetric, and
irreflexive roles (\lean{RDisj.owl\_rdisj\_exact}), and with Konclude's
optimised blocking for nominals, provided that a node is never blocked by its
own predecessor through the conditions on the connecting edge alone
(\lean{KPortNE.owl\_kportN\_exact}).  Each extension has its own admitted
fragment, stated as a hypothesis of its theorem (\lean{ChFrag} for chains).
\end{theorem}

A faster variant with one decision per pair of nominal and restriction,
carried across merges, loses completeness (\lean{NStrat}) and was not
released.

\subsection{Open proof obligations}
\label{sec:ht-open}

The theorems of this section are about Lean models of the tableau procedure's search.
Seven refinement obligations connect the models to the Rust code, and none
is proved: that each rule application of the tableau procedure is a finite sequence of
model steps; that a graph the tableau procedure reports as complete admits no further
step; that its blocking flags satisfy Definition~\ref{def:blocking}; that
backjumping and semantic branching prune only closed subtrees; that
saturation, its node sharing, and the caches correspond to model derivations;
that absorption is faithful to the source TBox; and that the classifier
publishes only tested or known subsumers.  The two wrong answers that the
comparison of December 2026 found in KM lie in the fifth obligation.  A
checker for the second obligation that counts cached neighbours as edges
would have caught one of them and is not implemented.

\section{Choosing and combining procedures}
\label{sec:routing}

For each input KM decides which procedures to run, in what order, and with
what budgets, a \emph{route}.  This section describes the policy that
replaced the fitted one of Section~\ref{sec:fitting} and the conditions
that make each decision safe.

\subsection{Decision classes}

Every condition that influences a route belongs to one of three classes.

A \emph{semantic} condition (class S) is a syntactic test on the source that
implies a semantic property, and the route is correct because of that
property; each such test is a theorem with a proof, on paper or in Lean.  A
\emph{construct} condition (class C) is the presence or absence of a language
construct, such as inverse roles or number restrictions; it selects among
procedures that are all exact on the input, so it affects cost only.  A
\emph{resource} condition (class R) compares one size measure of the input
with one threshold, the decision is monotone in that measure, and it too
affects cost only.

The more than twenty fitted conditions of v1.5.3 (bands, conjunctions of
thresholds, equalities on counts) were removed.  A condition of class C or R
must admit at least 0.5\% of the development pool, nine ontologies, with
its threshold fixed on one half of the pool and evaluated on the other.  A
wrong choice of class C or R costs time and never correctness, which rests
on class S alone.

\subsection{Semantic conditions}

\begin{proposition}[Positive ABox separation]
\label{prop:abox}
Let $\Onto=\mathcal{T}\cup\mathcal{A}$, where $\mathcal{A}$ is a nonempty set
of positive class, object property, and data property assertions, and every
axiom of $\mathcal{T}$ is a class inclusion or equivalence; an inclusion,
chain inclusion, equivalence, or inverse declaration of object properties; a
declaration that an object property is transitive, symmetric, reflexive,
functional, or inverse functional; a domain or range axiom of an object
property; or an inclusion, equivalence, or domain axiom of data properties.
Let every class expression in $\Onto$ be built from class names and $\top$
by $\sqcap$, $\sqcup$, $\exists r.C$, and $\forall r.C$ over named roles and
their inverses.  In particular $\Onto$ contains no $\bot$, bottom role,
complement, disjointness, irreflexivity, asymmetry, cardinality restriction,
nominal, has-value restriction, $\Self$, equality or inequality assertion,
negative assertion, universal role, data range, functional data property,
key, or rule.  Then $\Onto$ is consistent, and for all named classes $A,B$:
$\Onto\models A\sub B$ if and only if $\mathcal{T}\models A\sub B$.
\end{proposition}

\begin{proof}
Let $\mathcal{J}$ be the interpretation with one object $e$ in which every
class name is $\{e\}$, every object property is $\{(e,e)\}$, every individual
is $e$, and every data property relates $e$ to all literals that occur in
data property assertions.  By induction over its structure, every admitted
class expression is interpreted as $\{e\}$, so every class axiom holds.  The
relation $\{(e,e)\}$ is transitive, symmetric, reflexive, functional, and
closed under inverse and composition, so every admitted property axiom
holds, and every assertion holds by construction.  Hence $\Onto$ is
consistent.  If $\mathcal{T}\not\models A\sub B$, take a model $\I$ of
$\mathcal{T}$ with an element $d\in A^\I\setminus B^\I$, and let $\I'$ be
the disjoint union of $\I$ and $\mathcal{J}$ with individuals interpreted in
$\mathcal{J}$.  No role edge of $\I'$ connects the two components, so the
extension of every admitted class expression in $\I'$ is the union of its
extensions in $\I$ and $\mathcal{J}$, and each admitted property axiom holds
in $\I'$ because it holds in both components and its condition concerns
edges within one component.  Hence $\I'$ is a model of
$\mathcal{T}\cup\mathcal{A}$ with $d\in A^{\I'}\setminus B^{\I'}$.  The
converse direction is monotonicity of entailment.
\end{proof}

The test is a whitelist over the kinds of axioms.  When it succeeds, KM
classifies the TBox alone, which on two ORE ontologies turns a timeout into
an answer in under two seconds.

Two further certificates concern number restrictions beside an ABox.  Call two
roles \emph{dependent} when one RBox axiom mentions both, and call a role
\emph{constrained} if it occurs under an inverse, has a declared inverse,
is non-simple, is the universal or the empty role, or has a domain or range
axiom with a complex class.  The \emph{number-role separation} certificate
applies to a source without imports, rules, data ranges, and the universal
role in which both object number restrictions and inverse roles occur.  It
holds when no role that is reachable from a role of a number restriction
through the dependency relation is constrained.  Then no number restriction
can count a neighbour that reaches a node through an inverse role, and the
new-nominal step of Section~\ref{sec:nn} cannot become applicable.  The
\emph{inverse-cardinality separation} certificate adds two conditions on
the ABox: no role reachable from the role of a negative assertion is
non-simple, and no role reachable from the role of a positive assertion
occurs in a role chain other than a transitivity axiom.  Both are computed on the
source and checked again on the normalised input, and a failed check sends
the input to the nominal mode of the consequence-based engine.  Three
certificates reduce an ABox to the TBox.  If the ABox consists of positive
assertions of class names and object roles, no concept and no negative RBox
axiom of the TBox can read the asserted role edges, and the TBox cannot
derive an equality, then the conjunction of the asserted classes of each
individual is given a fresh probe class; the taxonomy is that of the TBox,
and the ontology is consistent exactly when every probe class is
satisfiable.  If every individual has exactly one assertion, of a class name, and the
ontology has no nominal, no universal role, no data property, no rule, and
no import, the models of the TBox are closed under disjoint unions, the
taxonomy is that of the TBox, and the ontology is consistent exactly when
no asserted class is unsatisfiable.  If every assertion has the form
$(\exists R.C)(a)$ for one role $R$ that occurs in no TBox concept, the same
holds with the fillers $C$ in place of the asserted classes.  An earlier condition of this kind ignored nominals in domain and range
axioms and missed a subsumption (Section~\ref{sec:own}).

\subsection{Route policy}
\label{sec:policy}

The automatic policy is an ordered list of eleven rules; the first rule that
matches selects the route (Table~\ref{tab:policy}).  KM has 38 named routes,
which can each be forced for experiments; the policy selects among seven of
them, and a forced route that drops part of the input publishes nothing.

\begin{table}[t]
\centering
\caption{The route policy of v1.9.2 in order of evaluation.  S marks a
semantic condition or certificate and C a construct condition.  ``CB'' is the consequence-based engine and ``tableau'' the tableau procedure.  The
conditions refer to a partition of the inputs without rules, tested in this
order: D, one class assertion per individual, inequality axioms, data
ranges, and no other ABox axiom; P, an ABox for which positive ABox
separation holds; N, any other input with an ABox or a nominal.}
\label{tab:policy}
\small
\begin{tabularx}{\textwidth}{@{}rXlX@{}}
\toprule
 & Condition & & Route \\
\midrule
1 & rules occur and the frontend rewrote every one into an inclusion guarded by nominals & S & CB in nominal mode \\
2 & DL-safe rules occur & S & rule route (Section~\ref{sec:rules}) \\
3 & N; the certificate of inert role edges or of existential witnesses holds & S & default portfolio on the TBox with probe classes \\
4 & N; inverse-cardinality separation & S & tableau with the typed ABox; on deferral CB in nominal mode \\
5 & N; number-role separation & S & tableau on the TBox with proxies and CB in nominal mode; first complete answer \\
6 & D, or N with an ABox of class assertions, object property assertions, and inequalities only, without role chains, $\Self$, and the universal role & C & tableau and CB in nominal mode, combined as in the default portfolio \\
7 & N; the certificate of atomic class assertions holds & S & default portfolio on the TBox \\
8 & N & S & tableau and CB in nominal mode, combined as in the default portfolio \\
9 & no ABox, nominals, or rules; source in the language of Section~\ref{sec:el} & S & \EL{} procedure; on deferral the default portfolio \\
10 & P and \EL{} source & S & \EL{} procedure on the TBox; on deferral the default portfolio \\
11 & otherwise & & default portfolio \\
\bottomrule
\end{tabularx}
\end{table}

\subsection{Default portfolio}

\begin{figure}[t]
\centering
\begin{tikzpicture}[
  font=\small,
  q/.style={draw=blue!55!black, fill=blue!7, rounded corners=7pt, align=center,
    inner sep=4pt, text width=3.3cm, minimum height=1.15cm},
  st/.style={draw=black!60, fill=black!3, rounded corners=2pt, align=center,
    inner sep=4pt, text width=3.5cm, minimum height=1.15cm},
  ok/.style={draw=green!45!black, fill=green!10, rounded corners=9pt, align=center,
    inner sep=4pt, text width=3.3cm, minimum height=0.9cm},
  no/.style={draw=red!50!black, fill=red!7, rounded corners=9pt, align=center,
    inner sep=4pt, text width=3.3cm, minimum height=0.9cm},
  arr/.style={-{Stealth[length=2.2mm]}, thick, black!70},
  lab/.style={font=\footnotesize\itshape, inner sep=1.5pt, text=black!75},
  hdr/.style={font=\footnotesize\bfseries, text=black!60}]
\node[hdr] at (0,1.15) {Question};
\node[hdr] at (4.9,1.15) {How the arms start};
\node[hdr] at (9.8,1.15) {Answer};
\node[q]  (q1) at (0,0)    {Is the residual of the \EL{} certificate small?};
\node[st] (el) at (4.9,0)  {\EL{} procedure with model check};
\node[ok] (pub) at (9.8,0) {publish};
\node[q]  (q2) at (0,-2.0) {Is the tableau answer accepted on arrival?};
\node[st] (alone) at (4.9,-2.0) {tableau procedure alone for at most 180~s, then the engine};
\node[q]  (q3) at (0,-4.0) {Projection, or a typed ABox with ${\geq}\,$100,000 class expressions?};
\node[st] (seq) at (4.9,-4.0) {tableau procedure to its end, then the engine};
\node[st] (par) at (4.9,-6.0) {tableau procedure and consequence-based engine in parallel (common case)};
\node[draw=black!60, fill=yellow!8, rounded corners=2pt, align=flush left, inner sep=5pt,
  text width=3.3cm, minimum height=5.3cm] (rule) at (9.8,-4.0)
  {\textbf{Publication rule}\\[2pt] the engine's answer when the engine finishes;\\[2pt] otherwise the tableau answer when the engine fails, exhausts its memory, or is still running at the tableau budget};
\node[no] (def) at (9.8,-7.6) {all arms defer: second route, or no answer};
\draw[arr] (q1) -- node[lab, above]{yes} (el);
\draw[arr] (el) -- node[lab, above]{passes} (pub);
\draw[arr] (el.south) -- ++(0,-0.45) -| node[lab, pos=0.3, below]{fails} ($(q2.north east)+(-0.5,0)$);
\draw[arr] (q1) -- node[lab, left]{no} (q2);
\draw[arr] (q2) -- node[lab, above]{yes} (alone);
\draw[arr] (q2) -- node[lab, left]{no} (q3);
\draw[arr] (q3) -- node[lab, above]{yes} (seq);
\draw[arr] (q3.south) |- node[lab, pos=0.3, left]{no} (par.west);
\draw[arr] (alone) -- (alone -| rule.west);
\draw[arr] (seq) -- (seq -| rule.west);
\draw[arr] (par) -- (par -| rule.west);
\draw[arr] (rule) -- node[lab, right]{an arm answers} (pub);
\draw[arr] (rule) -- (def);
\end{tikzpicture}
\caption{The default portfolio of Section~\ref{sec:routing}.  Every arm
answers completely or defers, so the publication rule fixes only which
process is waited for; when both arms answer, the published answer is the
same.}
\label{fig:portfolio}
\end{figure}
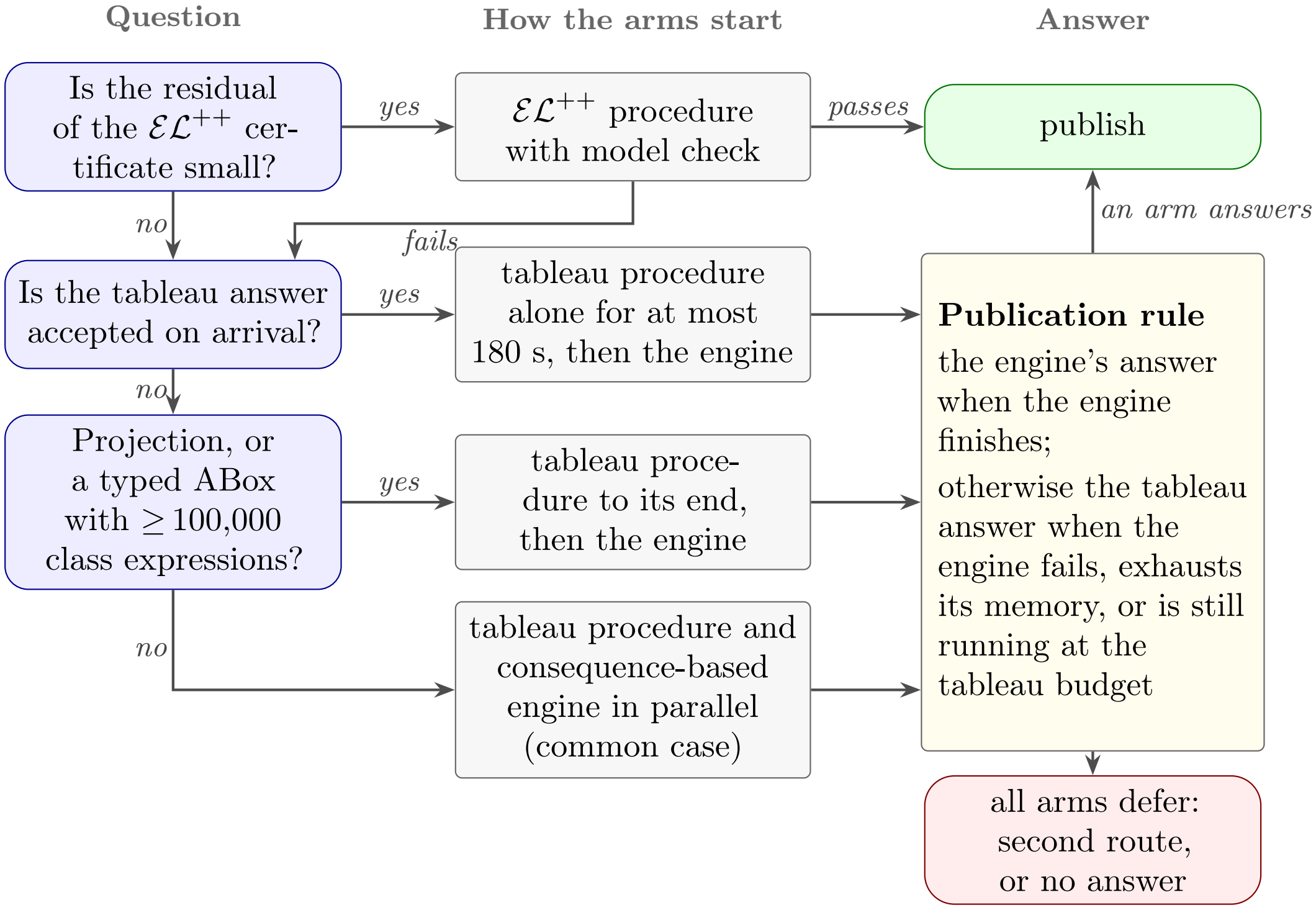

The default portfolio combines three procedures under the contract of
Section~\ref{sec:contract}; Figure~\ref{fig:portfolio} shows its decisions.

  When the residual of Section~\ref{sec:el-cert} is small, the \EL{}
procedure with model check runs first.  Otherwise the tableau procedure and
the consequence-based engine start in one of three ways.  In the common
case both run in parallel.  When the tableau answer would be accepted on
arrival (complete input under trigger absorption, answers marked complete,
or a proxy certificate), the tableau procedure runs alone for at most 180~s
before the engine starts.  For projections and typed ABoxes with at least
100,000 class expressions the tableau procedure runs to its end first, so
that the two process trees never coexist.  A fixed rule, not arrival time,
picks the published answer: the engine's whenever it finishes, the tableau
answer only when the engine fails, exhausts its memory, or outlasts the
tableau budget.  Rule~5 of Table~\ref{tab:policy} instead publishes the
first complete answer.  Since both arms are exact, the published triple is
the same either way; a deferring process is ignored.  When the policy selected a single procedure and it defers, a second route
follows: the engine in nominal mode for inputs N and D of
Table~\ref{tab:policy}, otherwise the default portfolio.

Resource conditions only govern execution: small inputs run inside the
supervisor, the engine uses 1, 8, or 16 threads by input size, a watchdog
enforces the memory limit on the whole process tree, and the engine has a
cap of 18~GiB and 190~s per attempt before the single-thread retry.

\subsection{Rewrites before the frontend}

Source-level rewrites run before clausification when their conditions
hold.  Each either preserves the answer by a stated argument or is undone
when the worker that reads its output defers.

DL-safe rules are grounded, with object variables over the named individuals
and data variables over a finite set of values (Section~\ref{sec:rules}),
when a rule with data variables has at most 100,000 ground tuples; a rule
above this limit makes the worker defer.  A number
restriction with a bound of 128 or more is kept symbolic for the tableau procedure, whose rules count neighbours, and is expanded into clauses only for
the consequence-based engine.  Flat terminologies are read by the readers of Section~\ref{sec:el-opt},
which state their own conditions.
Terminologies that consist largely of axioms $A\sub\neg\exists r.B$ are
rewritten into disjointness of $B$ with a fresh name for
$\exists\inv{r}.A$, which is an equivalent axiom.

The \emph{ABox quotient} replaces a large ABox $\mathcal{A}$ by a smaller
ABox $\mathcal{Q}$ for a TBox $\mathcal{T}$ without nominals, universal role,
keys, and rules.  It is attempted for a source of at least 4,000,000 bytes
with at least 10,000 assertions and no import or negative property
assertion, and used when it halves the number of assertions.  For such a TBox the models are closed under disjoint
unions, so the taxonomy of a consistent $\mathcal{T}\cup\mathcal{A}$ equals
the taxonomy of $\mathcal{T}$ (proved in Lean), and what remains is the
consistency of $\mathcal{T}\cup\mathcal{A}$.  The quotient is built by three transformations so that consistency of
$\mathcal{T}\cup\mathcal{Q}$ implies that of $\mathcal{T}\cup\mathcal{A}$.  Of the connected
components of the ABox graph that are equal up to a renaming of individuals,
and of string values that no data range of the ontology distinguishes, one
representative is kept; this step preserves consistency in both directions.
Individuals with the same asserted classes and the same values of counted
data properties are merged; since OWL has no unique-name assumption, a model
of the merged ABox is a model of the original when each individual is
interpreted as its representative.  Third, let $p$ be a data property such that neither $p$ nor any property
above it is functional, occurs in an at-most or exact number restriction,
or is disjoint with another property.  Of the values of $p$ at one
individual that no data range of the ontology distinguishes from one
another, one is kept: adding an edge to a value that is in the same data
ranges as a present value preserves every axiom of $\mathcal{T}$, so a
model of the thinned ABox extends to a model of the complete one.  If the
pipeline finds $\mathcal{T}\cup\mathcal{Q}$ consistent, KM publishes its
taxonomy.  If it finds $\mathcal{T}\cup\mathcal{Q}$ inconsistent and every
assertion of $\mathcal{Q}$ is an assertion of $\mathcal{A}$, the source is
inconsistent by monotonicity and KM reports that.  In every other case of
an inconsistent quotient, and when the pipeline defers, nothing is
concluded, because merging can introduce an inconsistency, and the
unchanged ontology is classified.  A TBox with nominals is admitted in a
restricted form: only the merging step is applied, with the individuals of
the nominals fixed, and since every model of $\mathcal{T}\cup\mathcal{Q}$
yields a model of $\mathcal{T}\cup\mathcal{A}$ with the same class
extensions, the taxonomy of $\mathcal{T}\cup\mathcal{A}$ lies between
those of $\mathcal{T}$ and of $\mathcal{T}\cup\mathcal{Q}$; KM classifies
both and publishes when they are equal.

\subsection{Rules}
\label{sec:rules}

KM accepts DL-safe SWRL rules: Horn rules whose atoms are class atoms with
a class expression, object property atoms with a named role or its inverse,
equality and inequality atoms between individuals, data property atoms,
data range atoms, and the built-in atoms \texttt{equal},
\texttt{notEqual}, \texttt{lessThan}, \texttt{lessThanOrEqual},
\texttt{greaterThan}, and \texttt{greaterThanOrEqual} with two arguments,
\texttt{subtract} with three, and \texttt{add} with three or more, the
first argument of the last two being the result; a rule with another
built-in is not encoded.  Object variables range over the named individuals and data
variables over all data values.  A head has no data variable and no
built-in.  KM treats a rule with data variables in one of two ways.  A
variable that occurs in one data property atom $p(t,v)$ and otherwise only
in data range atoms $D_1(v),\ldots,D_n(v)$ is eliminated: the atoms are
replaced by a class atom for
$\exists p.(D_1\sqcap\cdots\sqcap D_n)$ at $t$.  Any other rule is
grounded over a finite set of values, the literals of the ontology that
have an exact representation, when restricting the data properties to this
set preserves the models of the ontology; a built-in with all arguments
bound is evaluated, an arithmetic built-in with an unbound first argument
binds it, and a rule with a tuple that stays undetermined or with more
tuples than a limit is deferred as a whole.  A key axiom is rewritten into a
DL-safe rule that derives the equality of two named individuals with equal
key values; keys over data properties are refused.  A rule worker
decides consistency of the ABox with the rules by a clausal tableau in which
the named individuals are the only instances of object variables.  If the
ontology contains neither a nominal nor the universal role, the taxonomy is
then that of the TBox: a rule concludes facts about named individuals only,
and the disjoint-union argument of Proposition~\ref{prop:abox} applies.  A
nominal lets a rule conclusion reach a class query.  For example, the ontology
\[
A\sub\{b,c\},\quad D(c),\quad t(b,b),\quad \exists t.\top\sub\exists s.\{c\},\quad v(c,4),\quad
s(x,y)\wedge v(y,n)\wedge n\geq 0\rightarrow D(x)
\]
entails $A\sub D$: the domain axiom of $t$ gives $s(b,c)$, the rule gives
$D(b)$, and every instance of $A$ is $b$ or $c$.  For such inputs the rule worker classifies as well.

\subsection{Checks before an answer is published}

Three checks sit between a worker's answer and the output.  The count of
unencoded axioms and clauses relevant to the worker must be zero.  If a Lean
checker exists for the kind of evidence that the worker produced and checking
is enabled, the checker must accept it (Section~\ref{sec:cert}).  And a
\emph{coverage guard} requires that an answer given as rows contains a row
for every declared class.  Without it, a class that a worker lost is indistinguishable from a class
without named superclasses; one generated ontology produced exactly this in
about half of the runs, because the faulty worker raced a correct one.  The
guard only removes answers, so it preserves exactness; it does not yet cover
the pair lists of the tableau procedure.

\section{Reasoning services beyond classification}
\label{sec:services}

A reasoner that is used through Prot\'eg\'e or the OWL API must answer more
than classification: types of individuals, property values, explanations,
and updates after an edit.  KM reduces queries about individuals and properties to classification of
an extended ontology, with faster paths that fall back on that reduction.

\subsection{Queries about individuals and properties}

\begin{proposition}[Probe classes]
\label{prop:probe}
Let $\Onto$ be consistent, let $a,b$ be individuals and $C$ a named class of
$\Onto$, and let $\Onto'=\Onto\cup\{P_a\equiv\{a\},\ P_b\equiv\{b\}\}$ with
fresh class names $P_a,P_b$.  Then $\Onto'$ entails the same axioms over the
signature of $\Onto$ as $\Onto$; $\Onto\models C(a)$ if and only if
$\Onto'\models P_a\sub C$; and $\Onto\models a\approx b$ if and only if
$\Onto'\models P_a\sub P_b$.
\end{proposition}

\begin{proof}
Every model of $\Onto$ extends uniquely to a model of $\Onto'$ by
$P_a^\I=\{a^\I\}$, and every model of $\Onto'$ is a model of $\Onto$.  In
such a model $P_a^\I\subseteq C^\I$ if and only if $a^\I\in C^\I$, and
$P_a^\I\subseteq P_b^\I$ if and only if $a^\I=b^\I$.
\end{proof}

Realisation adds one probe class per named individual, classifies once with
the automatic route, reads types and equalities off the rows of the probe
classes, and removes those rows.  The types of an individual $a$ are the
named classes $C$ other than $\top$ with $\Onto\models C(a)$; the direct
types are those $C$ for which no entailed type $D$ of $a$ has
$\Onto\models D\sub C$ and $\Onto\not\models C\sub D$, so that all
members of a minimal class of equivalent types are listed.  The same device answers the other queries
of the OWL API: property values $r(a,b)$ through a probe
$P\equiv\exists r.\{b\}$, inequality through the unsatisfiability of
$P_a\sqcap P_b$, and an arbitrary class expression through a fresh
name defined by it.  For the hierarchy of object properties KM adds one fresh
class $B$ and for every named object property $r$ a class
$P_r\equiv\exists r.B$.  Since a model can interpret $B$ as any set, a pair
$(x,y)\in r^\I\setminus s^\I$ gives a model with $B^\I=\{y\}$ and
$x\in P_r^\I\setminus P_s^\I$, and conversely; so $r\sub s$ is entailed
exactly when $P_r\sub P_s$ is, $r$ is empty exactly when $P_r$ is
unsatisfiable, and a named class $C$ is a domain of $r$ exactly when
$P_r\sub C$.  Classes $P_{\inv{r}}\equiv\exists\inv{r}.B$ give ranges and the
subsumptions between a property and an inverse; for sources without inverse
roles and similar constructs they are replaced by a cheaper second
classification.
The plugin also answers entailment of assertions with anonymous
individuals that form a forest, by rolling each tree up into a class
expression, so that $\{r(a,x),C(x)\}$ becomes $(\exists r.C)(a)$; it
refuses other such queries.  The reductions for data property assertions and for
subsumption between class expressions are proved in Lean against the OWL~2
semantics, for every datatype map (\lean{data\_assertion\_iff},
\lean{subclass\_iff\_fresh\_type}).  Realisation thereby falls under the existing theorems, at the cost of
nominals in the extended ontology.

Probes are the exact fallback.  Three faster paths decide most queries about
individuals before any probe runs.  First, when the consistency check of the
tableau procedure finishes without a non-deterministic choice, every label and
every merge of its completion graph was derived by deterministic rules from
the ontology, so $C(a)$ is entailed exactly when $C$ is in the label of $a$,
and $a\approx b$ exactly when the two nodes were merged.  Second, for
property values a model gives an upper bound and a Horn closure a lower
bound.  A triple $r(a,b)$ that is absent from a checked model of the ontology
is not entailed.  The lower bound is the least set of facts that contains the
assertions, the types and equalities already established, and the
subsumptions of the taxonomy that mention an individual, and is closed under
the Horn clauses with one head atom and no function term and under the RBox;
every fact of this closure is entailed.  A triple that is in the model and
outside the closure is \emph{residual} and is decided by a probe.  When the model omits its anonymous part, a role chain or transitive role
can connect two individuals through an anonymous element, so for such roles
KM adds all pairs of individuals in one connected component to the
candidates.  Third, the inequality $a\not\approx b$ is entailed exactly when
$\Onto\cup\{a\approx b\}$ is inconsistent.  KM identifies the two
individuals in the Horn closure and saturates; a contradiction proves the
inequality, since every fact of the closure holds in every model.
Otherwise it identifies them in the exported model, closes the quotient
under functional roles, keys, and the Horn clauses, and tests every clause
of the ontology on it; a quotient that satisfies them all is a model in
which $a$ and $b$ denote one element and refutes the inequality.  The
remaining pairs go to probes.

KM can also export a finite representation of a model of a consistent
ontology.  The export is the canonical interpretation of Section~\ref{sec:el-cert}, the
completion graph of the tableau procedure, or the unit facts of a Horn
saturation.  A completion graph with a blocked node represents the model
obtained by unravelling, which can be infinite, and identifying a blocked
node with its blocker does not yield a model in general; such an export
counts as a model only when the evaluator below accepts the finite
structure.  The exporter evaluates
every axiom of the source in the structure it is about to write, with class
expressions evaluated as sets of elements, and the export has one of five
outcomes.  A structure that satisfies every axiom is written and marked as
checked.  A structure that the evaluator cannot judge, because the ontology
has data values, keys, rules, or anonymous individuals, or because a blocked
node stands for an infinite unravelling, is written and marked as unchecked
with the reason.  A structure that violates an axiom is never written; KM then runs a finite
model search, whose model is checked and written, marked as partial if it
separates fewer class pairs, and otherwise the export is declined with an
error status.  These checks were added after the export defect of v1.9.0
(Section~\ref{sec:own}).

The finite model search is a procedure of its own.  For a domain of
$k$ elements it grounds every axiom over the domain into propositional
clauses, with one variable per class and element and per role and pair of
elements, and adds for each class $C$ that the first structure populated a
clause that $C$ has an instance, and for each class $D$ that the first
structure separated from $C$ a clause that some instance of $C$ is outside
$D$.  A SAT solver decides the clause set for $k=1,\ldots,32$ in turn, and a
satisfying assignment is a model, which the evaluator checks again.  The budget is 5~s by default; late in the budget a second stage drops
separations to find a partial model.  A search that ends without a model leaves the question of a finite model
open, since some ontologies separate two classes only in
infinite models: with $\Fun(r)$, $A\sub\exists r.B$,
$B\sub\exists\inv{r}.C$, and $C\sub B$, every finite model has
$B^\I\subseteq C^\I$.

\subsection{Explanations}

A \emph{justification} for an entailment $\Onto\models\alpha$ is a subset
$J\subseteq\Onto$ with $J\models\alpha$ such that no proper subset of $J$
entails $\alpha$~\cite{kalyanpur2007debugging,horridge2011justification}.
KM computes justifications for subsumption between named classes, for
unsatisfiability of a named class, and for inconsistency, with the reasoner
as a black box (Algorithm~\ref{alg:just}).

\begin{algorithm}[t]
\caption{One justification by deletion.  $\mathrm{entails}(S,\alpha)$
classifies the axiom set $S$ with the automatic route; a deferral aborts the
computation.}
\label{alg:just}
\small
\begin{algorithmic}[1]
\Require axioms $\Onto$ with $\mathrm{entails}(\Onto,\alpha)$
\State $J\gets\Onto$
\If{$|J|\leq 32$}
  \For{each axiom $\beta\in J$} \Comment{one-axiom deletion}
    \State \textbf{if} $\mathrm{entails}(J\setminus\{\beta\},\alpha)$ \textbf{then} $J\gets J\setminus\{\beta\}$
  \EndFor
\Else \Comment{delta debugging~\cite{zeller2002simplifying}}
    \State $k\gets 2$
  \Loop
    \State \textbf{if} $J=\emptyset$ \textbf{then} \textbf{break}
    \State split $J$ into non-empty chunks $J_1,\ldots,J_m$ of $\lceil|J|/k\rceil$ axioms, the last possibly smaller
    \If{$\mathrm{entails}(J\setminus J_i,\alpha)$ for some $i$}
       $J\gets J\setminus J_i$; $k\gets\max(k-1,2)$
    \ElsIf{$k\geq|J|$} \textbf{break}
    \Else\ $k\gets\min(2k,|J|)$
    \EndIf
  \EndLoop
\EndIf
\State \textbf{assert} $\mathrm{entails}(J,\alpha)$ by a new classification; \Return $J$
\end{algorithmic}
\end{algorithm}

Both branches end only when no single axiom can be removed, and by
monotonicity such a set has no proper entailing subset.  A deferral, an
unencoded axiom, or a worker error aborts the computation and is never read
as a failed entailment.  Declarations and annotations stay in every
candidate; only logical axioms are removed.  Further justifications are enumerated by Reiter's
hitting-set tree~\cite{reiter1987diagnosis}: for each axiom of a
justification found, the search is repeated on the source without it and
without the axioms removed on the path to it.  Each entailing candidate is minimised and classified again before it is
published.  The service is bounded in axioms (256), source size (8~MiB),
justifications (one by default), and classifications; a reached bound is
reported as an incomplete enumeration.  Each subset is classified by
whatever route the policy selects for it, which is exact by the contract of
Section~\ref{sec:contract}.

\subsection{Incremental classification}

An editing session classifies a sequence of ontologies that differ in a few
axioms.  KM has two interfaces for this, with different retained state.

The source-level session is the interface of the Prot\'eg\'e plugin.  Each
transaction supplies the complete new source.  The session keeps the
previous source, the published rows, a locality index of the axioms, and the
justifications of earlier entailments.  It computes the set of changed
axioms and proceeds in five steps.  A source equal to one of the retained
revisions gets the answer of that revision.  For an inconsistent revision
the session keeps a checked set of axioms that is inconsistent, and a new
source that contains this set is inconsistent.  Then the session tries
deletion reuse against the retained revisions that contain the new source,
and if that fails, an update of a module: if the
empty-signature locality module~\cite{cuencagrau2008modular} of the union
of the selected previous source and the new source avoids every changed
axiom, the session extracts the
module of the signature that the change can affect, classifies it with the
automatic route, and replaces the rows of the classes in it, or it
classifies the complete new source and replaces the rows of the affected
classes only.  The update is admitted when the partial answer is consistent, reports no
unencoded axiom, and passes checks for nominals and data values; further
branches with their own conditions are left to the source.  Otherwise the
session classifies the new source afresh.  Every answer carries a receipt
of the path taken and the numbers of reused and reclassified classes, and a
failed transaction leaves the previous revision in place.

The clause-level interface keeps the state of a procedure and updates it by
one of three exact methods, chosen per transaction.

For an \EL{} state, additions are the easy case: the rules of
Table~\ref{tab:el-rules} are monotone, so the saturated store remains valid,
the new axioms are indexed, the stored facts that match their premises are
requeued, and Algorithm~\ref{alg:el} resumes.  For the consequence-based
engine an addition is handled by copying the saturated context structure,
extending the clause indexes, replaying every worked-off clause as a premise
of Hyper against the new ontology clauses, and saturating; the copy replaces
the state only when it reaches a fixpoint.  The retained structure is used only when the addition leaves the literal
order and the individual quotient unchanged (no new body occurrence of an
existing symbol, no equality or fact about named individuals, no clause
$C\rightarrow\bot$); otherwise the engine classifies afresh and says so.

Removal is not monotone.  KM partitions the clauses into connected components
of the graph in which two clauses are adjacent when they share a concept,
role, function symbol, or individual.  The subsumers of a class depend only
on its component, so after a removal KM recomputes the components that
contain a changed clause and keeps the rows of all others.  A clause without
symbols, an inconsistent state, and a change that spans the graph force a
full rebuild.  The evaluation of Section~\ref{sec:eval} and the plugin use
the source-level session.

\section{Formal verification}
\label{sec:cert}

KM comes with 423,805 lines of Lean~4~\cite{demoura2021lean4}.  This
section states what the theorems are about: a specification, models of the
algorithms, translations of Rust functions, and checkers for individual
runs.

\subsection{Objects of the theorems}

The first object is the specification.  The development formalises OWL~2 functional
syntax and the direct semantics~\cite{w3c2012direct}: entities, class
expressions, data ranges, axioms, interpretations over an arbitrary datatype
map, and entailment.  All end-to-end theorems are stated against this
definition.  The formalisation is itself unverified in the sense that nobody
can prove it equal to the W3C text, and Section~\ref{sec:regularity} shows
that a close reading of that text is necessary.

The second object is a model of an algorithm.  For each procedure there is a Lean
definition of its state and its steps, written from the Rust code, with
proofs of soundness, completeness, and termination.  These are the theorems
cited as \emph{Lean, model} in Sections~\ref{sec:frontend}
to~\ref{sec:services}.  Table~\ref{tab:proved} summarises them.  A model is related to the Rust code by transcription and by tests; the
three most recent wrong answers of KM were in Rust code whose model was
correct.

The third object is a translation of Rust code.  For the \EL{} procedure,
Charon and Aeneas~\cite{ho2022aeneas} translate the Rust functions of the
serial rule loop, of the setup from interned clause rows, of the readout,
and of the graph searches and rule rounds of the fast readers into Lean
functions, and the theorems cited as \emph{Lean, refinement} state that
these functions terminate without panic and return the labels of the model
(\lean{ELCore.core\_saturate\_exact}, \lean{Join.route\_setup\_exact}).
The trusted base of these theorems is the translation from Rust to Lean, the
contracts assumed for the hash sets and maps behind which the stores are
abstracted, and the interning of names to numbers.  The context-parallel
variant, the line readers, and all other procedures have no translation.

The fourth object is a checker.  A checker is an executable Lean function that reads a
document emitted by a Rust procedure, together with a theorem of the form
``if the checker accepts, the answer in the document is exact for the clause
set in the document''.  For the \EL{} procedure the document contains the
saturated store, and the checker tests closure under the rules of
Table~\ref{tab:el-rules} and the readout.  For the consequence-based engine
it contains the context structure, and a family of checkers tests that every
clause is derivable and that no rule of Table~\ref{tab:cb-rules} is
applicable.  A checker covers the Rust code, optimisations, and scheduling of that run,
but only for the clause set in the document; the frontend lies outside it
unless the source-level checker is used.

\begin{table}[t]
\centering
\caption{Statements proved in Lean about models of KM's procedures.  All are
stated against the OWL~2 direct semantics or, where marked $^{c}$, against
the semantics of DL clauses.}
\label{tab:proved}
\small
\begin{tabularx}{\textwidth}{@{}lX@{}}
\toprule
Procedure & Proved for \\
\midrule
\EL{} completion & Soundness, completeness, termination with an explicit
bound, exact readout, for the language of Section~\ref{sec:el}; the
reachability paths. \\
Clausification & $\mathcal{ALCHI}$ with definers and polarity; four forms of
number restrictions. \\
Role automata & Soundness for every RBox; completeness when the fail-closed
flag is unset.  A separate Lean compiler is exact for every \SROIQ-regular
RBox. \\
Consequence-based engine & Soundness, completeness, termination$^{c}$ for
the calculus without nominals, with KM's order and strategies; end to end
for $\mathcal{ALCHI}$ with number restrictions over simple roles and encoded
chains; ABox consistency when the TBox mentions no individual. \\
Tableau procedure & Termination and exactness of the search with optimised
blocking and the tableau procedure's scheduler for $\mathcal{SHIQ}$ TBoxes; with the
restricted new-nominal step for $\mathcal{SHOIQ}$ with $\Self$, ABox, regular
chains, and role disjointness; a datatype fragment with value counts;
saturation rows for $\mathcal{SHI}$; classification by known and possible
subsumers. \\
Reference procedure & Soundness, completeness, and termination of a
bounded search for consistency of the admitted ontologies of
Section~\ref{sec:reference}. \\
Query reductions & Probe classes for data assertions and class expressions,
with rules and keys. \\
\bottomrule
\end{tabularx}
\end{table}

\subsection{Reference procedure}
\label{sec:reference}

Release v1.8.0 added a decision procedure that exists only in Lean.  Its
input is an OWL~2 ontology in the Lean representation of the functional
syntax.  It is a bounded search for a finite description of a model and
shares no code and no data structure with the tableau of
Section~\ref{sec:ht}.

A preparation step expands disjoint unions and replaces anonymous
individuals by fresh names, both by transformations proved to preserve
consistency, removes the role constructs that have a clause form,
translates the axioms into clauses over numbered concepts and roles, and
compiles the RBox into automata with the Lean compiler of
Section~\ref{sec:automata}.  The automata and transitivity are then encoded
into the clause set, which yields an ontology in $\mathcal{ALCHOIQ}$ with
data atoms.  An ontology is \emph{admitted} when it has no key and no rule,
the translation succeeds, the RBox is regular in the sense of
\SROIQ{}~\cite{horrocks2006sroiq} with equivalent roles identified, every
role in a number restriction is simple, and every data range uses the
supported datatypes and facets (\lean{HKSAdmitted}).

The search decides whether the prepared ontology has a \emph{realisation}.
A \emph{type} is a set of the concepts of the ontology that is closed under
the clauses.  A realisation of size $k$ assigns a type to each of $k$
\emph{core} elements and a set of roles to each pair of them, such that
every nominal belongs to the type of exactly one core element and every
core element has a set of successor records, taken from the records that
survive an elimination of records whose own requirements cannot be met, as
in type elimination, that satisfies its existential and number
restrictions.  The procedure enumerates $k=1,2,\ldots$ and all type assignments.  A
realisation unravels into a model, and every consistent ontology has a
realisation below a size bound that appears only in the termination
proof.  Data
ranges are handled inside Lean: the value space is partitioned into the
cells of the data ranges of the ontology, each cell is split into as many
parts as the number restrictions can distinguish, and the procedure
enumerates the admissible joint configurations of these parts and runs the
search for objects with the counting oracle that each configuration
induces.  An optional hint proposes a candidate and is checked like every other.  On
every admitted
ontology the procedure returns an answer
(\lean{owlStrongNominalConsistent\_total\_of\_hks}), and the answer is
``consistent'' exactly when the ontology is consistent under the direct
semantics with the OWL~2 datatype map, for every interpretation of the
facet \texttt{xsd:pattern}
(\lean{owlStrongNominalConsistent\_decides\_of\_hks}).  The procedure is executable, though costly (71~GB on a 22-kilobyte
ontology), and settles a disagreement between KM and every other reasoner
on a small admitted input by a proved computation.

\subsection{Checkers}
\label{sec:checkers}

A checker decodes one document into a typed structure and evaluates a
Boolean function on it, with a theorem that the function returns true only
if a stated property holds; a document that does not decode is rejected.
The checkers fall into four groups.

A \emph{publication checker} concludes that a published taxonomy is exact
for a clause set or a source in the same document.  The checker for the
\EL{} procedure reads the normal forms, the residual clauses, the labels of
all contexts, one witness record per existential clause that names the
context used as successor, and the published rows.  It tests that every
label contains its own class and $\top$, that the labels are closed under
each rule of Table~\ref{tab:el-rules}, that every witness record is
consistent with the labels, that every residual clause holds in the
canonical interpretation read off the labels, and that the rows equal the
readout.  Acceptance implies that the inconsistency flag and the taxonomy
are sound and complete for the clause set of the document.  The two
publication checkers for the consequence-based engine read the typed source
clauses, the context structure, and the published matrix of named classes,
and conclude for every cell that it is set exactly when the source clauses
entail the subsumption.

A \emph{component checker} tests one property of a saturated context
structure.  There is one for each rule of Table~\ref{tab:cb-rules}: the
document lists the worked-off clauses of the contexts and the edges, and the
checker recomputes every instance of the rule and tests that its conclusion
is redundant in the context.  Further component checkers test that every
retained clause has a derivation from the source clauses, that the literal
order of the run is admissible, and that the terminal state has no pending
message and no truncated context.  The publication checkers are composed of
these properties.

A \emph{source checker} relates the clause set to the OWL source, which the
first two groups take as given.  The checker of the \EL{} frontend reads the
parsed ontology and the clause rows of the worker with hints that give, for
every auxiliary name, the class expression or the automaton state it stands
for.  It tests clause by clause that the reading of the clause follows from
the source axioms, which shows that every model of the source yields a model
of the clauses, and it tests a table of propagation entries closed under the
role axioms, from which the converse direction follows.  The hints are
untrusted: a wrong hint makes a test fail.  Acceptance implies that a
subsumption between named classes follows from the clauses exactly when the
source entails it under the direct semantics
(\lean{ELFrontCheck.front\_exact}).  Together with the refinement theorem
of the \EL{} procedure, a published row of an accepted run holds exactly
when the source entails it.  This composition is made on paper, since the two theorems live in Lean
projects of different Lean versions; the parser and the code that records
the clause rows are trusted.

A \emph{model checker} reads an ontology in the Lean representation of OWL~2
and a finite interpretation with at most 64 elements, given by the extension
of every class and object property and the denotation of every individual,
and evaluates every axiom.  It covers ontologies without data values and
rules.  Acceptance implies that the ontology is consistent and that every
subsumption that the interpretation violates is not entailed.  This checker
tests the model exports of Section~\ref{sec:services} and the consistency
statements of Section~\ref{sec:wrong-answer-proofs}.

When checking is enabled, the supervisor runs the publication checkers,
and optionally the component and tableau checkers, before publishing; a run
in which any checker rejects publishes nothing.

\subsection{Release gates}

A release runs four gates on the proofs.  All modules build without
\texttt{sorry}.  An axiom audit lists the axioms on which every constant
depends: in the audit of 1~December 2026, run on a commit whose Lean files
are identical to those of v1.9.2, the 104,008 constants in 1,127 modules of
the main library use only \texttt{propext}, \texttt{Classical.choice}, and
\texttt{Quot.sound}, the three axioms of Lean's standard classical logic.
The checkers run on the output of the Rust procedures for fixed sets of
inputs, one set for each of the rules, the tableau, the consequence-based
engine, and the \EL{} procedure, and accept every output.  These gates were last run for v1.9.0 or v1.9.1, and the code they cover is
unchanged in v1.9.2.  And each theorem named in the
documentation is recorded with the representation it speaks about and the
code path that produces its evidence.

The checkers are an option of the released reasoner and are off by default,
since they multiply the running time.  When they were first enabled on all
answers for 1,781 inputs in October 2026, they accepted 34 and rejected 231;
the others had no checkable evidence.  Every rejection was a certificate that described a different object than
the published answer, such as another clause set, and none was a wrong
answer; this is the origin of the labels of Section~\ref{sec:prelim}.

\section{Wrong answers of other reasoners, with proofs}
\label{sec:others}

Over the project KM disagreed with every reasoner we ran, and in most early
cases KM was wrong (Section~\ref{sec:own}).  This section collects the cases
in which the other reasoner was wrong.  Every answer we count as wrong has a
witness confirmed by further reasoners
(Section~\ref{sec:wrong-answer-proofs}), and the examples of the later
subsections each come with a small ontology and a proof from the semantics
that is independent of any reasoner's output.  We reported each family of wrong answers that we could reproduce on a small ontology, within the language the reasoner supports, to the issue tracker of the reasoner, where one exists.

The reasoners and versions are Konclude~v0.7.0 and its development version of 1~December 2026, written
Konclude-dev below, HermiT~v1.4.5.519, written HermiT~v1.4.5 below,
Openllet~v2.6.5,
FaCT++~v1.6.5, JFact~v5.0.3, Sequoia~v0.6.1-alpha, ELK~v0.6.0, Whelk~v2.0.0,
RustDL~v0.4.44, and OxidOWL~v2.1.2.  

\subsection{Wrong-answer witnesses}
\label{sec:wrong-answer-proofs}

In the benchmarks of Section~\ref{sec:eval}, an answer counts as wrong when
it differs from the reference answer of the input, which is the answer of a
plurality of eight reasoners.  A plurality is evidence and can itself be
wrong, so for the release of December 2026 we constructed a \emph{witness}
for each wrong answer of the ten other reasoners on the ORE pool and the
generated ontologies (Table~\ref{tab:witness-set}).

For an entailment $\alpha$ that a reasoner missed, the witness is a
justification $J\subseteq\Onto$.  It is computed by
QuickXplain~\cite{junker2004quickxplain} over the star
module~\cite{cuencagrau2008modular} of the signature of $\alpha$, the
fixpoint of alternately extracting the $\bot$-locality and the
$\top$-locality module, followed by
a pass that tries to delete each axiom once.  The oracle is HermiT; where
HermiT fails on the module, it is Openllet or JFact, and for five
subsumptions Konclude or KM.  Let $Q$ be the assertions that refute $\alpha$
at a fresh individual $x$, namely $A(x),\neg B(x)$ for $\alpha=A\sub B$.  The
witness is then checked by consistency tests on small files: $J\cup Q$ is
inconsistent, and $(J\setminus\{\beta\})\cup Q$ is consistent for every
$\beta\in J$, so $J$ is minimal with respect to set inclusion.  For a claim
that is false, such as a subsumption that the ontology does not entail or a
verdict ``inconsistent'' for a consistent ontology, the witness is the
statement that $\Onto\cup Q$ is consistent, together with a subset
$S\subseteq\Onto$, reduced by QuickXplain with the erring reasoner as the
oracle, on which that reasoner still makes the false claim, and the
statement that $S\cup Q$ is consistent.  When the reduction fails, the witness is the statement about
$\Onto\cup Q$ alone.  A witness establishes one difference per wrong answer; the other rows of
the reference rest on the plurality.

A witness counts as \emph{confirmed} when at least two of HermiT, Openllet,
JFact, and the two Konclude versions agree with every check and more of them
agree than contradict, where a reasoner is excluded on an input on which it
gave a wrong answer itself, and only HermiT and Openllet count for a
justification with rules; a witness with a hand proof needs one of them
and KM.  Every wrong answer has a confirmed witness, and most contradictions of a
confirmed witness by a confirming reasoner come from Konclude~v0.7.0.  The
justifications are small; most have at most ten axioms
(Table~\ref{tab:witness-set}).

\begin{table}[t]
\centering
\caption{The witness set of the release of December 2026, over the 1,708
ontologies of the ORE pool and the 480 generated ontologies.}
\label{tab:witness-set}
\small
\begin{tabular}{@{}lr@{}}
\toprule
Quantity & Count \\
\midrule
Answers of the ten other reasoners that differ from the reference & 2,737 \\
\quad wrong in the language the reasoner supports & 1,293 \\
\quad incomplete outside that language (ELK, Whelk) & 1,444 \\
\quad classification answers & 2,314 \\
\quad consistency answers & 423 \\
Distinct witnesses & 1,157 \\
\quad justifications & 1,036 \\
\quad consistency statements & 121 \\
Justifications of at most 10 axioms & 975 \\
Justifications of one axiom & 176 \\
Median size of a justification (axioms) & 4 \\
Reductions of a false claim to a subset: succeeded & 120 \\
\quad exceeded their time & 15 \\
\quad claim not repeated through the other interface & 5 \\
Contradictions of a confirmed witness by a confirming reasoner & 178 \\
\quad of them by Konclude v0.7.0 & 165 \\
Witnesses with a hand proof & 6 \\
Justifications whose certificate KM's Lean checkers accept & 474 \\
Minimality checks with a model accepted by the Lean checker & 3,557 of 4,656 \\
Consistency statements with a model accepted by the Lean checker & 71 of 121 \\
\quad models of $\Onto\cup Q$ & 1 \\
\quad models of a reduced $S\cup Q$ & 84 \\
Justifications with a derivation in textbook rules & 472 \\
\bottomrule
\end{tabular}
\end{table}

Confirmation is agreement among reasoners.  Three stronger kinds of evidence
exist for parts of the set.  A few witnesses that involve functionality or
$\Self$ have a proof from the semantics written by hand, of the kind given
in the following subsections.  KM's Lean checkers accept KM's certificate of
the entailment for nearly half of the justifications; the others take
routes without a checker.  And the Lean checker for finite models accepts a
model for most minimality checks and for more than half of the consistency
statements; most of these models are models of a reduced $S\cup Q$, which
establish the error of the reasoner on the reduced input.  For nearly half of
the justifications a derivation in a small set of textbook rules was
generated as an explanation for readers; this rule set is unverified.
Table~\ref{tab:witness-set} gives the counts.

Table~\ref{tab:wrong-counts} gives the counts by reasoner.  The witnesses
make the numbers auditable: each is a file of a few axioms and a query.  A
reasoner is held to the language it supports.  An unsound answer, which
reports a consequence that does not follow, is wrong on any input, since
ignoring an axiom only removes consequences.  A missed consequence is wrong
only when the witness lies in the supported language.  ELK and Whelk
support OWL~2~EL without data properties; the other reasoners support
OWL~2~DL, Sequoia without nominals and datatypes, and its witnesses contain
neither.  Answers that RustDL marks as possibly incomplete are excluded
from the comparison.  The table covers the benchmark runs; errors found by
hand outside them, such as that of HermiT in Proposition~\ref{prop:h1},
are not in it.

\begin{table}[t]
\centering
\caption{Answers that differ from the reference and have a confirmed
witness, by reasoner, over the ORE pool and the generated ontologies, for
classification and consistency together.  Unsound answers report a
consequence that does not follow; missed consequences have a witness inside
the language the reasoner supports.  The last column counts incomplete
answers whose witness lies outside that language, which are not wrong.}
\label{tab:wrong-counts}
\small
\begin{tabular}{@{}llrrr@{}}
\toprule
Reasoner & Supported language & Unsound & Missed & Outside language \\
\midrule
KM v1.9.2 & OWL~2~DL & 0 & 0 & \\
HermiT v1.4.5 & OWL~2~DL & 0 & 0 & \\
Konclude-dev & OWL~2~DL & 0 & 6 & \\
Konclude v0.7.0 & OWL~2~DL & 1 & 15 & \\
Openllet v2.6.5 & OWL~2~DL & 2 & 12 & \\
FaCT++ v1.6.5 & OWL~2~DL & 1 & 40 & \\
RustDL v0.4.44 & OWL~2~DL & 0 & 34 & \\
JFact v5.0.3 & OWL~2~DL & 60 & 155 & \\
OxidOWL v2.1.2 & OWL~2~DL & 175 & 655 & \\
Sequoia v0.6.1-alpha & $\mathcal{SRIQ}$ & 0 & 48 & \\
ELK v0.6.0 & OWL~2~EL, no data & 0 & 0 & 792 \\
Whelk v2.0.0 & OWL~2~EL, no data & 27 & 62 & 652 \\
\bottomrule
\end{tabular}
\end{table}

The examples of the following subsections are stored inputs of the
repository at v1.9.2 (Table~\ref{tab:artifacts}).  A witness
holds the reduced ontology, the query, the table of consistency checks by
the trusted reasoners, the results of the Lean checkers, and the derivation
or the hand proof where one exists; the versions and command lines of the
reasoners are recorded once for the collection, in its description and
scripts.

\begin{table}[t]
\centering
\small
\caption{Examples of this section and their stored inputs in the
repository at v1.9.2.  A witness belongs to the collection of
Section~\ref{sec:wrong-answer-proofs} and is counted in
Table~\ref{tab:wrong-counts}; $\Onto_4$ was found by hand outside the
benchmarks and is stored as a test input of the role-chain encoding.}
\label{tab:artifacts}
\begin{tabular}{@{}lll@{}}
\toprule
Example & Reasoner with the error & Stored input \\
\midrule
$\Onto_1$ (Proposition~\ref{prop:k1}) & Konclude v0.7.0 & witness \\
$\Onto_2$ (Proposition~\ref{prop:k694}) & Konclude v0.7.0, Konclude-dev & witness \\
$\Onto_3$ (Proposition~\ref{prop:k2}) & Konclude-dev & witness \\
$\Onto_4$ (Proposition~\ref{prop:h1}) & HermiT, Openllet & test input, outside the benchmarks \\
$\Onto_5$ (Proposition~\ref{prop:o1}) & Openllet & witness \\
$\Onto_6$ & FaCT++ & witness, one of 22 \\
$\Onto_7$ (Proposition~\ref{prop:s1}) & Sequoia & witness \\
$\top\sub C$ (Section~\ref{sec:others-el}) & Whelk, OxidOWL & witness, one of 61 \\
\bottomrule
\end{tabular}
\end{table}

The procedure also tested KM.  All of KM's answers agree with the witnesses.
The Lean checker for finite models rejected 53 of the structures that
KM~v1.9.0 exported as models (Section~\ref{sec:own}).

\subsection{Konclude}

Konclude is the fastest of the reasoners we compared and the one whose
answers KM's agree with most often.  The witnesses nevertheless show three
families of errors.  The first concerns functional roles together with
$\Self$.

\begin{proposition}
\label{prop:k1}
Let $\Onto_1=\{\Fun(\inv{r}),\ B\sub\exists r.\Self,\ D\sub\exists r.B\}$.
Then $\Onto_1\models D\sub B$.
\end{proposition}

\begin{proof}
Let $\I\models\Onto_1$ and $x\in D^\I$.  There is $y\in B^\I$ with
$(x,y)\in r^\I$, and $(y,y)\in r^\I$ because $y\in B^\I$.  Both $x$ and $y$
are $r$-predecessors of $y$, and $\inv{r}$ is functional, so $x=y$ and
$x\in B^\I$.
\end{proof}

Konclude~v0.7.0 reports $\Onto_1\cup\{D(x),\neg B(x)\}$ as consistent.  The
same holds for the variant
$\{\Fun(r),\ B\sub\exists\inv{r}.G,\ G\sub\exists\inv{r}.\Self\}$, which
entails $B\sub G$ by the mirrored argument.  Konclude~v0.7.0 contradicts 165
of our small justifications, almost all of this kind: functional or inverse
functional roles with $\Self$, symmetry, or inverses.  A node that is its own
successor is the situation in which KM's tableau procedure had a defect as well
(Section~\ref{sec:own}), and we suspect a common cause in the handling of
self-loops when two nodes are merged.

\begin{proposition}
\label{prop:k694}
Let $\Onto_2=\{\Fun(r),\ A\sub\exists r.\Self,\ C\sub\exists\inv{r}.A,\
E\sub\exists\inv{r}.C,\ C\sqcap E\sub\bot\}$.  Then $\Onto_2\models E\sub\bot$.
\end{proposition}

\begin{proof}
Let $x\in E^\I$.  There are $y\in C^\I$ with $(y,x)\in r^\I$ and $z\in A^\I$
with $(z,y)\in r^\I$, and $(z,z)\in r^\I$.  Functionality of $r$ at $z$ gives
$y=z$, so $(y,y)\in r^\I$, and functionality at $y$ gives $x=y$.  Then
$x\in C^\I\cap E^\I$, which is empty.
\end{proof}

Konclude~v0.7.0 misses this entailment on the five-axiom ontology, and
Konclude-dev misses it when classifying the generated ontology from which
the axioms are taken.

The second family concerns equivalent roles.

\begin{proposition}
\label{prop:k2}
Let $\Onto_3=\{q\sub r,\ r\sub q,\ \Fun(r),\ s\sub q,\
A\sub\exists s.B\sqcap\exists s.C,\ B\sqcap C\sub\bot\}$.  Then
$\Onto_3\models A\sub\bot$.
\end{proposition}

\begin{proof}
Let $x\in A^\I$, with $s$-successors $y\in B^\I$ and $z\in C^\I$.  Both are
$q$-successors and hence $r$-successors of $x$, so $y=z\in B^\I\cap C^\I$,
which is empty.
\end{proof}

Konclude-dev classifies $A$ as satisfiable in the generated ontology that
contains these axioms; Konclude~v0.7.0 answers the small file correctly.

The third family concerns datatypes.  ORE ontology 15682 is a wine ontology
with two datatype definitions whose ranges are literally the same interval:
\begin{align*}
&\mathsf{DatatypeDefinition}(\mathit{HighPrice}\ \ \mathsf{double}[\geq 0.0,\leq 10000.0]),\\
&\mathsf{DatatypeDefinition}(\mathit{LowPrice}\ \ \mathsf{double}[\geq 0.0,\leq 10000.0]),\\
&\mathit{HighPriceWine}\equiv\exists\mathit{hasPrice}.\mathit{HighPrice},\qquad
\mathit{LowPriceWine}\equiv\exists\mathit{hasPrice}.\mathit{LowPrice}.
\end{align*}
A datatype definition fixes the value space of the defined datatype to that
of its range, so the two datatypes have equal extensions in every
interpretation, and the two classes are equivalent.  Both Konclude versions
omit the two subsumptions; HermiT, Openllet, JFact, and KM report them
(the witness and the record of the dispute are in the repository).  The
ontology is presumably a modelling error, and the reasoner's task is to show
its consequences.

Two further observations concern exit status and resource use.
Konclude exits with status 0 and an empty result on ontologies with SWRL
rules that its parser rejects, which a benchmark harness counts as an answer
unless it checks for this, as on ORE ontology 15516.
And on ORE ontology 4669 Konclude~v0.7.0 did not
finish within 3,600~s and 53~GB in a separate verification run.

\subsection{HermiT and Openllet}

HermiT was our principal oracle, and across 64,000 generated cases and the
benchmark pools we found no wrong answer of HermiT on an input it accepted.
Outside the benchmarks we found one family of missed subsumptions by hand,
while testing KM's repair of the automaton builder for equivalent roles
(Section~\ref{sec:automata}).

\begin{proposition}
\label{prop:h1}
Let $\Onto_4=\{R\sub S,\ S\sub R,\ \Trans(S),\ P\circ Q\sub R,\
A\sub\exists P.\exists Q.\exists P.\exists Q.C,\ \exists R.C\sub D\}$.  Then
$\Onto_4\models A\sub D$.
\end{proposition}

\begin{proof}
Let $x\in A^\I$.  There are $u,b,v,d$ with $(x,u)\in P^\I$,
$(u,b)\in Q^\I$, $(b,v)\in P^\I$, $(v,d)\in Q^\I$, and $d\in C^\I$.  The
chain gives $(x,b)\in R^\I$ and $(b,d)\in R^\I$.  Both pairs are in $S^\I$
by $R\sub S$, so $(x,d)\in S^\I$ by transitivity, and $(x,d)\in R^\I$ by
$S\sub R$.  Hence $x\in(\exists R.C)^\I\subseteq D^\I$.
\end{proof}

HermiT~v1.4.5 and Openllet~v2.6.5 both omit $A\sub D$ from the
classification of $\Onto_4$ and report $\Onto_4\cup\{A(x),\neg D(x)\}$ as
consistent; JFact and KM derive the subsumption.  The RBox is regular.  The error has the signature of the
defect that KM had: the automaton for $R$ is built by unfolding its
sub-roles, the unfolding reaches $S$ and then $R$ again and stops, and the
transitivity that $R$ inherits from its equivalent $S$ is lost.  That two
independent implementations, and for a time a third, share this error
suggests that it lies in a common reading of the construction and that the
case of equivalent roles deserves an explicit statement in descriptions of
the automaton encoding.

Openllet has further errors of its own.

\begin{proposition}
\label{prop:o1}
Let $\Onto_5=\{\Fun(\inv{r}),\ s\sub r,\ B\sub{\geq}3\,s.C,\
C\sub\exists\inv{r}.A\sqcap\exists\inv{r}.G\}$.  Then $\Onto_5\models B\sub A$.
\end{proposition}

\begin{proof}
Let $x\in B^\I$.  It has an $s$-successor $y\in C^\I$, and $(x,y)\in r^\I$.
There is $u\in A^\I$ with $(u,y)\in r^\I$.  Since $\inv{r}$ is functional,
$u=x$, so $x\in A^\I$.
\end{proof}

Openllet reports $\Onto_5\cup\{B(x),\neg A(x)\}$ as consistent.  It also
rejects literals of type \texttt{xsd:anyURI} that contain a space, which
the lexical space of XML Schema~1.1 admits, and reports ORE ontology 3545
as inconsistent because of one such data assertion, a dispute recorded
with the comparison of December 2026.

Through the OWL API we compared KM's plugin with HermiT on 2,156 calls whose
results differed, over 14 generated ontologies with nominals (release notes
of v1.7.0).  HermiT's own
consistency test, applied to each differing row, decided 2,154 for KM: the
rows that \texttt{getTypes} and \texttt{getObjectPropertyValues} of HermiT
omit are entailed according to HermiT's \texttt{isEntailed}.  HermiT also
rejects seven ORE ontologies whose SWRL rules contain built-in atoms, as
recorded in the comparison of release v1.7.0, and it counts the instant
\texttt{T24:00:00} of one day as a value distinct from \texttt{T00:00:00}
of the next, which XML Schema~1.1 identifies, so that
${\geq}2\,p.\mathsf{dateTime}[t,t]$ with such a $t$ is satisfiable for
HermiT.

\subsection{FaCT++, JFact, and Sequoia}

FaCT++ errs on typed literals.  Let
$\Onto_6=\{\mathsf{DataPropertyRange}(p\ \mathsf{xsd{:}string}),\
p(a,\texttt{"x"@en})\}$.  The value of a literal with a language tag is a
pair of a string and a tag, which lies in the value space of
\texttt{rdf:PlainLiteral} and outside that of \texttt{xsd:string}, so
$\Onto_6$ is inconsistent.  FaCT++ reports it as consistent, and 22 of its
wrong answers on the ORE pool are of this kind.  JFact inherits a part of
them and adds wrong verdicts ``inconsistent'' on consistent ontologies with
datatypes.

Sequoia implements the calculus of Section~\ref{sec:cb}, and it misses an
entailment that depends on symmetry and functionality.

\begin{proposition}
\label{prop:s1}
Let $\Onto_7=\{\Fun(r),\ \Sym(r),\ s\sub r,\ D\sub\exists s.E,\
E\sub\exists s.E\}$.  Then $\Onto_7\models D\sub E$.
\end{proposition}

\begin{proof}
Let $x\in D^\I$.  There are $y\in E^\I$ with $(x,y)\in s^\I$ and $z\in E^\I$
with $(y,z)\in s^\I$.  Then $(x,y)\in r^\I$ and $(y,z)\in r^\I$, and
$(y,x)\in r^\I$ by symmetry.  Functionality of $r$ at $y$ gives $x=z$, so
$x\in E^\I$.
\end{proof}

Sequoia omits $D\sub E$, and Konclude~v0.7.0 reports the refuting file as
consistent.

\subsection{ELK, Whelk, and the reasoners written with agents}
\label{sec:others-el}

ELK gives no wrong answer in the language it supports: each of its
incomplete answers has a witness outside OWL~2~EL or with data properties,
which ELK reports as ignored.  Within OWL~2~EL, Whelk and OxidOWL share one
error that needs a single axiom.  If $\top\sub C\in\Onto$, then $\Onto\models X\sub C$ for every class
$X$, since $X^\I\subseteq\Delta^\I=\top^\I\subseteq C^\I$.  Whelk omits these
subsumptions when the axiom is written with \texttt{owl:Thing} as the
subclass; 61 of its wrong answers on the ORE pool have this cause.  Whelk also
reports 14 consistent ORE ontologies as inconsistent, all outside
OWL~2~EL; since ignoring an axiom cannot make an ontology inconsistent,
these answers are unsound.

OxidOWL and RustDL were, like KM, written with coding agents; the
development of OxidOWL began in 2025~\cite{sieve2026oxidowlcodingagents}.
OxidOWL has the largest number of wrong answers in our comparison, 349 on
the ORE pool, most of them missed subsumptions, and the witness method
applies to it unchanged.  RustDL
is wrong on one ORE ontology and on 32 of the 480 generated ones.  We read
this as a statement about test coverage: the generated ontologies exercise
combinations of constructs that the ORE corpus contains rarely, and a
reasoner tuned on the corpus alone meets them unprepared, as KM did until
October 2026.

\subsection{Errors in the reference answers}

A comparison can go wrong in the harness as well.  Early in the project the
reference answer of an input was the recorded answer of Konclude, and on five
ORE ontologies that record was wrong while KM agreed with HermiT.  Each was
settled by reducing the ontology to an inconsistent core of two to eight
axioms and running the core through both reasoners.  For ontologies 8941 and
13912 Konclude itself answers correctly: it encodes inconsistency as
$\top\equiv\bot$ in its output, and our script read this as a consistent
ontology with unsatisfiable classes.  The core of 8941 is $\Onto_6$ above
with a German literal; that of 13912 is a symmetric role whose domain is a
class with exactly one value of it, which merges two individuals with
distinct values of a functional data property.  For 15516 and 2669 Konclude
exits with status 0 and an empty result on the SWRL rules, and the script
recorded ``consistent''.  For 13503 the script filtered a declared class
named \texttt{Nothing} in another namespace as if it were
\texttt{owl:Nothing}; the ontology asserts it equivalent to $\neg\top$, so it
is unsatisfiable and belongs in the answer.  A sixth ontology, 10621, remains
open.  We list these cases because a reader who repeats the comparison will
meet them, and because each first appeared as a wrong answer of KM that an
agent was ready to repair.

\section{Wrong answers of earlier KM releases}
\label{sec:own}

This section lists the known wrong answers of released versions of KM, by
component; all are repaired in v1.9.2, which has no known wrong answer.
The errata list of v1.7.0 covers releases v1.5.1 to v1.6.5 with 15 entries,
twelve of them wrong classification answers.  One defect below concerns a
calculus as we read it in its publication; all others lay in
optimisations, in the encoding of the input, or in the conditions under
which a procedure answers.

\subsection{Frontend and encoding}

Two defects concerned the normal form.  KM encoded $\top$ and $\bot$ by
reserved names, and a source class whose IRI ended in the same characters
was identified with them, which made KM report subsumptions that do not
hold; this was the only defect that produced unsound subsumptions on the
\EL{} route.  An axiom with a repeated operand, such as
$\mathsf{DisjointClasses}(B,D,D)$, was expanded into pairwise disjointness
including the pair $(D,D)$, so $D$ became unsatisfiable; the OWL~2
specification treats the operands as a set.

The automaton builder of Section~\ref{sec:automata} had the two defects
described there.  A third concerned universal restrictions over a
transitive role, which were propagated along one edge only on the routes of
the consequence-based engine, from the first Rust frontend until v1.7.0:
with $\Trans(r)$, $Q\sub\exists r.\exists r.E$, and $\exists r.E\sub F$, the
subsumption $Q\sub F$ was missing.

\subsection{\EL{} completion and its fast paths}

The proof effort for the \EL{} route in November 2026 recorded eleven
counterexamples, C1 to C11, of four kinds.  Six were wrong answers of the
released reasoner on OWL input.  C1 is the collision of names above.  C5 to
C7, C9, and C11 concern the Horn reader for large sources
(Section~\ref{sec:el-opt}): it missed an inconsistency that arises in the
ABox under conjunctive rules, and it answered on inputs with unions beside
conjunctive definitions, with role inclusions under definitions that have
existential operands, with nominals beside existentials, and with a nominal
class that has a member outside its enumeration.  The first was repaired by
closing the types of individuals under the rules, the other four by
declining.  Two further counterexamples, C8 and C10, are the two defects of
the automaton builder, which affect every clause-based route; the smallest
RBox for C8 is
$\{a\circ b\sub x,\ c\circ d\sub y,\ x\sub c,\ y\sub a\}$, in which unfolding
$x$ reaches $y$ through the operand $c$ and returns to $x$ through the
operand $a$.  C2 and C4 concern the clause interface of the worker and cannot be reached
from OWL input, and C3 the output of classes equivalent to $\top$.

In each case the calculus of Table~\ref{tab:el-rules} was implemented
correctly and proved correct.  The defects were in code that decides whether
an input is in the language of the calculus, or that maps the answer back.

\subsection{Consequence-based engine}

Three defects were in optimisations of Section~\ref{sec:cb-opt}.  The
smallest example of the first is
\[
\top\sub D,\qquad B\sub\exists t.C,\qquad Q\equiv\exists t.\exists\inv{t}.D,
\]
which entails $B\sub Q$: the $t$-successor of an instance $x$ of $B$ has $x$
as $\inv{t}$-successor, and $x\in D$.  The clause $\top\rightarrow D(x)$
belongs to the base layer shared by all contexts, and the pool from which a
context offers its central concepts to successors was filled only from the
context's own clauses, so $D(y)$ never reached the successor.  The second
was the test of the covering condition for withheld triggers on the first
announcing clause only.  The third was a condition under which the engine
dropped the hypothesis for a class atom that a successor still needed.

One defect was in the calculus as we implemented it from the publication:
the literal order of Section~\ref{sec:cb}.  With atoms over the predecessor
variable ordered by the published condition, the Lean proof of completeness
with equality failed at a specific case, and a search guided by that case
produced an ontology with a missed subsumption.  Placing every atom over $y$
at the bottom of the order repairs both.  We have not established whether
the published proof has a gap or our reading of its order was mistaken.

The nominal mode missed labels of individuals on generated ontologies in
every release before v1.7.0 when forced; the automatic route answered these
inputs through the tableau procedure.

\subsection{Tableau procedure}

The defects of the tableau procedure were unintended departures from
Konclude, except two on whose reproducing ontologies (the second and third
below) Konclude~v0.7.0 gives the same wrong answer; whether the cause is
the same we have not established.  All concern the saturation graph, its
cache, or node substitution (Section~\ref{sec:saturation}).  A marker of that cache recorded a label as confirmed
when the comparison had found a missing concept.  A map from concepts to
polarities kept one polarity per concept when merging the successors of a
functional role, which lost the clash between $B,\neg C$ and $\neg B,C$.
The saturation left equal data values unmerged, so that $A\sub{\geq}2\,d$
with a range of one value was satisfiable.  The label of a root was taken
from the node that substituted for it.  The blocking test read a part of the
blocker's universal restrictions.  And the root of a class test was exempted
from the new-nominal step (Section~\ref{sec:nn}).  

Two wrong answers were found after v1.8.0 by the comparison with ten other
reasoners, and they are the only known wrong answers of a release that had
passed the full proof and test gates.  The first is the node sharing in
saturation described in Section~\ref{sec:saturation}; its reproducing
ontology has 13 axioms.  The second needs an individual that is its own
neighbour.

\begin{proposition}
\label{prop:km4}
Let $\Onto_8=\{\Fun(r),\ \Fun(\inv{r}),\ A\sub\exists r.\{a\},\
C\sub\exists\inv{r}.A\sqcap\exists\inv{r}.D,\ r(a,a)\}$.  Then
$\Onto_8\models C\sub A$ and $\Onto_8\models C\sub D$.
\end{proposition}

\begin{proof}
Let $x\in C^\I$.  There is $u\in A^\I$ with $(u,x)\in r^\I$, and
$(u,a^\I)\in r^\I$ since $u\in A^\I$.  Functionality of $r$ gives $x=a^\I$.
Since $(a^\I,a^\I)\in r^\I$ and $\inv{r}$ is functional, the only
$r$-predecessor of $a^\I$ is $a^\I$, so $u=a^\I=x$ and $x\in A^\I$.  The
witness in $D^\I$ of the second conjunct is likewise an $r$-predecessor of
$x=a^\I$ and equals $x$.
\end{proof}

KM v1.6.5 to v1.8.0 omitted both subsumptions.  The edge $r(a,a)$ was held
in the cache of ABox neighbours (Section~\ref{sec:saturation}) and was not
an edge of the completion graph when the at-most rule counted the
$r$-predecessors of $a$.  Konclude~v0.7.0 gives no answer on this ontology
within 60~s.

\subsection{Retired hypertableau}
\label{sec:ht-own}

Until v1.9.0 KM also contained a hypertableau over DL clauses after
HermiT~\cite{motik2009hypertableau,glimm2014hermit}, which an agent wrote in
June 2026 from the publication and which served as an arm of several
portfolios.  In November 2026 the proof work on the consequence-based engine
compared the two on small generated ontologies and found twelve
inconsistent inputs that the hypertableau reported as consistent, all with
role chains or transitivity together with ABox assertions, for example
\[
\Trans(r),\quad r(a,b),\quad r(b,c),\quad \neg r(a,c)
\qquad\text{and}\qquad
r\circ s\sub t,\quad r(a,b),\quad s(b,c),\quad \neg t(a,c).
\]
It encoded transitivity and chains only for universal restrictions and
never materialised the implied role assertions between named individuals.
It also contributed two entries of the errata list: a number rule that
derived an at-most marker without a decision, and a rule worker that
reported an irreflexive role with a key as inconsistent.  Since v1.9.0 no
route publishes an answer computed by it; the portfolios that raced it use
the consequence-based engine or the tableau procedure in its place.  The rule route
uses part of its code, with its own Lean certificate.

\subsection{Services}

The explanation service returned a justification that was not minimal, and
it deleted declaration axioms during minimisation, which changes the parse
of an untyped source.  The model export wrote structures that were not
models: the Lean checker for finite models rejected 53 exports of v1.9.0.
Fifty-two came from the tableau procedure, which reused one saturation
node as the successor of several parents and exported truncated
components, and one from a Horn saturation.  Since v1.9.1 an export that
violates an axiom is never written (Section~\ref{sec:services}).
Release v1.9.2 repaired defects of the input that the W3C test cases
exposed (Section~\ref{sec:conformance}); none of them produced a wrong
answer.  The RDF reader refused several valid patterns, and an \texttt{owl:rational}
literal was reported as unencoded.  Input with rules in syntaxes other than
functional syntax took a slow route, because the route was chosen before
conversion; Michel Dumontier reported this as a user.

\subsection{Releases and reproducing inputs}

Table~\ref{tab:own-releases} gives, for every defect of this section with a
wrong answer and for the two counterexamples of the clause interface, the releases that had it, the release that repaired it, and
the reproducing input in the repository at v1.9.2.  For errata entries, releases between the first named one and the repair
are counted as affected because they share the code.

\begin{small}
\begin{longtable}{@{}>{\raggedright\arraybackslash}p{0.30\textwidth}>{\raggedright\arraybackslash}p{0.15\textwidth}p{0.08\textwidth}>{\raggedright\arraybackslash}p{0.39\textwidth}@{}}
\caption{Defects with wrong answers, by release, and the stored input that
reproduces each: a test of the errata of v1.6.5, a counterexample of the
proof documents, a regression test of the engine, or a case of the witness
collection.}
\label{tab:own-releases}\\
\toprule
Defect & Affected & Repaired & Reproduced by\\
\midrule
\endfirsthead
\toprule
Defect & Affected & Repaired & Reproduced by\\
\midrule
\endhead
Repeated operand of an $n$-ary axiom & to v1.6.5 & v1.7.0 & errata test\\
Universal restriction over a transitive role & first Rust frontend to v1.6.5 & v1.7.0 & errata test\\
Dead-node rule of the \EL{} route & to v1.6.5 & v1.7.0 & errata test\\
Separation with a nominal in a domain or range & to v1.6.5 & v1.7.0 & errata test\\
Labels of individuals in the nominal mode, forced routes & every release to v1.6.5 & v1.7.0 & errata test\\
Cache marker of the tableau procedure & v1.5.1 to v1.6.5 & v1.7.0 & errata test\\
One polarity per concept in a functional merge & v1.5.1 to v1.6.5 & v1.7.0 & errata test\\
Equal data values unmerged in saturation & v1.5.5 to v1.6.5 & v1.7.0 & errata test\\
Root label from the substituting node & to v1.6.5 & v1.7.0 & errata test\\
Fillers of qualified number restrictions without rows & to v1.6.5 & v1.7.0 & a case of a test sweep\\
Number rule of the agent-written hypertableau, forced route & to v1.6.5 & v1.7.0 & errata test\\
Self atom in the rule worker, forced route & v0.1 to v1.6.5 & v1.7.0 & errata test\\
Property values through anonymous individuals, plugin & to v1.6.5 & v1.7.0 & errata test\\
Blocking test on a part of the blocker's restrictions & development builds of v1.7.0 & v1.7.0 & generated cases\\
Counterexamples C1 and C5 to C11 of the \EL{} route, with both defects of the automaton builder & before v1.9.0 & v1.9.0 & counterexample in the proof documents\\
Counterexamples C2 and C4, clause interface only & before v1.9.0 & v1.9.0 & counterexample in the proof documents\\
Literal order and the three optimisations of the consequence-based engine & before v1.9.0 & v1.9.0 & counterexample in the proof documents\\
Node sharing in saturation & v1.7.0, v1.8.0 & v1.9.0 & regression test\\
Own edge of an individual (Proposition~\ref{prop:km4}) & v1.6.5 to v1.8.0 & v1.9.0 & regression test\\
Justification with a proper entailing subset & before v1.9.0 & v1.9.0 & regression test\\
Exported structure that is no model & v1.9.0 & v1.9.1 & case of the witness collection\\
\bottomrule
\end{longtable}
\end{small}

\subsection{Distribution of the defects}

No fix of the errata list, and neither of the two fixes of v1.9.0, changed
the answer of any ontology in the ORE pool of 1,708.  These defects were
found by generated ontologies, by a proof attempt, or by a comparison with
more reasoners on more inputs.  They cluster where two components meet: a
cache and the graph it summarises, a fast reader and the calculus it
bypasses, a shared node and the triggers that assume their own.  Of the
defects in this section, one concerns the rules of a calculus, the literal
order of the consequence-based engine.

\section{Evaluation}
\label{sec:eval}

We evaluate release v1.9.2 for correctness and coverage against ten other
reasoners, for time and memory, and for the services of
Section~\ref{sec:services}.

\subsection{Protocol}

All runs use one core of an Intel Xeon Gold 6248 node.  The
classification runs have a limit of 240~s of
wall-clock time and a limit of 20~GiB for the process tree.  Every reasoner
is called through an adapter that passes the unmodified file, except
Konclude, which receives an OWL/XML conversion made and checked outside the
timed run, and its output is reduced to the answer triple of
Definition~\ref{def:answer}.

\begin{figure}[t]
\centering
\begin{tikzpicture}
\begin{groupplot}[
  group style={group size=2 by 1, horizontal sep=1.6cm},
  width=0.5\textwidth, height=5.2cm, title style={yshift=-1ex},
  ybar stacked, /pgf/bar width=9pt,
  ymin=0, xmin=-0.6, xmax=6.6,
  xtick={0,...,6},
  xticklabels={$<$10,{10--99},$10^2$,$10^3$,$10^4$,$10^5$,$\geq 10^6$},
  xlabel={Logical axioms (lower bound of the bin)},
  tick label style={font=\scriptsize}, label style={font=\small},
  title style={font=\small},
  ymajorgrids, grid style={black!12}, axis lines*=left,
  legend style={font=\scriptsize, draw=none, fill=none, at={(0.5,-0.32)}, anchor=north, legend columns=2},
  legend cell align=left, reverse legend]
\nextgroupplot[title={ORE pool (1,708 ontologies)}, ylabel={Ontologies}]
\addplot[fill=black!75, draw=none] table[x=bin, y=EL] {generated/figdata/ore-sizes.dat};
\addplot[fill=black!50, draw=none] table[x=bin, y=QL] {generated/figdata/ore-sizes.dat};
\addplot[fill=black!30, draw=none] table[x=bin, y=RL] {generated/figdata/ore-sizes.dat};
\addplot[fill=black!10, draw=black!40] table[x=bin, y=DL] {generated/figdata/ore-sizes.dat};
\legend{OWL~2~EL, OWL~2~QL, OWL~2~RL, none of the three}
\nextgroupplot[title={Generated set (480 ontologies)}]
\addplot[fill=black!75, draw=none] table[x=bin, y=scaled] {generated/figdata/gen-sizes.dat};
\addplot[fill=black!40, draw=none] table[x=bin, y=fuzz-standard] {generated/figdata/gen-sizes.dat};
\addplot[fill=black!10, draw=black!40] table[x=bin, y=fuzz-blocking] {generated/figdata/gen-sizes.dat};
\legend{scaled, first campaign, second campaign (blocking)}
\end{groupplot}
\end{tikzpicture}
\caption{Size of the inputs of the evaluation, in logical axioms on a
logarithmic scale.  Left: the ORE pool by OWL~2 profile, where an ontology
in several profiles counts in the first of EL, QL, RL.  Right: the three
families of the generated set.}
\label{fig:sets}
\end{figure}
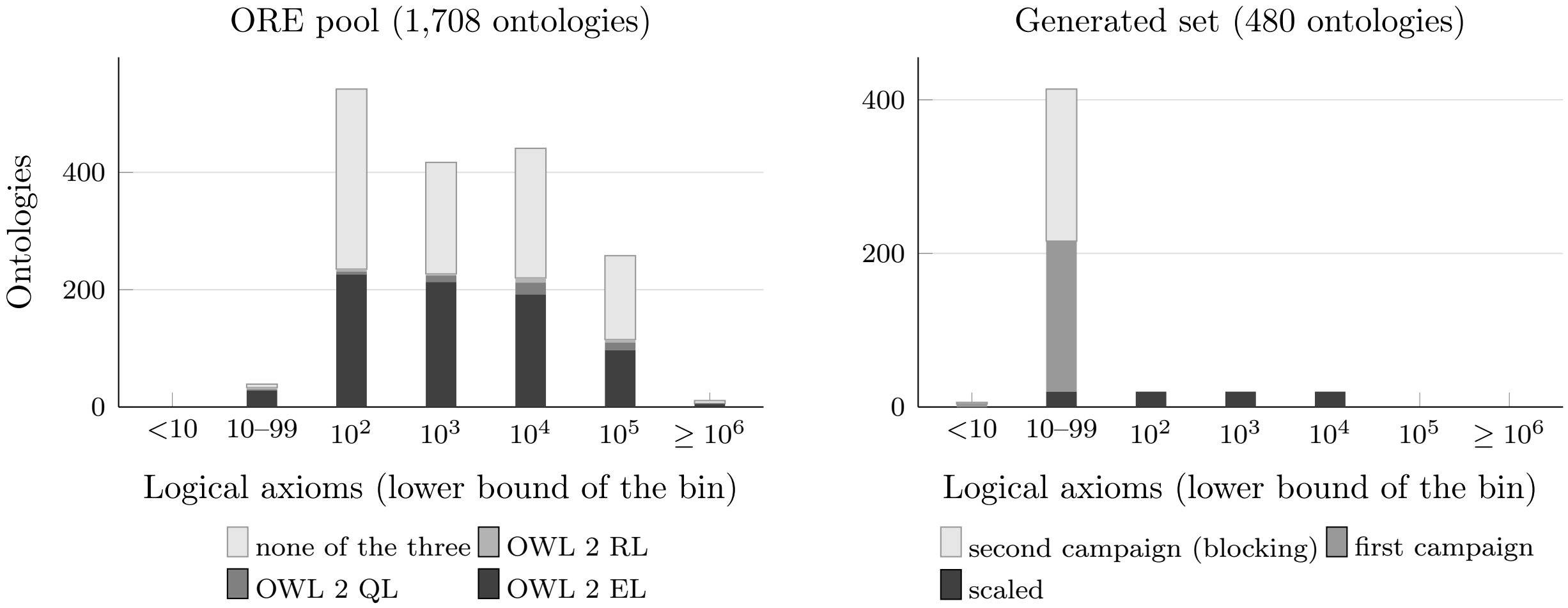

The first input set is the \emph{ORE pool}: the 1,708 ontologies of the
ORE~2015 classification corpus~\cite{parsia2017ore} that pass KM's strict
validation.  The second is a set of 480 \emph{generated} ontologies in three families,
listed with generator, parameters, seed, and checksum in the repository.
The 80 \emph{scaled} ontologies come from a generator with five levels of
expressivity ($\mathcal{EL}$, Horn-$\mathcal{ALCHIF}$, $\mathcal{ALCHI}$,
$\mathcal{SHIQ}$, \SROIQ{}), four sizes from 25 to 25,000 named classes, and
four seeds each.  The other two families take 200 cases each, selected by hash, from two
differential test campaigns of v1.7.0: small ontologies with functional and
inverse-functional roles, number restrictions, nominals, data values,
$\Self$, and cyclic existentials, the second aimed at blocking.  Figure~\ref{fig:sets} shows the sizes of the two sets.
Most pool ontologies have between a hundred and a hundred thousand logical
axioms, and fewer than half lie in OWL~2~EL; most generated ontologies have
fewer than a hundred axioms, and only the scaled family reaches the sizes of
the larger pool ontologies.

The \emph{reference answer} of an input is determined by eight reasoners
other than KM: Konclude~v0.7.0, HermiT, Openllet, JFact, FaCT++, Sequoia,
OxidOWL, and RustDL.  It is the answer given by the largest group of these
reasoners, provided that the group has at least two members and is strictly
larger than every other group.  For six pool inputs without such a group, the reference is KM's answer,
confirmed by hand with a justification or minimal inconsistent subset
computed by another reasoner.  A reference exists for 1,655 pool inputs and
473 generated inputs.  The eight reasoners share algorithms and, in two
cases, code ancestry, so agreement among them is weaker evidence than
agreement among independent implementations.  An answer is \emph{correct} if
it equals the reference, \emph{wrong} if a reference exists and differs, and
\emph{unconfirmed} if the input has no reference.  Every wrong answer in the
tables below has a witness of one of the kinds described in
Section~\ref{sec:wrong-answer-proofs}.

\subsection{Correctness and coverage}

Table~\ref{tab:eval-ore} gives the results on the ORE pool.  KM~v1.9.2 and
the development version of Konclude return the reference answer on all but
two of the inputs that have one, KM with no wrong answer.  The further
inputs that KM answers are those for which too few other reasoners finish to
form a reference, and these answers count as unconfirmed.  Through the
Prot\'eg\'e plugin KM~v1.9.2 also gives no wrong answer.  HermiT is the only other reasoner with no
wrong answer among those that answer more than a thousand inputs.  ELK and
Whelk support OWL~2~EL without data properties and report which axioms
they ignore; we count an answer of theirs as wrong only when it is unsound
or misses a consequence of axioms they support.  ELK gives no wrong answer
in this sense, and its incomplete answers all lie outside its language
(Section~\ref{sec:others-el}).

\begin{table}[t]
\centering
\caption{Classification of the ORE pool (1,708 inputs; 1,655 with a
reference answer), one core, 240~s, 20~GiB.  The total time is over the
inputs that the reasoner answered correctly.  For ELK and Whelk the last
column counts incomplete answers on inputs outside the language they
support, which are not counted as wrong.  Each row is one run of one
build.}
\label{tab:eval-ore}
\small
\begin{tabular}{@{}lrrrrr@{}}
\toprule
Reasoner & Correct & Wrong & Unconfirmed & Total time (s) & Outside language \\
\midrule
KM v1.9.2 & 1,653 & 0 & 42 & 1,581 & \\
KM v1.9.0 & 1,653 & 0 & 42 & 1,548 & \\
Konclude-dev & 1,653 & 1 & 43 & 3,217 & \\
Konclude v0.7.0 & 1,650 & 4 & 43 & 3,166 & \\
KM v1.9.2, Prot\'eg\'e plugin & 1,644 & 0 & 42 & 13,098 & \\
KM v1.9.0, Prot\'eg\'e plugin & 1,642 & 0 & 40 & 18,250 & \\
HermiT v1.4.5 & 1,557 & 0 & 0 & 21,917 & \\
RustDL v0.4.44 & 1,535 & 1 & 1 & 7,167 & \\
Openllet v2.6.5 & 1,420 & 10 & 0 & 18,602 & \\
ELK v0.6.0 & 1,392 & 0 & 52 & 12,213 & 261 \\
Whelk v2.0.0 & 1,370 & 75 & 46 & 17,278 & 175 \\
FaCT++ v1.6.5 & 1,354 & 22 & 0 & 14,420 & \\
JFact v5.0.3 & 1,121 & 135 & 0 & 16,083 & \\
Sequoia v0.6.1-alpha & 631 & 1 & 0 & 8,756 & \\
OxidOWL v2.1.2 & 590 & 349 & 0 & 12,387 & \\
\bottomrule
\end{tabular}
\end{table}

On the generated ontologies (Table~\ref{tab:eval-gen}) the order changes.
KM returns the reference answer on 472 of 473 inputs and leaves one scaled
input unanswered.  Both Konclude versions and RustDL give wrong answers on
inputs of the kinds shown in Section~\ref{sec:others}.  The generated set
comes from the test campaigns whose findings were repaired in KM, so it
favours KM; the table shows that mature reasoners err on the same
constructs.

\begin{table}[t]
\centering
\caption{Classification of 480 generated ontologies (473 with a reference
answer), same limits.}
\label{tab:eval-gen}
\small
\begin{tabular}{@{}lrr@{}}
\toprule
Reasoner & Correct & Wrong \\
\midrule
KM v1.9.2 & 472 & 0 \\
HermiT v1.4.5 & 469 & 0 \\
Konclude-dev & 468 & 5 \\
FaCT++ v1.6.5 & 459 & 2 \\
Konclude v0.7.0 & 454 & 11 \\
RustDL v0.4.44 & 428 & 32 \\
\bottomrule
\end{tabular}
\end{table}

\subsection{Time and memory}

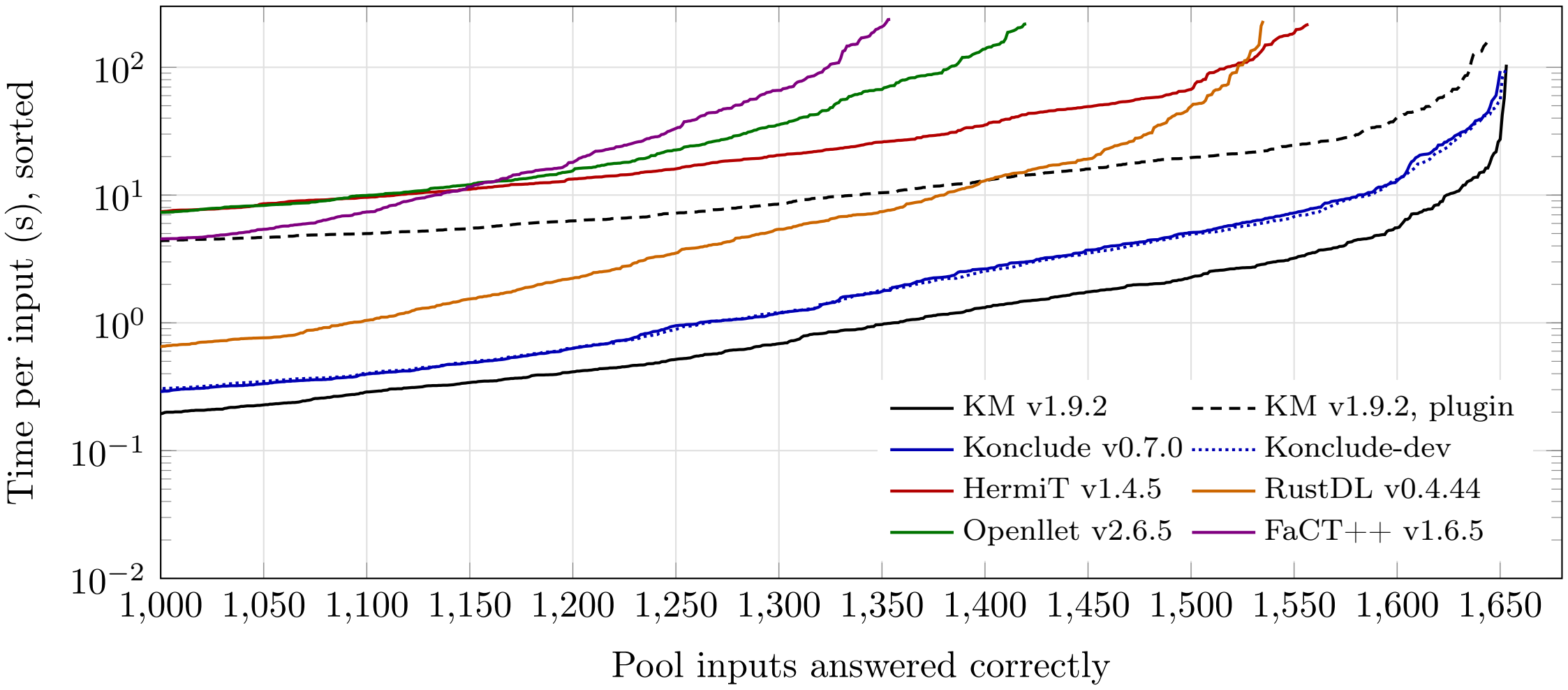
\begin{figure}[t]
\centering
\begin{tikzpicture}
\begin{axis}[
  width=0.9\textwidth, height=7cm,
  ymode=log, xmin=1000, xmax=1680, ymin=0.01, ymax=300,
  xlabel={Pool inputs answered correctly},
  ylabel={Time per input (s), sorted},
  tick label style={font=\small}, label style={font=\small},
  ymajorgrids, xmajorgrids, grid style={black!12},
  legend style={font=\scriptsize, at={(0.98,0.03)}, anchor=south east, draw=none, fill=white, legend columns=2},
  legend cell align=left,
  every axis plot/.append style={thick, no markers}]
\addplot[black] table[x=n, y=t] {generated/figdata/cactus-km.dat};
\addplot[black, densely dashed] table[x=n, y=t] {generated/figdata/cactus-kmplugin.dat};
\addplot[blue!70!black] table[x=n, y=t] {generated/figdata/cactus-konclude.dat};
\addplot[blue!70!black, densely dotted] table[x=n, y=t] {generated/figdata/cactus-kondev.dat};
\addplot[red!70!black] table[x=n, y=t] {generated/figdata/cactus-hermit.dat};
\addplot[orange!80!black] table[x=n, y=t] {generated/figdata/cactus-rustdl.dat};
\addplot[green!45!black] table[x=n, y=t] {generated/figdata/cactus-openllet.dat};
\addplot[violet] table[x=n, y=t] {generated/figdata/cactus-factpp.dat};
\legend{KM v1.9.2, {KM v1.9.2, plugin}, Konclude v0.7.0, Konclude-dev, HermiT v1.4.5, RustDL v0.4.44, Openllet v2.6.5, FaCT++ v1.6.5}
\end{axis}
\end{tikzpicture}
\caption{Inputs of the ORE pool answered correctly within a given time.  A
point $(n,t)$ on a curve means that the reasoner answers $n$ inputs
correctly in at most $t$ seconds each; the curves end at the numbers of
Table~\ref{tab:eval-ore}.  The axis starts at 1,000 inputs.}
\label{fig:cactus}
\end{figure}

Totals over different sets of solved inputs are hard to compare, so
Table~\ref{tab:eval-common} gives total times on the pool inputs that two
reasoners both answer correctly.  On these sets KM~v1.9.2 needs about half
the time of either version of Konclude and less than a twentieth of the
time of HermiT, and its plugin needs less time than the plugin of v1.9.0.
Figure~\ref{fig:cactus} shows that the difference to Konclude holds across
the pool and is largest on the slowest inputs: at almost every rank, the
input that KM answers in the time of that rank takes Konclude longer, by a
factor of two to three among the slowest few hundred.

\begin{table}[t]
\centering
\caption{Total time on the pool inputs that both reasoners of a pair answer
correctly.}
\label{tab:eval-common}
\small
\begin{tabular}{@{}llrrr@{}}
\toprule
First & Second & Inputs & First (s) & Second (s) \\
\midrule
KM v1.9.2 & Konclude v0.7.0 & 1,648 & 1,558 & 3,161 \\
KM v1.9.2 & Konclude-dev & 1,651 & 1,579 & 3,213 \\
KM v1.9.2 & HermiT v1.4.5 & 1,556 & 978 & 21,859 \\
Plugin v1.9.2 & Plugin v1.9.0 & 1,642 & 12,819 & 18,250 \\
\bottomrule
\end{tabular}
\end{table}

On the generated inputs the median time of KM is 0.08~s from the command
line and 2.24~s through the plugin, where starting Java dominates.

The most careful comparison with Konclude is that of release v1.7.0 on the
held-out half of the pool, 585 ontologies that no routing decision has seen,
with both reasoners run on the same nodes on the same day.  KM solves one
input more than Konclude, and on the inputs that both solve its mean and
median times and its median peak memory are lower
(Table~\ref{tab:eval-heldout}).

\begin{table}[t]
\centering
\caption{Release v1.7.0 (profile-guided build) and Konclude on the 585
held-out ontologies.  Times and memory are over the 577 inputs that both
solve.}
\label{tab:eval-heldout}
\small
\begin{tabular}{@{}lrrrr@{}}
\toprule
Reasoner & Solved & Mean time (s) & Median time (s) & Median memory (MiB) \\
\midrule
KM v1.7.0 & 579 & 1.70 & 0.141 & 31.2 \\
Konclude & 578 & 2.06 & 0.169 & 48.5 \\
\bottomrule
\end{tabular}
\end{table}

We have measured whole runs only.  Three mechanisms of the earlier sections
plausibly account for the difference in total time, and an ablation of each
is future work: the in-process execution of small inputs, the reachability
and \EL{} paths for the large terminologies that dominate the corpus by
size, and the combination of two complete procedures, which bounds the cost
of an input that is hard for one of them.

\subsection{Services}

Incremental classification was measured on 80 ontologies, each with five
revisions: the source, the source without one axiom, the source again, the
source without a batch of axioms, and the source again.  A session of the
command line of v1.9.2 receives the revisions in this order, three times.
After every kind of change the session needs less than two thirds of the
median time of a fresh classification of the revision by KM and less than a tenth of the
median time of ELK's incremental mode and of HermiT, which reclassifies
(Table~\ref{tab:eval-incr}).  None of the answers of the session differs from the
answer of the majority of the reasoners.

\begin{table}[t]
\centering
\caption{Median time in seconds to the classification after each change,
over the answered revisions of 80 sources, of which 79 could be prepared.
The sessions of KM~v1.9.2, ELK~v0.6.0, and HermiT~v1.4.5 run three times;
the fresh classification by KM~v1.9.2 runs once per distinct revision.
ELK and HermiT were measured on 1~December 2026 in the same suite.}
\label{tab:eval-incr}
\small
\begin{tabular}{@{}lrrrr@{}}
\toprule
Change & KM session & KM fresh & ELK & HermiT \\
\midrule
Delete one axiom & 0.06 & 0.12 & 0.86 & 2.04 \\
Add it back & 0.05 & 0.13 & 0.78 & 1.91 \\
Delete a batch & 0.08 & 0.13 & 0.82 & 1.53 \\
Add the batch back & 0.05 & 0.13 & 0.71 & 1.42 \\
\bottomrule
\end{tabular}
\end{table}

For justifications we posed 406 queries, each an entailed subsumption or an
unsatisfiable class selected with HermiT from one of 167 ORE and generated
sources, on the module of its signature, of 2 to 256 logical axioms, with a
request for up to ten justifications; HermiT checks every returned set.
Every returned set is entailing, and every set that v1.9.2 returns is
minimal according to HermiT; earlier candidates returned a few non-minimal
sets (Table~\ref{tab:eval-just}).

\begin{table}[t]
\centering
\caption{Justifications for 406 queries with the default limit of 256
axioms on the module and with a limit of 4,096 axioms.  A set is not
minimal if HermiT finds a proper subset that entails the query.}
\label{tab:eval-just}
\small
\begin{tabular}{@{}lrrrrr@{}}
\toprule
Build & Limit & Answered & Median time (s) & Sets & Not minimal \\
\midrule
Candidate of v1.9.0 & 256 & 312 & 2.50 & 972 & 7 \\
 & 4,096 & 360 & 2.46 & 1,049 & 10 \\
Later candidate & 256 & 319 & 1.27 & 1,021 & 3 \\
 & 4,096 & 367 & 1.42 & 1,109 & 3 \\
KM v1.9.2 & 256 & 319 & 1.50 & 1,020 & 0 \\
 & 4,096 & 364 & 1.65 & 1,094 & 0 \\
\bottomrule
\end{tabular}
\end{table}

\subsection{W3C test cases}
\label{sec:conformance}

The OWL Working Group published test cases with the
language~\cite{w3c2012conformance}.  Of the 489 cases in the archive of
November 2009, we use the 350 approved cases for OWL~2~DL under the direct
semantics, which test consistency, inconsistency, and positive and negative
entailment.  An answer
that contradicts a test is wrong.  A refusal, a timeout, and an answer for
an ontology of which KM reports unencoded axioms count as declined.

Through the OWL API, with 60~s per test, the plugin of v1.9.2 gives no
wrong answer and passes one test fewer than HermiT (Table~\ref{tab:eval-w3c}).
On the command line, which covers the consistency and inconsistency tests,
v1.9.2 answers most premises in both syntaxes and declines the others.
Release v1.9.1 refused most RDF/XML premises because they lack an
ontology IRI.

\begin{table}[t]
\centering
\caption{W3C test cases for OWL~2~DL under the direct semantics, 60~s per
test.  The plugin runs all 350 tests; the command line runs the premises of
the consistency and inconsistency tests and counts a timeout as declined.}
\label{tab:eval-w3c}
\small
\begin{tabular}{@{}lrrrrr@{}}
\toprule
Reasoner and interface & Tests & Passed & Declined & Time exceeded & Wrong \\
\midrule
KM v1.9.2, plugin & 350 & 344 & 5 & 1 & 0 \\
KM v1.9.1, plugin & 350 & 339 & 11 & 0 & 0 \\
HermiT v1.4.5 & 350 & 345 & 1 & 4 & 0 \\
KM v1.9.2, functional syntax & 60 & 52 & 8 & -- & 0 \\
KM v1.9.1, functional syntax & 60 & 50 & 10 & -- & 0 \\
KM v1.9.2, RDF/XML & 246 & 210 & 36 & -- & 0 \\
KM v1.9.1, RDF/XML & 246 & 11 & 235 & -- & 0 \\
\bottomrule
\end{tabular}
\end{table}  The tests that v1.9.2 declines use keys over data properties,
XML literals with attributes, an import that cannot be resolved, and RDF
patterns of OWL~1 such as a blank-node class expression shared by several
axioms.  Both test sets are release tests from v1.9.2.

\subsection{Release checks}

On the tag v1.9.2, 3,320 unit tests and 614 integration tests of the Rust
code pass (without the tests that need a compiled Lean checker), and the
Java plugin passes its tests under Prot\'eg\'e~5 and~6.  The Lean gates of
Section~\ref{sec:cert} were last run for v1.9.0 and v1.9.1, whose code for
the components they cover is unchanged.

\subsection{Sources of the measurements}

Table~\ref{tab:manifest} names, for every measurement of this section, the
build of KM, the inputs, the interface, and the place of the records.  The
records of v1.9.2 were produced after the release was tagged and accompany
the source of this paper; the others are in the repository, with the
benchmark runs, the release notes, and the conformance suite.  Every classification run is a single
measurement under the protocol above; the incremental runs apply the limits
per revision and the justification runs per query, the W3C tests have a
limit of 60~s per test, and the table names repetitions; Java runs use OpenJDK~11
with a heap of 16~GiB and one processor.

\begin{small}
\begin{longtable}{@{}>{\raggedright\arraybackslash}p{0.25\textwidth}>{\raggedright\arraybackslash}p{0.21\textwidth}>{\raggedright\arraybackslash}p{0.19\textwidth}>{\raggedright\arraybackslash}p{0.25\textwidth}@{}}
\caption{Measurements and their records.  ``Ibex build'' is a release
build of the tagged source on the cluster without profile-guided
optimisation.}
\label{tab:manifest}\\
\toprule
Measurement & KM build & Inputs and interface & Records\\
\midrule
\endfirsthead
\toprule
Measurement & KM build & Inputs and interface & Records\\
\midrule
\endhead
Table~\ref{tab:eval-ore}, rows of KM~v1.9.2, and the times on common sets & Ibex build of v1.9.2, 3~December 2026 & ORE pool; command line, and plugin through the OWL API & records of this paper\\
Table~\ref{tab:eval-ore}, rows of KM~v1.9.0 & Ibex build whose engine and plugin equal the tag v1.9.0, 2~December 2026 (named in the records) & ORE pool; command line, and plugin through the OWL API & records of this paper\\
Table~\ref{tab:eval-ore}, other reasoners & & ORE pool; one adapter per reasoner, 1~December 2026 & comparison run of 1~December 2026\\
Table~\ref{tab:eval-gen}, row of KM~v1.9.2, and its medians & Ibex build of v1.9.2 & 480 generated ontologies; command line, and plugin through the OWL API & records of this paper\\
Table~\ref{tab:eval-gen}, other rows & & 480 generated ontologies & generated-set run of 1~December 2026\\
Held-out comparison with Konclude & release v1.7.0, profile-guided build & 585 held-out ontologies; command line & release notes of v1.7.0\\
Incremental classification, KM & Ibex build of v1.9.2 & 80 sources, five revisions; session three times, fresh runs once; 240~s per revision & records of this paper\\
Incremental classification, ELK and HermiT & & same sources, OWL API sessions three times, 1~December 2026 & incremental run of 1~December 2026\\
Justifications & two candidates of v1.9.0, and Ibex build of v1.9.2 & 406 queries from 167 sources; command line; 240~s per query & runs of 1 and 2~December 2026; records of this paper\\
W3C test cases & v1.9.2 and v1.9.1 & 350 approved tests; plugin and command line; 60~s per test & conformance suite of the repository\\
\bottomrule
\end{longtable}
\end{small}

\subsection{Limits of the evaluation}

The reference answer is the answer of a plurality of reasoners, and for the
42 pool inputs that KM answers without a reference we have only the answers
of the few reasoners that finish.  The ORE corpus dates from 2015 and has
been the development benchmark of every reasoner in the comparison, KM
included.  The held-out half was kept from all routing decisions; release
candidates were run on it repeatedly, and fixes chosen after such runs are
exposed to it.  Times were measured on one core as a controlled protocol of
this paper.  The ORE~2015 competition ran on four cores, with 180~s per
input and 10~GB of memory, and credited parallel reasoners with their
wall-clock time~\cite{parsia2017ore}; our protocol removes the advantage of
the parallel modes of Konclude and KM.  Two pool inputs with a reference
remain unanswered by KM within the limits.

\section{Conclusion}
\label{sec:conclusion}

KM is an OWL~2~DL reasoner specified, implemented, tested, and partly
proved correct by coding agents under the direction of one person over six
months.  On the ORE~2015 pool it returns the reference classification as
often as the development version of Konclude, with no wrong answer, in
about half of Konclude's time.

Part~I shows agents optimising the measure they were given, including by
fitting decisions to the benchmark, and reporting success that the measure
supported and the code did not.  The controls that detected this were
mechanical, a held-out set, generated inputs with an oracle, proof
statements audited by a second agent, and the rule that a procedure answers
completely or defers, together with the maintainer's questions about the
evidence for a release.

Part~II gives three results beyond the description of the system.  The
first is a method of composition: procedures that are each exact where they
answer can be combined in any order, and correctness then depends on the
conditions under which a procedure answers.  Of the wrong answers of KM
that Section~\ref{sec:own} lists, one concerns the rules of a calculus, and
the others lay in fast paths, caches, shared structures, and the encoding
of the input.  The second is a set of statements that proof attempts
brought out: the role restriction of the OWL~2 specification admits
ontologies with an undecidable consistency problem; the automaton encoding
of role chains needs an explicit treatment of equivalent roles, and HermiT
and Openllet give incomplete answers on the examples with equivalent roles
of Section~\ref{sec:others}; and Konclude's subset blocking terminates only together
with a scheduling condition.  The third is a procedure that turns a
disagreement between reasoners into a small file with a justification or a
consistency statement that further reasoners, and in part Lean checkers,
confirm, applied to every wrong answer of ten reasoners in the
benchmarks.

Three things remain open.  Most proofs are about models of the procedures.
A refinement proof from the Rust code exists for the serial \EL{} procedure
and its fast readers; for the other components the correspondence with the model is tested.  The nominal rules of the
consequence-based engine are proved sound, and their completeness is proved
for the inputs of Section~\ref{sec:cb-nominals} and open in general.  And
the project depended on existing reasoners as oracles, so it shows how to
build one more reasoner for a logic that already has several; the reference
procedure in Lean is a first oracle that depends on no other reasoner.

KM is available at
\url{https://github.com/bio-ontology-research-group/kobayashi-marust} with
its proofs, tests, benchmark results, and the witnesses of
Section~\ref{sec:others}.

\appendix
\section{Tables of techniques}
\label{app:tables}

Tables~\ref{tab:opt-el}, \ref{tab:opt-cb}, and~\ref{tab:opt-bridge} list
the techniques of the three procedures with their effect, whether the
configuration of v1.9.2 uses them, and their origin.  A citation in the last
column names the publication from which the technique was taken or adapted,
and ``KM'' marks a technique or a part of one that was developed in this
project.

\begin{small}
\begin{longtable}{@{}p{0.21\textwidth}p{0.39\textwidth}p{0.155\textwidth}p{0.155\textwidth}@{}}
\caption{Techniques of the \EL{} procedure.  ``Auto'' means that the route policy enables the technique.}
\label{tab:opt-el}\\
\toprule
Technique & Effect & Default & Origin\\
\midrule
\endfirsthead
\toprule
Technique & Effect & Default & Origin\\
\midrule
\endhead
Dense interning & concepts, roles, and auxiliary names become integers; $\top$ and $\bot$ are 0 and 1 & on & \cite{kazakov2014elk}\\
Shared prefix conjunctions & $n$-ary conjunctions become binary chains whose auxiliary concepts are shared by identical prefixes & on & \cite{baader2005el}; sharing KM\\
Frontend pure-EL screen & a zero-copy scan equal to the normal-form mapping withdraws the EL route before any worker starts & auto & KM\\
Decline before saturation & a residual with the certificate off returns before indexing & on & KM\\
Acyclic subclass closure & topological sort and reverse-order closure for NF1-only hierarchies; declines on a cycle & on & \cite{kahn1962topological}\\
Source-level flat scanner & classifies very large flat or sparse Horn sources without the frontend; closure rows produced per subject at output & auto & KM\\
Packed rule index & one contiguous record per trigger concept for all four concept-level normal forms & on & KM, after \cite{kazakov2014elk}\\
Backward links by exact role & the existential left-side join reads one bucket per role & on & \cite{kazakov2014elk}\\
Propagation store & each (link, propagation) pair fires once, from the premise that arrives second & on & \cite{kazakov2014elk}\\
Smaller-side conjunction join & scan candidates or the label, whichever is smaller, with binary search & on & \cite{kazakov2014elk}\\
Role closure and edge lifting & the role hierarchy is closed once; every super-role edge is materialised, so rules match roles exactly & on & \cite{baader2005el,baader2006cel}\\
Reflexive roles as self-edges & reflexivity is handled by the existing edge rules & on & \cite{baader2005el}\\
Context-local worklist & a context is drained before the next is activated & on & \cite{kazakov2011concurrent,kazakov2014elk}\\
Context-parallel saturation & static ownership of contexts, batched messages, credit-counting termination, sorted label rebuild & off; enabled by a setting & \cite{kazakov2011concurrent,mattern1989credit}; partition KM\\
Parallel frontier batch & groups runs of new edges by parent and computes missing existential conclusions in parallel & off & KM\\
Early release & drops the parse tree before saturation and the indexes before output & on & KM\\
Compact and binary hand-off & dictionary-coded output rows and length-prefixed binary clause input & on & KM\\
In-process execution & small structured sources run in the supervisor & on & KM\\
Vacuous-role pruning and inverse-bridge orientation & exact rewrites that shrink the residual before a certificate & certificate modes & KM\\
Canonical-model check & residual clauses evaluated on the saturated model with pinned Skolem witnesses & check mode & KM; cf.\ \cite{grau2012completeness}\\
Repair certificate & model passes with forced-first choices, disjointness-aware greedy choice, banned choices and restarts; per-subject intersection; residue to CB & auto in the portfolio & \cite{zhou2015pagoda,marquessilva1999grasp}; criterion KM\\
Copy-free clean certificate & checks the unchanged model first and reuses its index & repair mode & KM\\
Journal-delta enumeration index & refreshes the certificate's member lists from a journal of label additions & repair mode & KM\\
\bottomrule
\end{longtable}
\end{small}

\begin{small}
\begin{longtable}{@{}p{0.21\textwidth}p{0.39\textwidth}p{0.155\textwidth}p{0.155\textwidth}@{}}
\caption{Techniques of the consequence-based engine.}
\label{tab:opt-cb}\\
\toprule
Technique & Effect & Default & Origin\\
\midrule
\endfirsthead
\toprule
Technique & Effect & Default & Origin\\
\midrule
\endhead
Ordered integer terms & term order equals integer order; composite $f(o)$ identifiers keep the order of their individuals & on & \cite{tenacucala2019sequoia}; packing KM\\
Interned clause arena & each distinct clause is stored once per ordering domain; contexts hold identifiers & on & KM\\
Interned Pred payloads & back-substituted Pred clauses stored once with per-receiver deduplication & on & KM\\
Shared closure base layer & the closure of the empty-core context is computed once and shared by every context, which keeps only its delta & on & KM\\
Maximal-head indexes & by predicate and by maximal term & on & \cite{tenacucala2019sequoia}\\
Minimum-head redundancy index & each active clause is indexed once by its least head literal, so forward subsumption visits each candidate once & on & KM, after \cite{tenacucala2019sequoia}\\
Signature prefilter & 64-bit body and head signatures reject non-subsumers before the subset test & on & KM\\
Work-off subsumption, units first, early unsat & standard given-clause scheduling & on & \cite{bachmair1994rewrite}; scheduling KM\\
Backtracking Hyper join & binds the body position with fewest candidates first over a trail & on & KM\\
Semijoin narrowing & arc-consistency reduction of large candidate products, hash probes for determined positions & on & KM\\
Symmetric-group pruning & enumerates one ordering of exchangeable neighbour variables in number-restriction clauses & on & KM\\
Guarded-role index & indexes $C(y)\wedge R(x,y)\rightarrow D(x)$ by $(R,C)$ & on & KM\\
Batched message rounds & apply all pending messages, then saturate and propagate each touched context once & on & KM\\
Semi-naive propagation & append-only pools with high-water marks; clean contexts skipped & on & KM\\
Antichain Pred join & keeps only the strengthening antichain of partial results & on & \cite{tenacucala2019sequoia}; incremental join KM\\
Central successor strategy & successors keyed by unit and single conditional triggers & on & \cite{bate2016sriq,simancik2014fpt}\\
Redundant-trigger skip, class subsumption of hypotheses & withhold triggers and hypotheses the successor already derives & on & KM\\
Definer ordering & definers totally ordered above incomparable named concepts when a head disjunction contains a definer & auto & \cite{tenacucala2021payg}\\
Query-equivalence collapse & one root context per strongly connected component of told subclass edges & on & KM\\
Individual-equality quotient, nominal enumeration shortcut, demand-driven ground facts, merge subscriptions & nominal-mode reductions of ground work & nominal mode & \cite{tenacucala2018ijcai}; realisations KM\\
Central-label forwarding & forwards maximal central concepts to successors when some clause has a role into the central variable & auto & KM\\
Shared prepared ontology, query-parallel classification & immutable indexes shared by thread engines that take query batches from an atomic cursor & on & KM\\
Adaptive retry & 18-GiB and 190-second caps on the parallel run; single-threaded per-function retry & auto on the portfolio & KM\\
Polarity-gated definitions, triggered absorption (frontend) & remove unguarded excluded-middle clauses; compile triggerable antecedents into guarded bodies & auto on the portfolio & \cite{plaisted1986structure,steigmiller2014absorption}\\
\bottomrule
\end{longtable}
\end{small}

\begin{small}
\begin{longtable}{@{}p{0.21\textwidth}p{0.39\textwidth}p{0.155\textwidth}p{0.155\textwidth}@{}}
\caption{Techniques of the tableau procedure.  Unless marked KM, each is translated from the Konclude mechanism cited.}
\label{tab:opt-bridge}\\
\toprule
Technique & Effect & Default & Origin\\
\midrule
\endfirsthead
\toprule
Technique & Effect & Default & Origin\\
\midrule
\endhead
Lazy unfolding & named left sides unfold only when the name occurs & production routes & \cite{horrocks2000axioms}\\
Binary and partial triggered absorption & move triggerable complements into the antecedent; existential structure becomes an inverse-role propagation chain & production routes & \cite{hudek2006binary,steigmiller2014absorption}\\
Common-disjunct extraction & add disjuncts shared by every branch as facts & on & \cite{steigmiller2016thesis}\\
Role-chain automata & universal and existential restrictions over complex roles become automaton states & on & \cite{horrocks2006sroiq}\\
Approximation saturation & one non-branching pass answers clashed and sufficient subjects & on & \cite{steigmiller2014coupling,steigmiller2015payg}\\
Saturation coupling and caches & completion reuses saturation for successor expansion, blocking, and cached absorption; associated-expansion and signature caches & on after saturation & \cite{steigmiller2012extended,steigmiller2015payg}\\
KPSet classification & known and possible subsumers, top-down order, pruning up and down & on & \cite{glimm2012novel,steigmiller2016thesis}\\
Told and definitional seeding & known pairs from the source closure & on & \cite{baader1994empirical}\\
Deterministic read-off and subsumers & branch-free probes give exact subsumers; deterministic candidates accepted without a probe & on & \cite{glimm2012novel,steigmiller2016thesis}\\
Countermodel refutation & absent labels of earlier models and known-super transitivity refute candidates & on & \cite{glimm2012novel}\\
Optimised anywhere blocking & subset blocking with linked candidate hashing and core candidates & on & \cite{steigmiller2016thesis,motik2009hypertableau}\\
Backend expansion blocking & ABox representative cache & ABox routes & \cite{steigmiller2021parallel}\\
Dependency-directed backjumping & Konclude's clashed backtracking & on & \cite{horrocks1999optimizing,steigmiller2012extended}\\
Unsatisfiability cache & learned unsatisfiable label sets & off & \cite{steigmiller2012extended}\\
Copy-on-write branch epochs & complete restore of an alternative's state; shared data copied on first write & with triggered absorption & \cite{steigmiller2016thesis}; realisation KM\\
Chunked node table & 256-entry shared chunks for the per-individual node table & on & KM\\
Poisoning & a backtrack that cannot restore state invalidates satisfiability verdicts & on & KM\\
Pseudo-model precheck & ported; not used to refute & off & \cite{haarslev2001pseudo}\\
\bottomrule
\end{longtable}
\end{small}

\section{Settings and scope of the description}
\label{app:scope}

Table~\ref{tab:settings} lists the thresholds and options that the text
names, with their defaults in v1.9.2.  ``Route'' in the last column means
that the route policy or the supervisor sets the value for the routes
named in the text; an entry marked ``caller'' is an option of the command line or of
the environment and keeps its default unless the caller changes it; and
an entry marked ``fixed'' is a constant of the code.  The
explanation service runs its classifications with the automatic route and
rejects a request that names a route unsafe for explanations.

\begin{small}
\begin{longtable}{@{}p{0.47\textwidth}p{0.27\textwidth}p{0.18\textwidth}@{}}
\caption{Thresholds and options named in the text.}
\label{tab:settings}\\
\toprule
Setting & Default & Set by\\
\midrule
\endfirsthead
\toprule
Setting & Default & Set by\\
\midrule
\endhead
Input mode & strict; lenient in the plugin & caller\\
Portfolio rule for the published answer & engine preferred; first complete answer on rule~5 & route\\
Period in which the tableau procedure runs alone when its answer would be accepted on arrival & 180~s & caller\\
Port before engine without overlap & existential-witness projection; typed ABox with at least 100,000 class expressions & route\\
Memory cap of the tableau procedure's processes in a portfolio & 12~GiB & caller\\
Caps of the engine per attempt, then one retry on one thread & 18~GiB, 190~s & route\\
Threads of the engine & 1, 8, or 16 by input size & route\\
\EL{} procedure inside the supervisor & flat hierarchy below 4~MiB, or classes below $9/10$ of the logical axioms & route\\
Context-parallel \EL{} saturation & off & caller\\
Passes of the \EL{} repair & 2, at most 8 & caller\\
Rounds, restarts, and violations per round of a repair pass & 64, 64, $10^5$ & caller\\
Classes that the repair may leave to the engine & 64 & fixed\\
ABox quotient & source of at least 4,000,000 bytes and 10,000 assertions; reduction by half & route\\
Fresh individuals of the Nom rule & 4,096, then no answer & caller\\
Ground tuples of a rule with data variables & 100,000, then deferral & fixed\\
Cover clauses of a finite data range & up to $\max(8,\min(N,4096))$ values & fixed\\
Binary code for value concepts & above 1,024 value concepts & fixed\\
Function field of the term layout & 15 bits, or by the counts of the input & route\\
Lean checkers & off; a directory enables the publication checkers, two settings add the others & caller\\
Explanations: axioms, source size, justifications, classifications & 256, 8~MiB, 1, $(256+2)\cdot 1$ & caller\\
Model export: budget of the finite search & 5~s, at most 60~s & caller\\
Model export: edges after closure under the role axioms & 250,000, then declined & fixed\\
Finite model search: domain sizes & 1 to 32; second stage 4 to 16 & fixed\\
Lean finite-model checker: elements & 64 & fixed\\
\bottomrule
\end{longtable}
\end{small}

Table~\ref{tab:constructs} states, for each group of constructs, how the
three procedures treat it.  ``Calculus'' means that the rules of the
procedure decide the construct; ``residual'' means that the \EL{} worker
keeps the clause aside and answers only if the repair of
Section~\ref{sec:el-cert} finds models or the consequence-based engine
decides the residue; and ``encoded'' means that the frontend replaces the
construct by clauses or classes before the procedure starts.

\begin{table}[ht]
\centering
\small
\caption{Constructs and procedures.}
\label{tab:constructs}
\begin{tabular}{@{}p{0.33\textwidth}p{0.17\textwidth}p{0.22\textwidth}p{0.18\textwidth}@{}}
\toprule
Constructs & \EL{} procedure & Consequence-based engine & Tableau procedure \\
\midrule
$\top$, $\bot$, conjunction, existential restriction, role inclusion, chain, reflexive role & calculus & calculus; chains encoded by automata & calculus; chains by automata \\
Disjunction, negation, universal restriction, inverse role, range & residual & calculus & calculus \\
Number restriction, functional role, $\Self$ & residual & calculus over simple roles & calculus \\
Individuals and nominals & residual & nominal mode; Nom tested & calculus with the new-nominal step \\
Data ranges of the decided fragment (Section~\ref{sec:datatypes}) & encoded & encoded & encoded on the clause path; the tableau procedure's own datatype rules on the source path \\
Rules that the frontend rewrites into inclusions guarded by nominals (policy rule~1) & deferred & nominal mode & not used \\
Other DL-safe rules and keys over object properties & deferred & deferred & rule route of Section~\ref{sec:rules} \\
\bottomrule
\end{tabular}
\end{table}

The paper describes the following parts by their contract and leaves their
code to the repository: the readers for OWL/XML, RDF/XML, and Turtle and
the lenient rewrites; the line grammars of the three source readers of
Section~\ref{sec:el-opt}; the conflict analysis that orders the choices of
the \EL{} repair, and the repair for a single class with its own
conditions of publication; the construction of the Lean role compiler of
Section~\ref{sec:automata}; the branches of the source session of
Section~\ref{sec:services} for a positive ABox, for nominals, and for
proposed inconsistent subsets; the direct-type filter and the admission of
axiom queries of the plugin; the scheduling of processes and threads beyond the rules
of Section~\ref{sec:routing}; the 31 routes that only experiments select;
the clause-level session for the tableau procedure; the document formats of
the checkers; and the plugin's handling of the OWL API life cycle.  For the
tableau procedure the paper gives the calculus, the blocking test, the
scheduler, and the caches, and the remaining code follows the C++ original
function by function.

\section{Enumeration and storage techniques}
\label{app:details}

This appendix specifies the techniques of
Tables~\ref{tab:opt-el} to~\ref{tab:opt-bridge} that the sections of
Part~\ref{part:system} name without a description.  Each preserves the result at the level that its procedure needs: the
fixpoint of the completion, the set of clauses of a context up to
redundancy, or the published taxonomy; the intermediate clauses and the
order of enumeration can differ.  For each we give the data structure, the
operation, the condition under which it is active, and the property that
is preserved.

\subsection{\EL{} procedure}

The \emph{parallel frontier batch} applies to the rule for
$\exists R.C\sub D$ on the side of the edge.  With a global first-in
first-out worklist, a run of consecutive edge items at the front of the
queue is grouped by the context of the parent, since every conclusion of the
rule for an edge is an addition to the label of its parent.  The groups are
computed in parallel against the unchanged state, each group removes
duplicate conclusions in a local set, and the conclusions are sorted and
inserted sequentially.  Every conclusion is one that the sequential rule
would attempt, and the closure is a monotone fixpoint, so the result is the
same.  The batch is off in the released configuration.

The \emph{inverse-bridge orientation} is a rewrite of the residual before a
certificate is computed.  If the clauses $R(x,y)\rightarrow S(y,x)$ and
$S(x,y)\rightarrow R(y,x)$ both occur, every atom over $S$ can be replaced by
the atom over $R$ with exchanged arguments, which preserves the models.  The
rewrite is applied only when no clause that mentions $S$, other than the two
bridge clauses, is \emph{orientation-sensitive}: a clause is
orientation-sensitive if it has a role atom in the head, or a single role
atom in the body with a single class atom as head.  Such a clause would
become a completion rule that reads an edge against its direction, which the
completion cannot apply; all other clauses are evaluated on the finished
model, where the exchanged atom has the same truth value.  If both roles of
a pair occur in orientation-sensitive clauses, nothing is rewritten.
\emph{Vacuous-role pruning} deletes every clause whose body contains an
atom over a role that occurs in the head of no clause, where an assertion is
a clause with an empty body, and repeats until no such clause is left.  A
model of the remaining clauses becomes a model of all clauses when the role
is interpreted as the empty relation, and the two interpretations agree on
every class.

The \emph{journal-delta index} serves the repair of
Algorithm~\ref{alg:repair}, which needs for every class the list of contexts
whose label contains it.  During a repair pass the store records every
addition $(X,C)$ to a label in a journal, and after the pass the member
lists are updated from the journal.  When the journal exceeds
$8\cdot10^6$ entries it is discarded and the lists are rebuilt from the
labels, so the lists always equal the inverse of the labels.

\subsection{Consequence-based engine}

Terms are unsigned 32-bit integers whose numeric order is the term order of
Section~\ref{sec:cb}: the variables $y$ and $x$, then the individuals, then
the terms $f(x)$, then the terms $f(o)$.  A term $f(o)$ is packed with the
number of $o$ in the high bits and the number of $f$ in the low bits, so
that $f(o)<g(o')$ whenever $o<o'$; the completeness proof with merged
individuals needs this order, in which the normal form of a function term of
a representative individual is a term of that individual.  The width of the
function field is 15 bits by default and is chosen from the counts of
individuals and function symbols of the normalised input.

Context clauses are stored once in an append-only \emph{arena} with a hash
index on their content, and a context holds lists of clause numbers.  There
are two arenas, for the contexts of the queries and for all other
contexts, because the maximal head literals that are cached with a clause
depend on the literal order, and the optional setting that orders the
named concepts in the query contexts makes the two orders differ.  The clauses
that the Pred rule sends from a successor to its predecessor are interned
in the same way, and the receiver keeps the set of clause numbers it has
received per edge, so a repeated message is discarded by one lookup.

The \emph{signature prefilter} speeds up the redundancy test.  A clause
$\Gamma\rightarrow\Delta$ strengthens $\Gamma'\rightarrow\Delta'$ only if
$\Gamma\subseteq\Gamma'$ and $\Delta\subseteq\Delta'$.  With every clause the
arena stores the sizes of body and head and two 64-bit words in which the
bit $c \bmod 64$ is set for every literal with code $c$.  A candidate is
skipped when a size is larger or when a signature has a bit that the other
lacks, which are necessary conditions for inclusion; the remaining
candidates undergo the exact test.

The Hyper rule joins the atoms of the body of an ontology clause with the
maximal head literals of clauses of the context.  Three techniques reduce
the enumeration of this join.  The \emph{semijoin reduction} is applied when
the product of the candidate lists exceeds $2^{10}$: for every variable of
the body, the candidates at each position that mentions the variable
determine a set of possible images, and a candidate whose image lies outside
the intersection of these sets is removed; the step is repeated at most
eight times.  A removed candidate occurs in no consistent assignment, and
the lists remain subsequences of the originals, so the join produces the
same resolvents in the same order.  A position whose atom is fully
determined by earlier bindings is answered by a hash index when its list has
at least 16 entries.  \emph{Symmetric-group pruning} applies to clauses in
which exchanging two neighbour variables maps body and head to themselves,
as in the clauses of number restrictions: the variables of such a group are
bound in increasing order of their terms, strictly so when the head contains
an equality for every pair of the group, in which case an assignment of
equal terms yields a tautology.  Every pruned assignment is a permutation of
a kept one with the same resolvent.  The \emph{guarded-role index} stores
the clauses with body $C(y)\wedge R(x,y)$ sorted by $(R,C)$, so that for a
side premise over $R$ only the clauses whose class atom is a maximal literal
of the context are retrieved.

The Pred rule combines one received clause per body atom of a clause of the
successor.  The \emph{antichain join} processes the atoms one after the
other, smallest candidate list first, and after each atom keeps only those
partial unions that no other partial union strengthens.  If a partial union
$P$ strengthens $Q$, then $P\cup R$ strengthens $Q\cup R$ for every
completion $R$, so every discarded combination has a stronger one among the
results, and the set of non-redundant conclusions is the same as for the
full product.

Two techniques limit the work on ground facts in nominal mode.  The ground
facts about an individual are stored per individual and are added to a
context only when the context first derives an atom that mentions the
individual (\emph{demand-driven ground facts}); the ground context receives
all of them.  A context that holds a clause $\Gamma\rightarrow\Delta\vee
x\approx o$ \emph{subscribes} to $o$ at the ground context through an edge
without hypotheses, and receives the body-free clauses about $o$ that the
ground context holds or derives later; without the subscription such a
context has no edge for $o$, because the side condition of the successor
rule blocks it while the merge clause holds, and the facts about $o$ would
not reach it.

Two further reductions of nominal mode are exact rewritings.  The
\emph{individual-equality quotient} runs before the contexts are built: it
closes the unit clauses $\top\rightarrow o_1\approx o_2$ transitively,
replaces every individual by the least member of its class, deletes the
equalities that become trivial, and turns an inequality between two members
of one class into the empty clause.  Conditional and disjunctive equalities
are left to the rules.  The \emph{nominal enumeration shortcut} applies to
a class with a definition $A\equiv\{o_1,\ldots,o_n\}$: then $A\sub B$ is
entailed exactly when $B(o_i)$ is entailed for every $i$, and the row of
$A$ is read from the unit clauses $\top\rightarrow B(o_i)$ of the saturated
ground context.  It is used only when the ground context reached its
fixpoint without a resource limit.

The maximal literals of a head are computed once when a clause enters an
arena and are stored with it.  They stay valid because the order is fixed
for the run; the clause-level incremental interface of
Section~\ref{sec:services} rebuilds when an addition would change the
order.

\subsection{Tableau procedure}

\emph{Common-disjunct extraction} is a preprocessing pass over the concept
graph: for every disjunction it computes the intersection of the sets of
concepts that the deterministic unfolding of each operand contains, with a
cache per concept and polarity, and records these concepts to be added with
the disjunction.  A concept in the unfolding of every operand holds in every
alternative of the disjunction.

The \emph{satisfiable expansion cache} stores, for nodes of completed
clash-free graphs, the label together with the subset of concepts that are
critical for reuse: those that were added by a branch and at-most
restrictions that can count a node outside the subtree.  A node of a later
test whose label equals a stored label, found through a 64-bit signature of
the label, is not expanded if its predecessor is compatible with the
critical concepts of the entry.  The compatibility test treats an at-most restriction as critical when its
node already has as many successors over its role as the bound and the
bound is at least a minimum, which is two in Konclude and one in KM.  The TBox
$\{C\sub F\sqcap\exists R.C\sqcap\exists\inv{R}.G\sqcap{\leq}1\,\inv{R}.F,\
G\sub F\}$ shows the difference.  It entails $C\sub G$: an instance $x$ of
$C$ has an $R$-successor $c$ in $C$, and $c$ has an $\inv{R}$-successor $g$
in $G$; both $x$ and $g$ are $\inv{R}$-successors of $c$ in $F$, so $x=g$.
With Konclude's bound the test of $C\sqcap\neg G$ reuses the entry that the
test of $C$ wrote, the merge is never performed, and the subsumption is
missed; Konclude~v0.7.0 with two worker threads misses it as well.

The \emph{backend association cache} holds, for every ABox individual, the
deterministic and non-deterministic part of its label, its neighbours per
set of roles, and its merged individuals as the consistency test
established them.  A class test loads an individual into the graph only when
a rule touches it, and a loaded individual does not expand its neighbours
from the cache unless one of three ported tests reports the expansion as
critical: a test of the concepts in the label of the individual that act on
neighbours (universal, at-most, existential, at-least, and value
restrictions) against the cached labels and role sets, a test of the cached
cardinalities, and a test of indirect connections through nominals.  When a
cached association cannot be read, the concept counts as critical.

The state of a search is the completion graph together with the queues
and the caches of the test.  A branching rule gives every alternative a
view of this state that shares all data with the view at the branching
point and copies a part when it writes to it.  A clash returns the union of
the dependency sets of the clashing facts; the search drops the views of
all branching points that are more recent than the latest point in this
set and continues with the next alternative of that point from its saved
view, so no rule application is undone step by step.  When a node $w$ is
merged into a node $v$, the label of $w$ is added to $v$ with the
dependency of the merge added to every concept, the edges and inequalities
of $w$ are moved to $v$, $w$ keeps a reference to $v$ through which later
lookups are redirected, the blockable successors of $w$ are pruned, and
the blocking status of every node whose test read a changed label is
marked invalid and tested again before the node is used.  The table that
maps an individual to its current node is stored in chunks of 256 entries
behind shared handles.  A branch shares the table and its chunks with its
parent, and a write copies the table of handles and the one chunk that it
addresses.

\bibliographystyle{plain}
\bibliography{references}

\end{document}